%% file: main.tex
\documentclass[aps,prb,reprint,superscriptaddress,amsmath,amssymb,floatfix]{revtex4-2}
\usepackage{bm}
\usepackage{mathtools}
\usepackage{mathrsfs}
\usepackage{graphicx}
\usepackage{booktabs}
\usepackage{braket}
\usepackage{microtype}
\usepackage[colorlinks=true,allcolors=blue]{hyperref}
\hypersetup{pdftitle={Hofstadter solver for general continuum models: Applications to scalar and moire lattices},pdfauthor={Tianyu Qiao, Hao Shi, Xi Dai}}
\graphicspath{{figures/}}
\newcommand{\br}{\bm r}
\newcommand{\bk}{\bm k}
\newcommand{\hatk}{\widehat{\bm k}}
\newcommand{\ba}{\bm a}
\newcommand{\bb}{\bm b}
\newcommand{\bG}{\bm G}
\newcommand{\bQ}{\bm Q}
\newcommand{\bA}{\bm A}
\newcommand{\bK}{\widehat{\bm K}}
\newcommand{\ellB}{\ell_B}
\newcommand{\LL}{\bm L}
\newcommand{\PP}{\bm P}
\newcommand{\bB}{\bm B}
\newcommand{\ee}{\mathrm e}
\newcommand{\ii}{\mathrm i}
\newcommand{\dd}{\mathrm d}
\newcommand{\Tr}{\operatorname{Tr}}
\newcommand{\av}[2]{\langle #1\rangle_{\mathrm{#2}}}
\newcommand{\rms}{\mathrm{rms}}
\newcommand{\uA}{\text{\normalfont\AA}}

\begin{document}
\title{Hofstadter solver for general continuum models:\texorpdfstring{\\}{ }Applications to scalar and moir\'e lattices}
\author{Tianyu Qiao}
\author{Hao Shi}
\author{Xi Dai}
\affiliation{Department of Physics, Hong Kong University of Science and Technology, Kowloon, Hong Kong, China}
\affiliation{New Cornerstone Science Laboratory, Department of Physics, Hong Kong University of Science and Technology, Hong Kong, China}

\begin{abstract}
We present a magnetic Bloch Landau-level (MBLL) formulation and solver for the Hofstadter spectra of continuum models on arbitrary two-dimensional Bravais lattices.
Working in a lattice-adapted oblique Landau gauge, we construct the basis functions explicitly in real space.
The solver then assembles the magnetic Hamiltonian directly from the multicomponent kinetic energy, including its momentum offsets, and the Fourier components of the periodic potential.
We apply the solver to scalar lattices, twisted bilayer graphene, and both $K$-valley and $M$-valley twisted dichalcogenide bilayers.
Comparison with the tight-binding Peierls solver of Shi \textit{et al.} establishes the field range over which the Wannier models reproduce the MBLL subbands.
For gapped systems, we use converged MBLL results at finite flux to benchmark the weak-field density-operator expansion of Gonze and Zwanziger.
\end{abstract}
\maketitle

\section{Introduction}

Landau fans and Hofstadter spectra in two-dimensional crystals show how Bloch bands split into magnetic subbands and where gaps open as the magnetic flux per unit cell varies~\cite{Harper1955,Langbein1969,Hofstadter1976,Kuehn1993}.
Whereas laboratory magnetic fields thread only a tiny fraction of a flux quantum $\Phi_0=h/e$ through an atomic unit cell, a moir\'e superlattice cell can enclose a flux of order $\Phi_0$ at the same field, bringing fractal magnetic subbands and gaps within experimental reach~\cite{Dean2013Hofstadter,Ponomarenko2013}.
Transport measurements resolve resistance minima and Hall plateaus~\cite{Ponomarenko2013,Dean2013Hofstadter,Moon2024NonlinearFan,Jiang2025FlatBandGaps,Zhang2026IsingDirac}, while thermodynamic measurements resolve gaps~\cite{Kometter2023Hofstadter,Wang2024ValleyChern}.
Together these observations reveal band degeneracies and topology in the density--field plane, as well as interaction-driven Chern insulators~\cite{Das2021SymmetryBroken,Xu2025MoTe2Transport,Hu2025Cascade} and correlated Hofstadter phases~\cite{Saito2021Hofstadter,Yu2022CorrelatedHofstadter,Foutty2025}.
Scanning tunneling spectroscopy further resolves fractal magnetic subbands locally~\cite{Nuckolls2025Spectroscopy} and images field-tuned correlated Chern insulators~\cite{He2026VisualizingChern}.

Theoretical approaches to Bloch electrons in a perpendicular magnetic field fall broadly into methods built on zero-field bands and methods that introduce minimal coupling into a continuum Hamiltonian before band projection.
In the weak-field regime, semiclassical (WKB) methods quantize closed orbits of the zero-field dispersion and can incorporate geometric phases and magnetic breakdown~\cite{Onsager1952,Alexandradinate_17PRL,Alexandradinate_18prb,Zakharov2024MagneticBreakdown}, as recently probed in moir\'e graphene~\cite{Bocarsly2024MagneticBreakdown,MandigoStoba2026Reorganization}.
For bands spanned by localized Wannier orbitals, the tight-binding (TB) Peierls substitution attaches a straight-bond magnetic phase to each zero-field hopping~\cite{Peierls1933,Luttinger1951,Hofstadter1976,Panati2003,Cornean2019Peierls}.
A compact orbital basis then makes flux scans of magnetic spectra and band topology inexpensive~\cite{HerzogArbeitman2020HofstadterTopology,Andrews2024,Shi2026}.
The bare substitution neglects magnetic phase variations across orbital overlaps~\cite{Higuchi2015RelativisticTB,Matsuura2016} and field-induced mixing with remote bands~\cite{WangVafek2023}.
It keeps the zero-field orbital shapes fixed, although Wannier orbitals constructed at finite field can vary with flux~\cite{Gabrovski2026}.
An alternative band-projected route uses magnetic translations of hybrid Wannier states to construct an efficient finite-field basis for a chosen band group~\cite{WangVafek2022,WangVafek2023}.
Atomistic TB calculations retain a much larger orbital basis.
Forming a magnetic supercell is therefore costly when the moir\'e cell is already large, as in small-angle twisted bilayer graphene (TBG)~\cite{Hasegawa2013PeriodicLandau,Wu2021LandauTopology,Rodrigues2024Atomistic}.

Low-energy continuum models reduce this cost by describing the moir\'e bands with only a few internal components~\cite{BistritzerMacDonald2011,Wu2019Skyrmion,Calugaru2025}.
The orbital magnetic field can then be introduced by minimal coupling before projection onto a selected group of moir\'e bands.
In continuum models, magnetic boundary conditions can be imposed on a real-space grid~\cite{Janecek2013}, and finite differences can accommodate spatially varying fields~\cite{Governale1998,LiLai2026MagneticBloch}.
Magnetic supercells also allow first-principles calculations in uniform fields~\cite{Cai2004MagneticSupercells,Lee2007MagneticSupercells,Lu2025FiniteMagneticFields}.
The recent open momentum-space method allows continuous field scans without constructing a magnetic supercell~\cite{Lian2020FragileLandau,Lian2021}.
In a truncated momentum basis, however, spurious states near the cutoff must be distinguished from the bulk spectrum~\cite{Lian2021}.

A basis of Landau levels (LLs) incorporates cyclotron motion directly.
At rational flux, magnetic translations organize the orbitals into magnetic Bloch states~\cite{Brown1964,Zak1964,Herzog2022}, and the periodic potential mixes LLs to produce magnetic subband gaps and their associated Hall responses~\cite{Pfannkuche1992Superlattice,Springsguth1997Hall}.
Such expansions have been applied to Bernal-stacked multilayer graphene~\cite{Koshino2011MultilayerLL} and extensively to moir\'e superlattices~\cite{BistritzerButterflies,Kindermann2011DiracComb,MoonKoshino2012,Chen2014DiracEdges,Chen2016ZeroEnergy,Hejazi2019,Zhang2019LandauDegeneracy,Crosse2020Hofstadter,Benlakhouy2022ChiralHofstadter,Imran2023Hofstadter,WangVafek2024CorrelatedChern,Kolar2024,Zhao2025SemiconductorHofstadter,Zhao2026CorrelatedHofstadter}.
A converged LL expansion retains field-induced mixing with remote continuum bands and provides a benchmark for few-band Peierls approximations~\cite{WangVafek2023}.

Here we construct a general magnetic Bloch Landau-level (MBLL) formulation and Python solver~\cite{MBLLsolver} for uniform magnetic fields on arbitrary two-dimensional Bravais lattices.
Using gauge-covariant cyclotron and guiding-center operators, we factorize the orbital matrix element of each potential harmonic into a cyclotron form factor and a magnetic translation acting on the guiding centers.
For explicit calculations, we adopt a lattice-adapted oblique Landau gauge~\cite{Hasegawa2013PeriodicLandau,Shi2026}.
The lattice geometry, flux, and magnetic momentum fix the orbital factors, while the zero-field model supplies the kinetic matrix polynomial, its momentum centers, and the Fourier components of the periodic matrix potential.
The same construction thus treats parabolic bands, Dirac cones, and higher-order dispersions with coupled layer, sublattice, or spin components.
We use the same convention as our companion TB solver~\cite{Shi2026}, so we can compare the continuum and Wannier--Peierls spectra point by point.
As the flux varies, the filling below an open gap traces a line in the Wannier diagram whose slope gives the occupied Chern number through the St\v{r}eda relation~\cite{Wannier1978,Streda1982,TKNN1982}.

\begin{figure*}[!tbp]
\centering
\includegraphics[width=\textwidth]{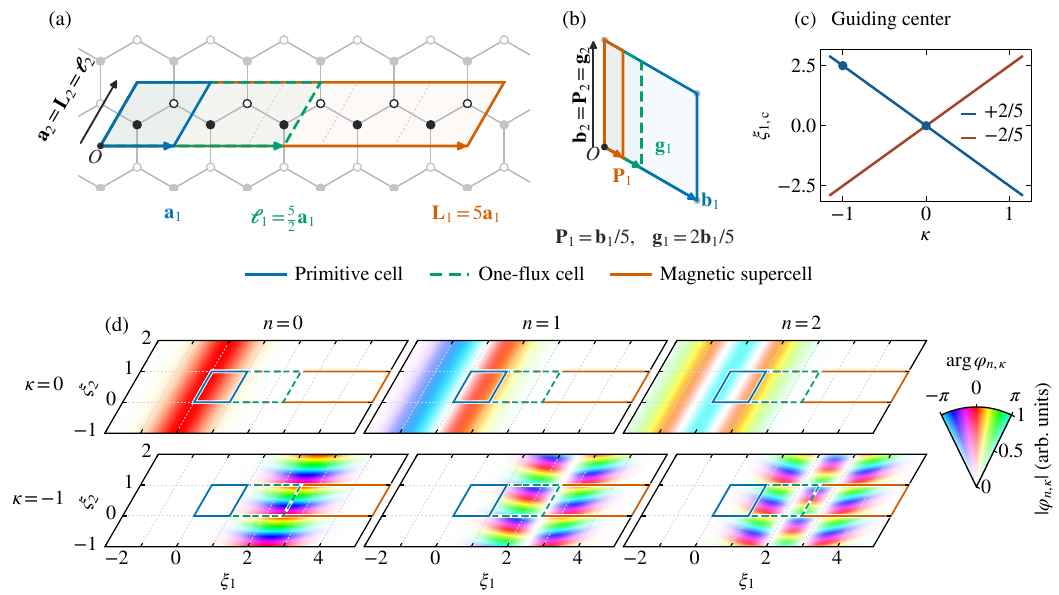}
\caption{Magnetic cells, guiding centers, and cylinder Landau orbitals.
At $\phi=p/q=2/5$, (a) shows the primitive cell (blue), one-flux cell (dashed green), and magnetic supercell (orange), and (b) shows their reciprocal cells.
Panel (c) plots the guiding center $\xi_{1,\rm c}=-\kappa/\phi$ against the unreduced cylinder momentum $\kappa$, with opposite slopes for $\phi=\pm2/5$.
The blue dots on the positive-field line identify the two rows of (d), which show the orbitals $\varphi_{n,\kappa}$ of Eq.~\eqref{eq:cylinder} at $\kappa=0,-1$ for $n=0,1,2$.
The axes $\xi_1,\xi_2$ are fractional coordinates along $\ba_1,\ba_2$.
The colormap gives the phase and magnitude of each orbital.}
\label{fig:cells}
\end{figure*}

As the field decreases, maintaining a fixed energy cutoff in the MBLL basis requires an increasing number of LLs.
For an insulator whose gap remains open, the occupied spectral projector provides another route to the ground-state charge density and orbital response.
Factoring out its straight-line magnetic phase restores primitive-cell periodicity and permits a recursive expansion in the field within the zero-field Bloch basis~\cite{Gonze2011}.
This formulation connects to work on quantum-geometric contributions to orbital susceptibility~\cite{Oh2024QuantumDistance,Venderbos2026} and on interaction effects in orbital magnetization and susceptibility~\cite{Zhu2026MeanFieldMagnetization,Parker2026OrbitalMagnetization,Kang2026OrbitalMagnetization,Huang2026Susceptibility,Ye2026OrbitalMagnetism}.
We verify the accuracy of the expansion against direct MBLL calculations at finite flux.

The structure of this paper is the following. Section~\ref{sec:finite} presents the MBLL formulation, from the construction of the magnetic basis to the labeling of spectral gaps.
In Sec.~\ref{sec:applications} we apply the solver to scalar lattices and moir\'e bilayers and compare the continuum spectra with Wannier--Peierls models.
Section~\ref{sec:weak} benchmarks the weak-field density-operator expansion against direct MBLL calculations.
We end the paper in Sec.~\ref{sec:discussion} with a discussion of possible extensions.

\section{Continuum model solver in a magnetic field}
\label{sec:finite}

\subsection{Magnetic unit cell, translations, and the magnetic Bloch theorem}
\label{sec:magnetictranslations}

We choose primitive vectors $(\ba_1,\ba_2)$ with cell area $S_0=(\ba_1\times\ba_2)_z>0$ [Fig.~\ref{fig:cells}(a)] and reciprocal vectors defined by $\bb_\mu\cdot\ba_\nu=2\pi\delta_{\mu\nu}$.
The model has $M$ internal components, which may be layers, sublattices, spins, valleys, or orbitals.
For an electron of charge $-e$ in a uniform field $\bB=\nabla\times\bA=B_z\bm e_z$, minimal coupling replaces the canonical wave vector $\hatk=-\ii\nabla_{\br}$ by $\bK=\hatk+(e/\hbar)\bA=\bm\pi/\hbar$, where $\bm\pi=-\ii\hbar\nabla_{\br}+e\bA$.
The zero-field and magnetic Hamiltonians are
\begin{align}
 H_0 &= T(\hatk)+V(\br), \label{eq:zeromodel}\\
 H_{\bA} &= T_o(\bK)+V(\br),\quad
 V(\br)=\sum_{\bG}V_{\bG}\ee^{\ii\bG\cdot\br},
 \label{eq:model}
\end{align}
where $T$ and $V_{\bG}$ are $M\times M$ matrices, $\bG=m_1\bb_1+m_2\bb_2$ with $m_1,m_2\in\mathbb Z$, and $V_{-\bG}=V_{\bG}^\dagger$.
At zero field, a plane wave with wave vector $\bk+\bG$ has kinetic matrix $T(\bk+\bG)$ for $\bk$ in the primitive Brillouin zone (BZ).
We adopt Weyl ordering~\cite{FujiiSuzuki2004,Mantoiu2004MagneticWeyl} for the kinetic operator $T_o(\bK)$ (Appendix~\ref{app:weylordering}).
The spin and orbital Zeeman couplings of the parent Bloch states add a term linear in $B_z$ to $H_{\bA}$.
We omit these couplings here and examine their effect on Landau-fan gaps in Appendix~\ref{app:zeeman}.

Although a Bravais lattice translation leaves both the periodic potential and the uniform magnetic field unchanged, it shifts the vector potential $\bA$ by a gradient, so its action on the wavefunction must include a compensating gauge phase.
Following the convention of Ref.~\cite{Shi2026}, the magnetic translation through a displacement $\bm R$ is generated by the guiding-center momentum $\bm\pi'$,
\begin{equation}
 \hat{t}_{\bA}(\bm R)=\ee^{-\ii\bm R\cdot\bm\pi'/\hbar},\quad
 \bm\pi'=\bm\pi-e\bB\times\br .
 \label{eq:magtransgenerator}
\end{equation}
The kinetic and guiding-center momenta satisfy
\begin{equation}
 [\pi_i,\pi'_j]=0,\quad
 [\pi_x,\pi_y]=-[\pi'_x,\pi'_y]=-\ii e\hbar B_z .
 \label{eq:basismomenta}
\end{equation}
The first relation ensures that $\hat{t}_{\bA}(\bm R)$ commutes with the kinetic energy.
A translation shifts the argument of $V$ by $-\bm R$, so lattice periodicity gives
\begin{equation}
 [\hat{t}_{\bA}(\ba_\mu),H_{\bA}]=0,\quad \mu=1,2 .
\label{eq:basistranslations}
\end{equation}

The commutator $[\pi'_x,\pi'_y]=\ii e\hbar B_z$ fixes the composition phase of two magnetic translations~\cite{Brown1964,Zak1964},
\begin{equation}
\begin{aligned}
 \hat{t}_{\bA}(\bm R)\hat{t}_{\bA}(\bm R')
 &=\ee^{-\ii e\bB\cdot(\bm R\times\bm R')/(2\hbar)}\,\hat{t}_{\bA}(\bm R+\bm R')\\
 &=\ee^{-\ii e\bB\cdot(\bm R\times\bm R')/\hbar}\,\hat{t}_{\bA}(\bm R')\hat{t}_{\bA}(\bm R),
\end{aligned}
 \label{eq:basisexchange}
\end{equation}
which therefore furnish a projective representation of the Bravais translation group.
Let $\Phi=B_zS_0$ be the signed magnetic flux through a primitive cell, with $s_B=\operatorname{sgn}(B_z)$ and dimensionless flux $\phi\equiv\Phi/\Phi_0$ in units of the flux quantum $\Phi_0=h/e$.
For nonzero rational flux $\phi=p/q$, with coprime integers $p$ and $q>0$, the primitive translations $\hat{t}_\mu\equiv\hat{t}_{\bA}(\ba_\mu)$ obey
\begin{equation}
 \hat{t}_1\hat{t}_2 =\ee^{-2\pi\ii p/q}\,\hat{t}_2\hat{t}_1,\quad
 \hat{t}_1^q \hat{t}_2 =\hat{t}_2\hat{t}_1^q .
\label{eq:primitivealgebra}
\end{equation}
For $q>1$ the primitive translations have no common eigenstate.
Coprimality makes $q$ the smallest positive power for which $\hat{t}_1^q$ commutes with $\hat{t}_2$.
Accordingly, $\LL_1=q\ba_1$ and $\LL_2=\ba_2$ span a magnetic supercell of area $qS_0$ [Fig.~\ref{fig:cells}(a)] whose translations satisfy $[\hat{t}_{\bA}(\LL_1),\hat{t}_{\bA}(\LL_2)]=0$ and $[\hat{t}_{\bA}(\LL_\mu),H_{\bA}]=0$.
By the magnetic Bloch theorem~\cite{Brown1964,Kohmoto1985}, each energy eigenspace therefore admits simultaneous eigenstates $\Psi_{\bk}$ labeled by the magnetic crystal momentum $\bk$,
\begin{equation}
 \hat{t}_{\bA}(\LL_\mu)\Psi_{\bk}
 =\ee^{-\ii\bk\cdot\LL_\mu}\Psi_{\bk}
 =\ee^{-2\pi\ii k_\mu}\Psi_{\bk},\quad \mu=1,2 .
 \label{eq:basisbloch}
\end{equation}
The reciprocal vectors $\PP_1=\bb_1/q$ and $\PP_2=\bb_2$ span the magnetic Brillouin zone (mBZ) in Fig.~\ref{fig:cells}(b), where $\bk=k_1\PP_1+k_2\PP_2$ with reduced coordinates $k_\mu=\bk\cdot\LL_\mu/(2\pi)\in[0,1)$.

The primitive translation $\hat{t}_1$ preserves both the energy and $k_1$.
Its action on $k_2$ follows from Eq.~\eqref{eq:primitivealgebra},
\begin{equation}
 \hat{t}_2 \hat{t}_1^j\Psi_{\bk}
 =\ee^{2\pi\ii jp/q}\,\hat{t}_1^j \hat{t}_2\Psi_{\bk}
 =\ee^{-2\pi\ii(k_2-jp/q)}\,\hat{t}_1^j\Psi_{\bk}.
\label{eq:primitivepartners}
\end{equation}
Each step shifts $k_2$ by $-p/q$ modulo one, and $q$ steps return the state with phase $\ee^{-2\pi\ii k_1}$.
Since $p$ and $q$ are coprime, the $q$ partners occupy the distinct momenta $\bk+m\PP_2/q$ ($m=0,\ldots,q-1$) and are orthogonal.
Together they form a $q$-dimensional irreducible representation of the magnetic translation group~\cite{Zak1964Irreps}.

A gauge transformation conjugates $H_{\bA}$ and $\hat{t}_{\bA}$ by the same unitary operator, so the Bloch phases in Eq.~\eqref{eq:basisbloch} are gauge invariant (Appendix~\ref{app:gauge}).
To write the magnetic Bloch conditions in real space, express $\br=\xi_1\ba_1+\xi_2\ba_2$ and choose the lattice-adapted \textit{oblique Landau gauge}~\cite{Hasegawa2013PeriodicLandau,Shi2026},
\begin{equation}
 \bA(\br)=\frac{\Phi}{2\pi}\xi_1\bb_2 ,
 \label{eq:gauge}
\end{equation}
which reduces to the standard Landau gauge $\bA=B_zx\bm e_y$ for a rectangular lattice.
In this gauge $\hat{t}_{\bA}(\LL_2)$ is an ordinary translation.
The magnetic Bloch relations~\eqref{eq:basisbloch} then take the form
\begin{equation}
\begin{aligned}
 \Psi_{\bk}(\xi_1,\xi_2+1)&=\ee^{2\pi\ii k_2}\Psi_{\bk}(\xi_1,\xi_2),\\
 \Psi_{\bk}(\xi_1+q,\xi_2)&=\ee^{2\pi\ii(k_1-p\xi_2)}\Psi_{\bk}(\xi_1,\xi_2).
\end{aligned}
\label{eq:bc}
\end{equation}

Before constructing the MBLL basis, we also define the \textit{one-flux cell} by dividing the magnetic supercell into $|p|$ equal strips along $\LL_1$ [Fig.~\ref{fig:cells}(a)]
\begin{equation}
 \bm\ell_1=\frac{\LL_1}{|p|},\qquad \bm\ell_2=\LL_2=\ba_2 .
 \label{eq:onefluxcell}
\end{equation}
Its reciprocal vectors are $\bm g_1=|p|\PP_1$ and $\bm g_2=\PP_2$, so its Brillouin zone covers $|p|$ copies of the mBZ [Fig.~\ref{fig:cells}(b)].
By Eq.~\eqref{eq:basisexchange}, the one-flux cell has the smallest area for which translations by $\bm\ell_1$ and $\bm\ell_2$ commute.
Translation by $\bm\ell_1$ need not preserve the lattice potential.

\subsection{Magnetic Bloch Landau-level basis}

We start with the ordinary Landau orbitals of an electron in a uniform field and form magnetic Bloch sums from their translates.
Let $\widehat K_\perp$ and $\widehat K_\parallel$ denote the components of $\bK$ in the frame $\bm e_\perp=\bb_1/|\bb_1|$, $\bm e_\parallel=\ba_2/|\ba_2|$.
The cyclotron ladder operators are
\begin{equation}
\begin{aligned}
 a&=\frac{\ellB}{\sqrt{2}}\bigl(s_B\widehat K_\parallel+\ii\widehat K_\perp\bigr),\\
 a^\dagger&=\frac{\ellB}{\sqrt{2}}\bigl(s_B\widehat K_\parallel-\ii\widehat K_\perp\bigr),
\end{aligned}
\label{eq:cyclotronladder}
\end{equation}
where $\ellB=\sqrt{\hbar/(e|B_z|)}$ is the magnetic length and $[a,a^\dagger]=1$ follows from Eq.~\eqref{eq:basismomenta}.
For an isotropic parabolic band in the uniform field, the eigenvalue $n=0,1,\ldots$ of $a^\dagger a$ labels the LL.

We first place the orbitals on a cylinder, imposing the $\xi_2$ boundary condition in Eq.~\eqref{eq:bc} and leaving $\xi_1$ unbounded.
In the oblique Landau gauge the ladder operators preserve the plane-wave dependence $\ee^{2\pi\ii\kappa\xi_2}$, and the boundary condition selects $\kappa-k_2\in\mathbb Z$, where $\kappa$ is the \textit{unreduced cylinder momentum} along $\ba_2$.
On such a plane wave, $\ba_2\cdot\bK/(2\pi)$ acts as multiplication by $\kappa+\phi\xi_1$.
The unreduced cylinder momentum $\kappa$ thus fixes the oscillator center $\xi_{1,\rm c}=-\kappa/\phi$ [Fig.~\ref{fig:cells}(c)].
Starting with $a\ket{0,\kappa}=0$, we obtain the cylinder LLs as
\begin{equation}
 \ket{n,\kappa}=\frac{(a^\dagger)^n}{\sqrt{n!}}\ket{0,\kappa}.
 \label{eq:cylinderfock}
\end{equation}
These are the usual LL wavefunctions in the absence of the lattice potential.
The lattice shear is $\gamma=(\ba_1\cdot\ba_2)/|\ba_2|^2$, and the orbital width is $w=\ellB/d$ in units of the line spacing $d=S_0/|\ba_2|$.
With $t=\xi_1-\xi_{1,\rm c}$ and $h_n$ the normalized Hermite function, the cylinder orbitals derived in Appendix~\ref{app:cylinderorbitals} read
\begin{equation}
 \varphi_{n,\kappa}(\br)=\braket{\br|n,\kappa}
   =\frac{\ee^{2\pi\ii\kappa\xi_2+\ii\pi\phi\gamma t^2}}
           {\sqrt{S_0w}}\,h_n(t/w).
 \label{eq:cylinder}
\end{equation}
For a given boundary phase $\ee^{2\pi\ii k_2}$, the allowed cylinder momenta are $\kappa=k_2+m$ with $m\in\mathbb Z$.
With the measure $S_0\,\dd\xi_1\dd\xi_2$ on $\mathbb R\times[0,1)$, the orbitals obey $\braket{n',k_2+m'|n,k_2+m}_{\rm cyl}=\delta_{n'n}\delta_{m'm}$.
Translation by $\bm\ell_1$ moves a cylinder orbital to the next guiding center without changing its LL index $n$.
Applying the translation law~\eqref{eq:cylindertranslation} to the orbitals in Eq.~\eqref{eq:cylinder} gives
\begin{equation}
 \hat{t}_{\bA}(j\bm\ell_1)\ket{n,k_2}=\ket{n,k_2-js_B},\quad j\in\mathbb Z .
 \label{eq:cylindershifts}
\end{equation}
As an example, for $\phi=2/5$, one such step takes the upper row of Fig.~\ref{fig:cells}(d) to the lower row, shifting the center by $5/2$ in $\xi_1$ and the cylinder momentum from $0$ to $-1$.
Advancing $k_2$ by one at fixed $m$ shifts the guiding center by $-1/\phi$ in $\xi_1$.
For an isolated LL this shift gives one winding of the Wilson-loop phase~\cite{PhysRevB.84.075119,Taherinejad2014WannierCenters} and Chern number $C_{\rm LL}=s_B$ (Appendix~\ref{app:basis}).

We can now form a Bloch sum of these translates at any momentum in the one-flux BZ.
The magnetic supercell spans $|p|$ one-flux periods along $\bm\ell_1$, so the momenta
\begin{equation}
 \widetilde{\bk}_r=\bk+r\PP_1,\qquad r=0,\ldots,|p|-1 ,
 \label{eq:foldedmomenta}
\end{equation}
all fold to the same $\bk$ in the mBZ [Fig.~\ref{fig:cells}(b)].
Each contributes one MBLL basis state at $\bk$,
\begin{equation}
\begin{aligned}
 \ket{\bk,n,r}
 &=\frac{1}{\sqrt{|p|}}\sum_{j\in\mathbb Z}
   \ee^{\ii\widetilde{\bk}_r\cdot j\bm\ell_1}\hat{t}_{\bA}(j\bm\ell_1)\ket{n,k_2}\\
 &=\frac{1}{\sqrt{|p|}}\sum_{j\in\mathbb Z}
   \ee^{2\pi\ii j(k_1+r)/|p|}\ket{n,k_2-js_B}.
\end{aligned}
 \label{eq:folded}
\end{equation}
At fixed $\bk$, integration over one magnetic supercell $[0,q)\times[0,1)$ with the same area measure gives $\braket{\bk,n',r'|\bk,n,r}=\delta_{n'n}\delta_{r'r}$ (Appendix~\ref{app:basis}).
One step by $\bm\ell_1$ gives the phase $\ee^{-2\pi\ii(k_1+r)/|p|}$, so translation by $\LL_1=|p|\bm\ell_1$ gives $\ee^{-2\pi\ii k_1}$ for every $r$.
Along $\LL_2$, all terms already have phase $\ee^{-2\pi\ii k_2}$.
The sum therefore satisfies both conditions in Eq.~\eqref{eq:basisbloch}.

Each LL thus contributes $|p|$ states per internal component at fixed $\bk$, while the $q$ partners in Eq.~\eqref{eq:primitivepartners} occur at distinct magnetic momenta.
In a TB description each orbital contributes $q$ states at a given $\bk$~\cite{Shi2026}.
In both cases a filled nondegenerate magnetic subband contributes $1/q$ electron per primitive cell.

Combining the orbitals with the internal states $\alpha=1,\ldots,M$ gives the complete basis $\ket{\bk,n,r,\alpha}$ at fixed $\bk$.
The kinetic term $T$ preserves $\bk$, $r$ but can mix oscillator indices $n$ and internal components $\alpha$.
The lattice potential $V$ can also mix the folded sectors $r$ when translation by $\bm\ell_1$ changes the potential.

\subsection{Matrix elements of the magnetic Hamiltonian in the MBLL basis}

To evaluate $\braket{\bk,n',r',\alpha|H_{\bA}|\bk,n,r,\beta}$, we express the kinetic operator $T_o(\bK)$ in terms of the ladder operators of Eq.~\eqref{eq:cyclotronladder} and decompose the position operator in each potential harmonic $\ee^{\ii\bG\cdot\br}$ as $\br=\widehat{\bm R}+\widehat{\bm\eta}$~\cite{Haldane2011}.
The cyclotron displacement $\widehat{\bm\eta}$ and guiding-center coordinate $\widehat{\bm R}$ satisfy
\begin{align}
 \widehat{\bm\eta}&=-s_B\ellB^2\,\bm e_z\times\bK,\quad
 \widehat{\bm R}=\br-\widehat{\bm\eta}, \label{eq:cyclotroncoordinates}\\
 [\widehat R_x,\widehat R_y]&=-[\widehat\eta_x,\widehat\eta_y]
 =\ii s_B\ellB^2,\quad [\widehat R_i,\widehat\eta_j]=0 .
 \label{eq:coordinatecommutators}
\end{align}
Because $[\widehat R_i,\widehat K_j]=0$, the two coordinates commute and each potential harmonic factorizes as
\begin{equation}
 \ee^{\ii\bG\cdot\br}
 =\ee^{\ii\bG\cdot\widehat{\bm\eta}}\,
  \ee^{\ii\bG\cdot\widehat{\bm R}} ,
 \label{eq:harmonicmatrix}
\end{equation}
where at fixed $\bk\in\text{mBZ}$ the first factor acts solely on the oscillator index $n$ and the second acts on the $|p|$ guiding-center sectors $r$ of Eq.~\eqref{eq:folded} (Appendix~\ref{app:llorbitals}).

The kinetic matrix follows by inverting Eq.~\eqref{eq:cyclotronladder},
\begin{equation}
 \widehat K_\perp=\frac{\ii(a^\dagger-a)}{\sqrt{2}\ellB},\qquad
 \widehat K_\parallel=\frac{s_B(a^\dagger+a)}{\sqrt{2}\ellB}.
 \label{eq:ladder}
\end{equation}
For example, an isotropic parabolic band $\hbar^2\bK^2/(2m)$ and a massless Dirac cone $\hbar v_F(\sigma_x\widehat K_x+\sigma_y\widehat K_y)$ take the forms
\begin{equation}
\begin{aligned}
 T_{\rm par}&=\frac{\hbar^2}{m\ellB^2}\left(a^\dagger a+\frac{1}{2}\right),\\
 T_{\rm D}&=\frac{\ii\sqrt{2}\hbar v_F}{\ellB}
 \big(\ee^{\ii s_B\vartheta}\sigma_{-s_B}a^\dagger
      -\ee^{-\ii s_B\vartheta}\sigma_{s_B}a\big),
\end{aligned}
\label{eq:kineticexamples}
\end{equation}
where $\vartheta$ is the angle from the Cartesian $x$ axis to $\bm e_\perp$ and $\sigma_\pm=(\sigma_x\pm\ii\sigma_y)/2$ act on the two Dirac components.
Reversing the field orientation exchanges $a^\dagger$ and $a$ in each off-diagonal Dirac entry.
In moir\'e models, different components often have kinetic energies centered at different wave vectors.
For a kinetic term expanded about $\bk_0$, the substitution $\bK\to\bK-\bk_0$ amounts to the oscillator shift
\begin{equation}
 a\to a-c,\quad a^\dagger\to a^\dagger-c^*,\quad
 c=\frac{\ellB}{\sqrt{2}}(s_B k_{0\parallel}+\ii k_{0\perp}).
 \label{eq:kineticshift}
\end{equation}
For a general ordered kinetic polynomial, we write $T_o=\sum_{u,v}L_{uv}(a^\dagger)^u a^v$ in normal order with internal matrices $L_{uv}$ derived in Appendix~\ref{app:matrix}, obtaining the oscillator block
\begin{equation}
 {\cal T}_{n'n}=\bra{n'}T_o\ket{n}=\sqrt{n'!\,n!}
 \sum_{s=0}^{\min(n,n')}\frac{1}{s!} L_{n'-s,n-s}.
 \label{eq:kinmatrix}
\end{equation}

To evaluate the guiding-center factor $\ee^{\ii\bG\cdot\widehat{\bm R}}$, we introduce the primitive guiding-center harmonics $X=\ee^{\ii\bb_1\cdot\widehat{\bm R}}$ and $Z=\ee^{\ii\bb_2\cdot\widehat{\bm R}}$.
On a cylinder orbital, $X$ measures the guiding center $\xi_{1,\rm c}=-\kappa/\phi$ through its phase and $Z$ shifts $\kappa$ by one.
Applying $X$ and $Z$ to the MBLL basis states in Eq.~\eqref{eq:folded} gives the shift and clock matrices acting on the sector state $\ket r=\ket{\bk,n,r}$ at fixed $\bk$ and $n$,
\begin{equation}
\begin{aligned}
 X\ket r&=\ee^{-2\pi\ii k_2/\phi}\ket{r+q},\\
 Z\ket r&=\ee^{2\pi\ii(k_1+r)/p}\ket r ,
\end{aligned}
\label{eq:clockshift}
\end{equation}
with $\ket{r+|p|}=\ket r$, satisfying $ZX=\ee^{2\pi\ii/\phi}XZ$.
For $\bG=m_1\bb_1+m_2\bb_2$, the commutator in Eq.~\eqref{eq:coordinatecommutators} gives
\begin{equation}
 D(\bG,\bk)\equiv\ee^{\ii\bG\cdot\widehat{\bm R}}
 =\ee^{\ii\pi m_1m_2/\phi}\,X^{m_1}Z^{m_2}.
 \label{eq:guidingweyl}
\end{equation}
Each harmonic thus has only one nonzero element per incoming sector $r$,
\begin{equation}
\begin{aligned}
 D_{r'r}(\bG,\bk)&=\delta^{(|p|)}_{r',r+qm_1}\ee^{\ii\Theta_{\bG}(\bk,r)},\\
 \frac{\Theta_{\bG}(\bk,r)}{2\pi}
 &=\frac{m_2(k_1+r)}{p}
 -\frac{m_1}{\phi}\left(k_2-\frac{m_2}{2}\right),
\end{aligned}
\label{eq:guiding}
\end{equation}
where the Kronecker delta is taken modulo $|p|$ and reduces to unity when $|p|=1$.

The cyclotron factor is an oscillator displacement,
\begin{equation}
\begin{aligned}
 F(\bG)&=\ee^{\ii\bG\cdot\widehat{\bm\eta}}=\exp[\ii(\zeta a+\zeta^*a^\dagger)],\\
 \zeta&=\frac{\ellB}{\sqrt{2}}
  \bigl(\bG\cdot\bm e_\perp+\ii s_B\bG\cdot\bm e_\parallel\bigr).
\end{aligned}
 \label{eq:cyclotrondisplacement}
\end{equation}
Its matrix elements are
\begin{equation}
\begin{aligned}
 &F_{n'n}(\bG)=\ee^{-|\zeta|^2/2}\\
 &\quad\times
 \begin{dcases}
  \sqrt{\frac{n!}{n'!}}\,(\ii\zeta^*)^{n'-n}\,
  L_n^{(n'-n)}(|\zeta|^2), & n'\ge n,\\
  \sqrt{\frac{n'!}{n!}}\,(\ii\zeta)^{n-n'}\,
  L_{n'}^{(n-n')}(|\zeta|^2), & n'<n ,
 \end{dcases}
\end{aligned}
 \label{eq:form}
\end{equation}
where $L_n^{(d)}(x)$ is the generalized Laguerre polynomial of degree $n$ and parameter $d$.
At zero momentum transfer $F_{n'n}(\bm0)=\delta_{n'n}$, while within the lowest LL the Gaussian envelope $F_{00}(\bG)=\exp(-|\bG|^2\ellB^2/4)$ suppresses large transfers as the cyclotron orbit averages the potential over a length of order $\ellB$.
Appendix~\ref{app:matrix} derives these phases and presents a numerically stable recurrence for evaluating Eq.~\eqref{eq:form} at large $n$.

Each potential harmonic $\ee^{\ii\bG\cdot\br}$ is diagonal in $\bk$ with orbital matrix element $F_{n'n}(\bG)D_{r'r}(\bG,\bk)$, so assembling the kinetic and potential contributions in the $(n,r,\alpha)$ basis gives the Hamiltonian matrix
\begin{equation}
\begin{aligned}
 H_{n'r'\alpha,nr\beta}(\bk)
 ={}&\delta_{r'r}[{\cal T}_{n'n}]_{\alpha\beta}\\
 &+\sum_{\bG}D_{r'r}(\bG,\bk)F_{n'n}(\bG)[V_{\bG}]_{\alpha\beta}.
\end{aligned}
\label{eq:full}
\end{equation}
The factors at $-\bG$ are the Hermitian conjugates of those at $\bG$.
In the complete oscillator basis Eq.~\eqref{eq:full} represents $H_{\bA}$ \textit{exactly}.
Its eigenvalues are the subband energies $E_\lambda(\bk)$, and its eigenvectors $v^\lambda(\bk)$ give the real-space spinors as linear combinations of the MBLL orbitals $\varphi_{n\bk r}(\br)=\braket{\br|\bk,n,r}$ of Eq.~\eqref{eq:coordinatefold},
\begin{equation}
\begin{aligned}
 \sum_{nr\beta}H_{n'r'\alpha,nr\beta}(\bk)v^\lambda_{nr\beta}(\bk)
    &=E_\lambda(\bk)\,v^\lambda_{n'r'\alpha}(\bk),\\
 \Psi_{\lambda\bk,\alpha}(\br)
    &=\sum_{nr}v^\lambda_{nr\alpha}(\bk)\varphi_{n\bk r}(\br).
\end{aligned}
\label{eq:eigenstate}
\end{equation}

In practical calculations, we retain the oscillator states $0\le n<N_\alpha^{\rm LL}$ on component $\alpha$.
At a given flux $\phi$, one can estimate the reference count $N^{\rm LL}$ by diagonalizing the kinetic block $\mathcal T$ in Eq.~\eqref{eq:kinmatrix}.
The basis should be large enough to represent all kinetic levels in the target window $[E_{\min},E_{\max}]$. Our flux scans use
$N^{\rm LL}=\max\{N_{\min}^{\rm LL},
\lceil c_{\rm LL}/|\phi|\rceil\}$,
where $\lceil x\rceil$ denotes the smallest integer not less than $x$,
$c_{\rm LL}$ is model dependent, and $N_{\min}^{\rm LL}$
sets the minimum basis size.
Multicomponent kinetic operators can require flavor-dependent LL cutoffs to avoid spurious low-energy states.
In a Dirac cone, for example, the kinetic term pairs $\ket{n}$ on one component with $\ket{n+1}$ on the other.
Equal cutoffs therefore leave the highest oscillator state of one component unpaired, creating a spurious zero mode alongside the physical $n=0$ level.
A periodic potential can mix this spurious mode into low-energy Hofstadter subbands, producing unphysical spectra.
Retaining one extra oscillator state on the component carrying the physical zero mode restores the pairing at the cutoff.
Appendix~\ref{app:flavorcutoffs} gives the general matching condition, a diagnostic for cutoff states, and numerical convergence tests.

Finally, by Sec.~\ref{sec:magnetictranslations} and Eq.~\eqref{eq:primitivepartners}, the $q$ degenerate partners $\hat{t}_1^j\Psi_{\bk}$ ($j=0,\ldots,q-1$) have momenta $(k_1,k_2-jp/q\bmod 1)$.
Since $p$ and $q$ are coprime, exactly one partner lies in the reduced strip $0\le k_1<1$, $0\le k_2<1/q$, which covers $1/q^2$ of the primitive BZ area.
Diagonalizing $H(\bk)$ on this strip therefore determines the entire subband spectrum~\cite{Shi2026}, and magnetic translations generate the eigenstates across the rest of the mBZ.

\subsection{Global gaps and their Chern numbers}
\label{sec:spectra}

A global gap is an energy interval free of states at every magnetic momentum in every independent channel (e.g., an uncoupled valley or spin channel).
The Wannier diagram records the filling of each such gap as a function of flux.
Within each decoupled channel $a$, we order the energies at each $\bk$ and evaluate the indirect gap above subband $j$ on the magnetic momentum mesh,
\begin{equation}
 \Delta E_j=\min_{\bk\in\text{mBZ}} E_{j+1}(\bk)-\max_{\bk\in\text{mBZ}} E_j(\bk).
 \label{eq:meshspectralgap}
\end{equation}
A positive $\Delta E_j$ defines a gap $(L_a,U_a)$ in channel $a$, where $L_a$ and $U_a$ are its lower and upper edges. The system is gapped only when the gaps of all channels overlap:
\begin{equation}
 L=\max_a L_a < U=\min_a U_a .
 \label{eq:commongap}
\end{equation}
For a chemical potential in this common gap, the occupied states in all channels contribute to the total filling and Chern number,
\begin{equation}
 \nu_{\rm occ}=\sum_a \nu_a,\qquad C_{\rm occ}=\sum_a C_a .
 \label{eq:sectorsums}
\end{equation}

At flux $\phi=p/q$, each filled subband contributes $1/q$ electron per primitive cell.
Counting $N_{\rm occ}$ subbands from the bottom of the spectrum thus gives $\nu_{\rm occ}=N_{\rm occ}/q$.
The count $N_{\rm occ}$ and the Chern number $C_{\rm occ}$ of these subbands satisfy the Diophantine equation~\cite{Wannier1978,TKNN1982,Dana1985,Shi2026}
\begin{equation}
 \begin{aligned}
 N_{\rm occ}&=pC_{\rm occ}+qS,\\
 \nu_{\rm occ}&=S+C_{\rm occ}\phi,\quad S,C_{\rm occ}\in\mathbb Z .
 \end{aligned}
 \label{eq:gapdiophantine}
\end{equation}
At a single flux $p/q$, however, the occupied count determines $C_{\rm occ}$ only modulo $q$, since shifting $(S,C_{\rm occ})\to(S-pm,C_{\rm occ}+qm)$ preserves $N_{\rm occ}$ for any integer $m$. A heuristic is the window condition $|C_{\rm occ}|\le q/2$, used in Ref.~\cite{Andrews2024} to label butterfly gaps, which selects the branch for all gaps of the nearest-neighbor Hofstadter model on a rectangular lattice~\cite{TKNN1982,Avron2014}.
On the nearest-neighbor honeycomb lattice, the window gives $-2$ for the third gap at $\phi=1/5$, even though that gap has Chern number $3$~\cite{Agazzi2014}.
Moreover, as $q$ varies along a flux scan, imposing the window independently at each flux can cause spurious jumps in the label of a gap that stays open.
We therefore select the integer branch separately in each channel by tracking the gap edges across neighboring fluxes.
At a single flux, overlaps of the occupied states around mBZ plaquettes resolve the modulo-$q$ ambiguity and give the same integers as gap tracking for the scalar-lattice gaps compared in Appendix~\ref{app:magneticbzchern}.

Along a connected gap in a flux scan, both $S$ and $C_{\rm occ}$ remain constant, so the filling traces a straight line in the Wannier diagram with extrapolated zero-field intercept $S$.
For any two distinct fluxes $\phi_1$ and $\phi_2$ on this line, its slope yields $C_{\rm occ}$ through the St\v{r}eda relation~\cite{Streda1982,Shi2026},
\begin{equation}
 C_{\rm occ}=\frac{\nu_{\rm occ}(\phi_2)-\nu_{\rm occ}(\phi_1)}{\phi_2-\phi_1}
 =\left.\frac{\partial\nu_{\rm occ}}{\partial\phi}\right|_{\mu\,\mathrm{in\ gap}} .
 \label{eq:magneticstreda}
\end{equation}
For an isolated group of subbands, subtracting the lower gap label from the upper one gives the total Chern number of the group.
Appendix~\ref{app:gapsewing} derives Eq.~\eqref{eq:gapdiophantine} and details the branch-selection rule used for all spectra shown here.

For spectra lacking a lower band edge, such as continuum valence-band or Dirac models, we measure the signed electron filling $\nu_{\rm rel}=(N_{\rm occ}-N_{\rm ref})/q$ relative to a flux-dependent reference count $N_{\rm ref}$ (e.g., at the charge neutrality point or the valence-band maximum).
Its slope defines the relative gap label $C_{\rm rel}=\partial_\phi\nu_{\rm rel}$.
Counting holes positively below the reference reverses the sign of the slope.
In the Wannier diagram, each point marks the flux and filling of a resolved gap with nonzero Chern number.
Its color identifies the corresponding gap in the Hofstadter spectrum, and its area is proportional to the gap width.

\subsection{Solver workflow and Wannier--Peierls interface}
\label{sec:workflow}

\begin{figure*}[t]
\centering
\includegraphics[width=\textwidth]{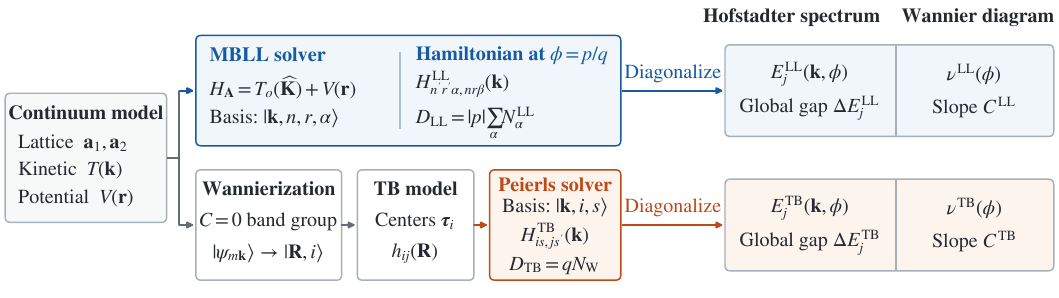}
\caption{Workflow of the MBLL solver and its comparison with a Peierls TB model derived from the same zero-field Hamiltonian.
At nonzero flux $\phi=p/q$ and magnetic momentum $\bk$, $D_{\rm LL}$ and $D_{\rm TB}$ are the matrix dimensions within one independent channel.
Here $N_\alpha^{\rm LL}$ counts the oscillator states retained on component $\alpha$, and $N_{\rm W}$ counts the Wannier orbitals per primitive cell obtained from the selected zero-field bands.
The subband energies determine the widths of the global gaps.
As $\phi$ varies, the filling $\nu(\phi)$ of an open gap traces a line in the Wannier diagram with slope $C_{\rm occ}$, or $C_{\rm rel}$ if filling is measured relative to a reference.}
\label{fig:workflow}
\end{figure*}

Figure~\ref{fig:workflow} summarizes how a continuum Hamiltonian enters the MBLL solver~\cite{MBLLsolver} and connects to the Peierls TB description.
The model is specified by the primitive vectors $(\ba_1,\ba_2)$, the kinetic polynomial $T(\bk)$, and the potential Fourier matrices $V_{\bG}$.
The internal indices can represent layer, sublattice, spin, or valley degrees of freedom, with conserved valleys or spins treated as independent channels.
At nonzero flux $\phi=p/q$ and fixed $\bk$, each oscillator state retained on component $\alpha$ has $|p|$ guiding-center labels $r$ in the MBLL basis $\ket{\bk,n,r,\alpha}$.
Retaining $N_\alpha^{\rm LL}$ oscillator states on component $\alpha$ gives a block of dimension $D_{\rm LL}=|p|\sum_\alpha N_\alpha^{\rm LL}$ with matrix elements $H^{\rm LL}_{n'r'\alpha,nr\beta}(\bk)$ given by Eq.~\eqref{eq:full}.
Diagonalization of this matrix yields the energies $E_j^{\rm LL}(\bk,\phi)$.
We then track the global gaps as the flux varies to determine their widths $\Delta E_j$, Chern labels $C_{\rm occ}$ or $C_{\rm rel}$, and filling trajectories $\nu(\phi)$.

The lower branch of Fig.~\ref{fig:workflow} constructs a Wannier Hamiltonian from the same continuum model for use with our TB solver~\cite{Shi2026}.
When a few localized orbitals capture the target bands, this route gives an inexpensive weak-field approximation.
We obtain the zero-field Bloch states $\ket{\psi_{m\bk}}$ for Wannierization by diagonalizing $H_0$ on a uniform $\bk$ mesh in the primitive BZ with the plane-wave cutoffs in Appendix~\ref{app:models}.
Constructing an orthonormal basis of exponentially localized Wannier orbitals for an isolated group of $N_{\rm W}$ bands requires the total Chern number of that group to vanish~\cite{Brouder2007}.
The resulting orbitals $\ket{\bm R,i}$ give the home-cell centers $\bm\tau_i$ and the hopping amplitudes $h_{ij}(\bm R)=\braket{\bm0,i|H_0|\bm R,j}$ (Appendix~\ref{app:peierls}).
In the same oblique gauge, the Peierls solver multiplies each hopping by the phase factor for the straight bond joining $\bm\tau_i$ and $\bm R+\bm\tau_j$.
In the magnetic Bloch basis $\ket{\bk,i,s}$, $i=1,\ldots,N_{\rm W}$ labels the Wannier orbital and $s=0,\ldots,q-1$ labels the primitive cell within the magnetic cell~\cite{Shi2026}.
The resulting matrix $H^{\rm TB}_{is,js'}(\bk)$ has dimension $D_{\rm TB}=qN_{\rm W}$ and yields the TB bands $E_j^{\rm TB}(\bk,\phi)$.

The three highest valence bands of $3.15^\circ$ AA-stacked twisted WSe$_2$ illustrate the zero-Chern-number requirement.
At zero field each has $C=+1$ in the $+K$ valley~\cite{Devakul2021WSe2,Xia2025WSe2}, so a single-valley Wannier model must include additional bands to cancel their total Chern number of $+3$.
The MBLL solver gives the magnetic spectrum directly (Sec.~\ref{sec:moirebilayers}).
When both routes apply, they share the lattice, flux, magnetic zone, and filling convention, so we match $E_j^{\rm LL}(\bk,\phi)$ and $E_j^{\rm TB}(\bk,\phi)$ at identical $(\bk,\phi)$ and compare gap widths and Chern labels along the Wannier diagram.
The converged MBLL spectrum thus provides a controlled benchmark for establishing the field range over which a Peierls model remains accurate (Sec.~\ref{sec:matched}).

\section{Applications of the continuum solver}
\label{sec:applications}

\begin{figure*}[t]
\centering
\includegraphics[width=\textwidth]{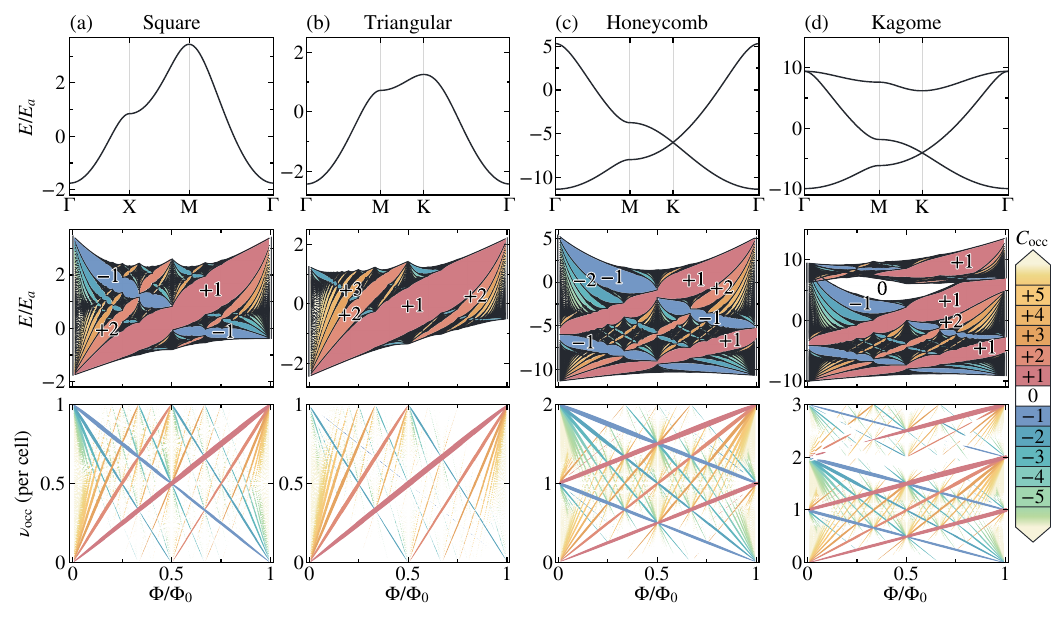}
\caption{Zero-field bands (top), Hofstadter spectra (middle), and Wannier diagrams (bottom) for four scalar lattice potentials with isotropic quadratic dispersion on (a) square, (b) triangular, (c) honeycomb, and (d) kagome lattices.
The square and triangular potentials have first-shell amplitude $V_0=3E_a$ (Appendix~\ref{app:models}), where $a$ is the lattice period and $E_a=\hbar^2/(m_ea^2)$ is the energy unit.
The honeycomb and kagome potentials have first-shell amplitude $V_1=10E_a$, with second-shell amplitude $V_2=5E_a$ in (d).
At nonzero flux $\phi=p/q$, the spectra display the lowest $q$ Hofstadter subbands in (a,b), $2q$ in (c), and $3q$ in (d), computed with maximum denominator $q_{\max}=100$ and Landau-level cutoff $N^{\rm LL}=\lceil48/|\phi|\rceil$.
Gap shading and integer labels indicate the occupied Chern number $C_{\rm occ}$, with $C_{\rm occ}=0$ shown in white and lighter shading extending beyond $|C_{\rm occ}|=5$.
The Wannier diagrams plot the primitive-cell filling $\nu_{\rm occ}$ of each resolved gap with $C_{\rm occ}\ne0$.
We scale point areas in proportion to gap width within each column, using the same maximum point area for all four columns.}
\label{fig:scalar}
\end{figure*}

\subsection{Scalar toy models}

We first apply the solver to the scalar lattices in Fig.~\ref{fig:scalar}.
Although all four models share the same quadratic kinetic energy, their lowest band groups contain different numbers of bands.
Each potential minimum contributes one localized orbital (Appendix~\ref{app:peierls}).
On the same triangular Bravais lattice, the triangular, honeycomb, and kagome potentials thus give one, two, and three low-energy bands, respectively.
Each magnetic subband carries $1/q$ state per primitive cell at flux $p/q$, so the square and triangular bands split into $q$ subbands, the honeycomb pair into $2q$, and the kagome group into $3q$.
The total filling of each group stays fixed as long as its bounding gap remains open, since the group has zero total Chern number.
The square and triangular spectra agree with Ref.~\cite{WangVafek2023}.

At weak field, the Landau fans reflect the zero-field dispersion.
The parabolic minimum at $\Gamma$ produces equally spaced LLs and gaps with successive integer Chern numbers in all four lattices.
In honeycomb and kagome, the two Dirac points at $K$ and $K'$ give a different fan centered at $\nu_{\rm occ}=1$ [Figs.~\ref{fig:scalar}(c,d)].
The zero modes and the valley degeneracy of the $\sqrt{n|B_z|}$ levels account for the odd-integer sequence $C_{\rm occ}=\pm1,\pm3,\ldots$.
The Wannier diagram also resolves gap labels.
For example, the triangular-lattice gap at $(\phi,\nu_{\rm occ})=(1/3,2/3)$ lies on the line $\nu_{\rm occ}=2\phi$, whose slope selects $C_{\rm occ}=2$ [Fig.~\ref{fig:scalar}(b)].

\begin{figure*}[!tbp]
\centering
\includegraphics[width=\textwidth]{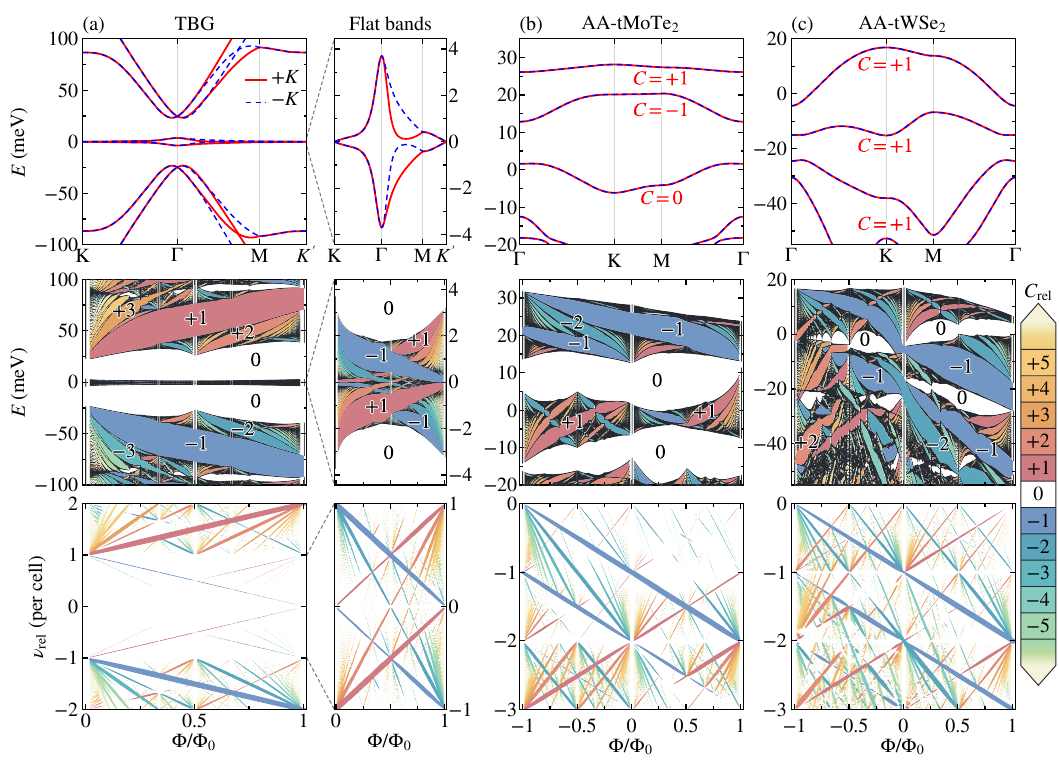}
\caption{Zero-field bands (top), Hofstadter spectra (middle), and Wannier diagrams (bottom) for (a) $1.05^\circ$ TBG ($\phi=1$ at $26.5$~T), (b) $3.15^\circ$ AA-tMoTe$_2$ ($116.5$~T), and (c) $3.15^\circ$ AA-tWSe$_2$ ($131.1$~T).
Solid red and dashed blue curves show the zero-field bands in valleys $+K$ and $-K$, respectively. In (b,c) we label the Chern numbers of the three topmost $+K$ bands.
Finite-field spectra are computed for one spin in valley $+K$, using $(N^{\rm LL},N^{\rm LL}+1)$ oscillators per layer with $N^{\rm LL}=\lceil50/|\phi|\rceil$ in (a) and $N^{\rm LL}=\lceil36/|\phi|\rceil$ per layer in (b,c).
The filling $\nu_{\rm rel}$ is measured per moir\'e cell from charge neutrality in TBG and from the valence-band maximum in AA-tMoTe$_2$ and AA-tWSe$_2$.
The right-hand panels in (a) zoom into the TBG flat bands.}
\label{fig:moire}
\end{figure*}

As the magnetic length approaches the lattice spacing, the LLs broaden and split into Hofstadter subbands~\cite{Gabrovski2026}.
The continuum spectrum is aperiodic in flux because the field sets both the cyclotron energy and the orbital size in lattice units.
Appendix~\ref{app:peierls} compares our MBLL spectrum for the square lattice with the spectrum obtained by applying our Peierls solver~\cite{Shi2026} to the corresponding one-band Wannier model.
At one flux quantum per cell, the continuum band bottom lies about $1.4E_a$ above its zero-field value [Fig.~\ref{fig:scalar}(a)].
In the Wannier model, all hoppings run along the lattice axes, so every closed hopping path encloses an integer number of cells.
At $\phi=1$ the accumulated Peierls phase around each such path is a multiple of $2\pi$, and the zero-field dispersion is recovered.
Section~\ref{sec:matched} examines how this approximation affects individual gaps.

\subsection{Moir\'e bilayers}
\label{sec:moirebilayers}

In the moir\'e bilayers, each layer has its own momentum center, and the kinetic energy can carry sublattice or spin indices.
We follow the spectra from the Dirac cones of graphene and the spin-locked $K$ valleys of semiconducting bilayers to the anisotropic $M$ valleys of twisted SnSe$_2$.

\subsubsection{Twisted bilayer graphene}

The two flat bands of $1.05^\circ$ TBG remain isolated throughout the flux range in Fig.~\ref{fig:moire}(a), with both gaps at least about $19$~meV over the sampled range.
Here the kinetic matrix contains a Dirac cone centered at the $K$ point of each layer, and the Fourier matrices couple the two layers in the Bistritzer--MacDonald model~\cite{BistritzerMacDonald2011,BistritzerButterflies}.
At fixed $B_z$, the rotation $C_{2z}$ exchanges the two valleys and reverses the magnetic momentum $\bk$.
The combined operation $C_{2z}\mathcal T$ reverses $B_z$ at fixed valley and $\bk$.
For each magnetic subband $j$, the orbital energies therefore satisfy
$ E_{j,-K}(-\bk,B_z)
 = E_{j,+K}(\bk,B_z)
 = E_{j,+K}(\bk,-B_z)$.
It thus suffices to compute the Hofstadter spectrum in valley $+K$ for nonnegative flux, as in Fig.~\ref{fig:moire}(a).

\begin{figure*}[!tbp]
\centering
\includegraphics[width=.96\textwidth]{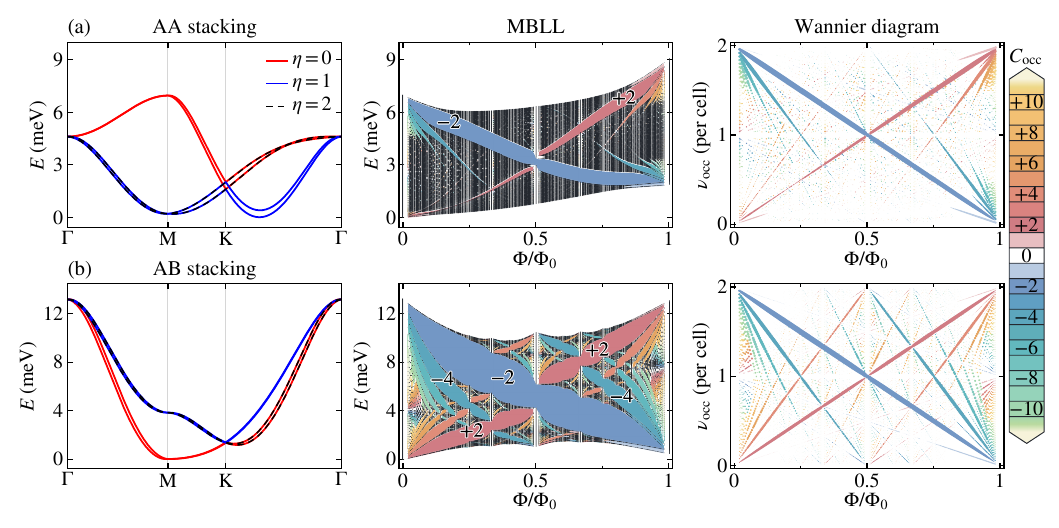}
\caption{Lowest conduction-band pair of $3.89^\circ$ twisted 1T-SnSe$_2$ ($\phi=1$ at $151.5$~T) for (a) AA-tSnSe$_2$ and (b) AB-tSnSe$_2$.
The left column shows the zero-field bands of the three $M$ valleys along the same momentum path, with $E=0$ at the conduction-band minimum.
The MBLL spectra (middle) and Wannier diagrams (right) retain both spins in valley $\eta=0$ and $N^{\rm LL}=\lceil36/|\phi|\rceil$ oscillators per layer--spin component.
Filling $\nu_{\rm occ}$ is counted from the conduction-band bottom.}
\label{fig:snse2}
\end{figure*}

The flat-band zoom in Fig.~\ref{fig:moire}(a) resolves Landau fans from both the parabolic band edges at $\Gamma$ and the two same-chirality Dirac points at charge neutrality.
The fan from neutrality has gaps with odd Chern numbers per spin and valley.
Near $\phi=1/2$ the combined bandwidth is about half its zero-field value, and narrow bands reappear at $\phi=1$~\cite{Herzog2022}.
The full spectrum shows an odd-integer fan in the remote bands, where coupling to the flat bands splits the doubly degenerate $\Gamma$ edges.
The gaps separating the flat pair from remote states allow us to compare two Wannier descriptions in Sec.~\ref{sec:matched}.

\subsubsection{\texorpdfstring{$K$}{K}-valley transition-metal dichalcogenides}

In the two $K$-valley dichalcogenides, the weak-field gap trajectories show how a Chern band gains or loses states as flux is applied [Figs.~\ref{fig:moire}(b,c)].
We consider parallel-stacked (AA) MoTe$_2$ and WSe$_2$ bilayers with twist angles near $3.15^\circ$, close to those studied in transport and optical measurements on twisted MoTe$_2$~\cite{Xu2025MoTe2Transport,Wang2025MoTe2Optics}.
Time reversal exchanges the two spin-locked valleys, so the orbital energies of each magnetic subband $j$ satisfy $E_{j,-K}(\bk,B_z)=E_{j,+K}(-\bk,-B_z)$.
Because these bilayers lack $C_{2z}$ symmetry, the two valley spectra can differ at fixed field.
We therefore plot the $+K$ spectrum for both signs of $\phi$ in Fig.~\ref{fig:moire}(b,c) to show the orbital valley splitting.

In AA-tMoTe$_2$~\cite{Jia2024MoTe2}, the two highest $+K$ valence bands have opposite Chern numbers.
With electron filling measured from the valence-band maximum, the gap below the first band follows $\nu_{\rm rel}=-1-\phi$ and the gap below the pair stays at $-2$ [Fig.~\ref{fig:moire}(b)].
The first band gains exactly the states lost by the second, leaving $1+\phi$ and $1-\phi$ states per cell, respectively.
This exchange depends on the zero-field Chern numbers, which can vary with the parametrization~\cite{Xu2025MoTe2Transport}.

\begin{figure*}[!tbp]
\centering
\includegraphics[width=\textwidth]{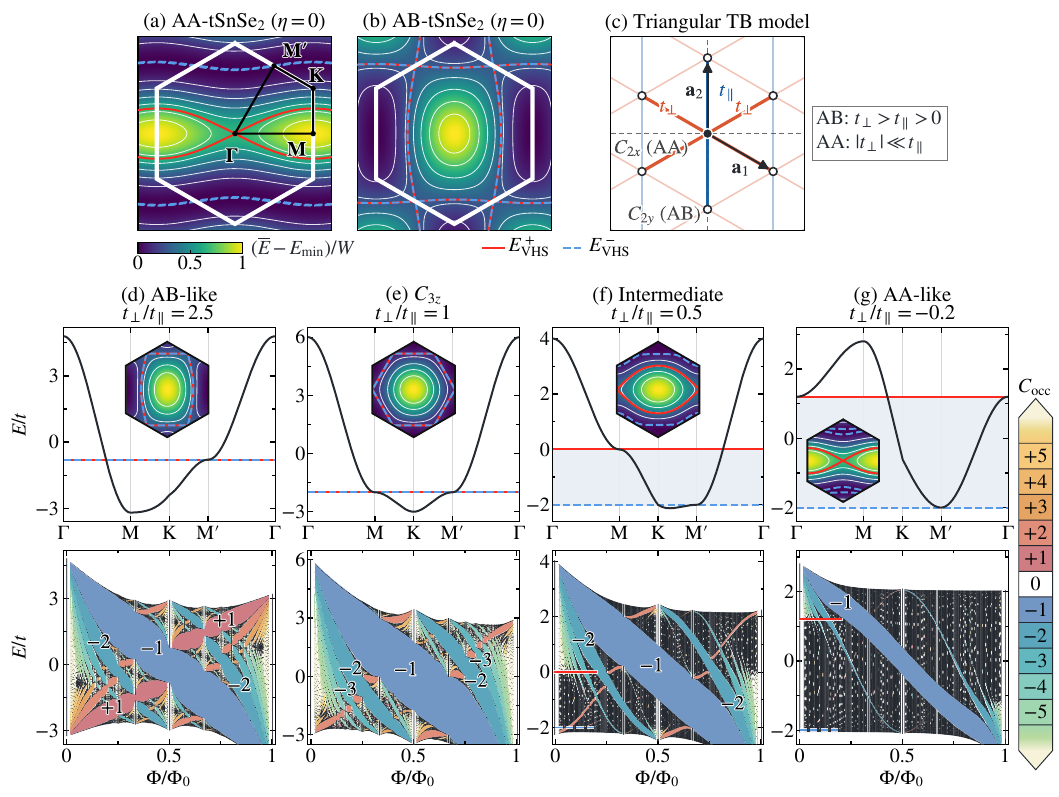}
\caption{Closed and open orbits in twisted 1T-SnSe$_2$ and an anisotropic triangular-lattice model.
Panels~(a,b) show the normalized pair-averaged dispersion $(\overline E-E_{\min})/W$ in one $M$ valley of AA- and AB-tSnSe$_2$, respectively, where $W$ is the bandwidth of $\overline E$.
The white hexagon outlines the first moir\'e Brillouin zone, and the black line in (a) marks the band path.
Solid red and dashed blue lines trace the upper and lower saddle contours, which coincide in energy for AB stacking.
Panel~(c) defines the chain hopping $t_\parallel$ and the oblique hopping $t_\perp$ of Eq.~\eqref{eq:anisotri}.
For the hopping ratios shown in (d)--(g), the middle row gives the zero-field dispersion and contours, and the bottom row gives the spectrum obtained from the TB solver~\cite{Shi2026}.
The shaded intervals in (f,g) lie between the two saddle energies and contain open orbits.
In (d)--(g), energies are in units of $t=\max(t_\parallel,|t_\perp|)$ and $q_{\max}=50$.}
\label{fig:snse2aniso}
\end{figure*}

In AA-tWSe$_2$, by contrast, the two highest valence bands each have $C=1$ in the $+K$ valley~\cite{Devakul2021WSe2,Xia2025WSe2}.
The gap below the pair therefore follows $\nu_{\rm rel}=-2-2\phi$ at weak field [Fig.~\ref{fig:moire}(c)].
Each band holds $1+\phi$ states per cell, so at positive flux the pair draws states from deeper bands.
This common response is consistent with the emergent magnetic field of the layer-pseudospin texture, which the applied field reinforces in one valley and weakens in the other~\cite{Wu2019Skyrmion,Devakul2021WSe2,Kolar2024}.
Appendix~\ref{app:tmd} gives the Hamiltonians for the two materials.

\subsubsection{\texorpdfstring{$M$}{M}-valley moir\'e bilayers}

Figure~\ref{fig:snse2} compares the spectra of AA- and AB-stacked twisted 1T-SnSe$_2$ at the same twist angle.
The AA reference has parallel layers, and the AB reference is obtained by rotating one layer by $180^\circ$ before twisting~\cite{Calugaru2025}.
\looseness=-1\relax Each layer contributes an anisotropic quadratic band centered at its own $M$ point, and we retain both spin states in each layer.
In this four-component basis, the Hamiltonian includes the layer offsets and spin-dependent tunneling (Appendix~\ref{app:snse2}).
The three $M$ valleys are related by $C_{3z}$ at fixed $B_z$, and time reversal relates opposite fields within each valley.
One valley therefore determines the orbital spectrum, with a factor of three in the total filling and Chern number.
Within a valley, the weak spin dependence of the tunneling leaves the two bands nearly degenerate, so the largest orbital gaps in Fig.~\ref{fig:snse2} have even Chern numbers.

AB stacking shows a richer pattern of gaps across the flux range, with Landau fans emerging from both edges of the lowest conduction pair at weak field.
In AA stacking the clearest fan descends from the band top.
The Wannier hopping amplitudes suggest an origin for this stacking dependence (Appendix~\ref{app:pointwisepeierls}).
In AA stacking, hopping is strong along the chains and weak between them, whereas in AB stacking the amplitudes along the two directions are closer in magnitude.
We isolate the effect of this anisotropy in a nearest-neighbor triangular model with hopping $t_\parallel$ along $\ba_2$ and $t_\perp$ along the two oblique directions [Fig.~\ref{fig:snse2aniso}(c)].
Its dispersion is
\begin{equation}
\begin{aligned}
 E(\bk)
 &=2t_\parallel\cos \theta_2+2t_\perp[\cos \theta_1+\cos(\theta_1+\theta_2)]\\
 &=2t_\parallel\cos \theta_2+4t_\perp\cos\!\left(\theta_1+\frac{\theta_2}{2}\right)\cos\!\left(\frac{\theta_2}{2}\right),
\end{aligned}
\label{eq:anisotri}
\end{equation}
where $\theta_i=\bk\cdot\ba_i$.
With AB-like hopping, the spectrum shows a hierarchy of gaps [Fig.~\ref{fig:snse2aniso}(d)].
As the hopping between chains weakens toward the quasi-one-dimensional AA limit, most secondary gaps narrow, leaving broad regions of nearly continuous spectrum [Fig.~\ref{fig:snse2aniso}(f,g)].
Changing the hopping ratio alone thus captures the qualitative contrast in Fig.~\ref{fig:snse2} over most of the flux range.
Agreement with the continuum spectra is roughly quantitative at low flux, while the gap patterns differ near $\phi=1$.

The zero-field contours show which energies support LLs at weak field.
A closed orbit encloses a finite area in momentum space and supports semiclassical quantization~\cite{Onsager1952}.
Such orbits can open when contours reconnect at a Van Hove saddle~\cite{VanHove1953,Lifshitz1960}.
In Eq.~\eqref{eq:anisotri} the oblique hopping contribution vanishes along $\theta_2=\pi$, fixing one saddle energy at $-2t_\parallel$.
For $t_\parallel>0$ and $0<|t_\perp/t_\parallel|<1$, the other saddle lies higher, at $2t_\parallel-4|t_\perp|$.
The saddle energies coincide in the AB-like and isotropic models [Fig.~\ref{fig:snse2aniso}(d,e)].
Reducing $|t_\perp/t_\parallel|$ below unity separates the saddles and widens the energy window of open orbits [Fig.~\ref{fig:snse2aniso}(f,g)].

In the AA continuum model, the contours of the pair-averaged dispersion $\overline E(\bk)=[E_1(\bk)+E_2(\bk)]/2$ are open between the saddles at about $0.2$ and $4.6$~meV [Fig.~\ref{fig:snse2aniso}(a)].
These orbits wind across the BZ without enclosing a finite area, accounting for the dense weak-field spectrum over roughly two-thirds of the bandwidth of $\overline E$.
Near the lower saddle the individual bands retain shallow electron pockets that can support a few LLs.
Above the upper saddle, closed hole orbits give rise to the prominent fan from the band top.
In AB stacking the two symmetry-related saddles have the same energy [Fig.~\ref{fig:snse2aniso}(b)].
Closed electron pockets around $M$ below this energy reconnect into closed hole pockets around $\Gamma$ above it, so LLs form on both sides and fans emerge from both band edges.

\subsubsection{Zeeman coupling and total-filling gaps}

A gap in a single valley is visible at total filling only if every spin and valley channel has a gap at the same energy.
Adding the spin and parent-band orbital moments to the orbital spectra above shifts the different channels relative to one another.
When components with unequal moments hybridize, as in spin-textured heterobilayers~\cite{Zhang2021SpinTextured}, Zeeman coupling can also modify the gaps within a channel.
In AA-tMoTe$_2$, these shifts close the common gap at two holes per cell near $14$~T.
In AA-tWSe$_2$, by contrast, orbital broadening offsets the relative valley shift, so the corresponding gap stays open.
Appendix~\ref{app:zeeman} gives the total-filling fans, including spin splitting in TBG and twisted SnSe$_2$.

\subsection{Benchmarking Peierls TB models}
\label{sec:matched}

\begin{figure}[t]
\centering
\includegraphics[width=\columnwidth]{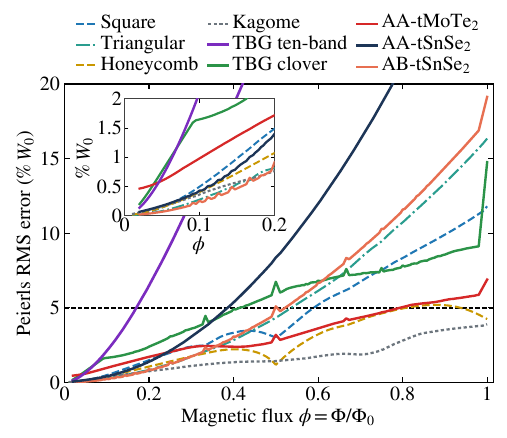}
\caption{RMS energy difference between bare Peierls and MBLL subbands of equal rank at the same magnetic momentum, normalized to the zero-field bandwidth $W_0$ in Table~\ref{tab:peierls}.
Dashed and dotted lines denote scalar lattices, and solid lines denote moir\'e bilayers.
The inset expands the weak-field region, and the horizontal dashed line marks $5\%$ of $W_0$.
At $\phi=1$, the TBG ten-band and AA-tSnSe$_2$ curves reach about $57\%$ and $34\%$ of $W_0$, respectively, beyond the plotted range.}
\label{fig:peierlsrms}
\end{figure}

The continuum spectra allow us to test a zero-field Wannier model against both the magnetic subband energies and gaps.
In bare Peierls substitution the zero-field orbitals and hopping magnitudes stay fixed, and each hopping acquires a magnetic phase along the bond between Wannier centers~\cite{Shi2026}.
This approximation omits changes in orbital shape and magnetic couplings associated with the finite extent of the orbitals~\cite{Panati2003,Matsuura2016,Gabrovski2026}.
Table~\ref{tab:peierls} gives the orbital radii, hopping ranges, and remote-band gaps for the models we compare.
At each flux, we pair Peierls and MBLL levels by energy rank at the same magnetic momentum.
Figure~\ref{fig:peierlsrms} plots their root-mean-square (RMS) energy difference in units of the zero-field bandwidth $W_0$.

For all four scalar lattices the RMS error stays below $1.5\%$ of the bandwidth up to $\phi=0.2$ [Fig.~\ref{fig:peierlsrms}, inset].
At half flux, however, the square-lattice Peierls model misses a continuum gap of about $17\%$ of $W_0$ even though its overall RMS energy error is only about $3\%$ of $W_0$ (Appendix~\ref{app:pointwisepeierls}).
At zero field the square-lattice Hamiltonian separates in $x$ and $y$, so hoppings along diagonals vanish.
The field couples motion along the two directions and generates the diagonal couplings that open the continuum gap~\cite{Gabrovski2026,WangVafek2023}.

\begin{table}[t]
\caption{Zero-field Wannier parameters for the comparisons in Fig.~\ref{fig:peierlsrms}.
Columns give the mean Wannier RMS radius $\bar\sigma$, the hopping-weighted RMS bond length $d_{\rm rms}$, the target bandwidth $W_0$, and the indirect gap $\Delta_{\rm rem}$ to the nearest remote band in units of $W_0$.
Lengths are measured in units of the lattice or moir\'e period $a$.
Both TBG rows use the central flat pair as the target.}
\label{tab:peierls}
\centering
\begin{tabular*}{\columnwidth}{@{\extracolsep{\fill}}lcccc@{}}
\toprule
Model & $\bar\sigma/a$ & $d_{\rm rms}/a$ & $W_0$ & $\Delta_{\rm rem}/W_0$ \\
\midrule
Square & $0.363$ & $1.02$ & $5.20\,E_a$ & $0.65$ \\
Triangular & $0.302$ & $1.02$ & $3.69\,E_a$ & $2.06$ \\
Honeycomb & $0.258$ & $0.60$ & $16.65\,E_a$ & $0.33$ \\
Kagome & $0.253$ & $0.54$ & $19.36\,E_a$ & $0.34$ \\
\midrule
TBG ten-band & $0.478$ & $0.42$ & $7.4$~meV & $2.63$ \\
TBG clover & $0.689$ & $1.85$ & $7.4$~meV & $2.63$ \\
AA-tMoTe$_2$ & $0.255$ & $0.60$ & $34.29$~meV & $0.19$ \\
AA-tSnSe$_2$ & $0.268$ & $1.01$ & $6.96$~meV & $5.06$ \\
AB-tSnSe$_2$ & $0.274$ & $1.01$ & $13.17$~meV & $3.06$ \\
\bottomrule
\end{tabular*}
\end{table}

The two TBG models describe the same flat bands, yet their RMS errors reach $5\%$ of the bandwidth at different fluxes, $\phi\simeq0.17$ for the ten-band model and $\phi\simeq0.42$ for the clover model.
The clover Wannier orbitals have three lobes~\cite{Koshino2018Wannier,Kang2018Wannier} and a broader charge distribution than the orbitals in the ten-band model~\cite{Po2019Faithful} (Table~\ref{tab:peierls} and Appendix~\ref{app:orbitalhoppings}).
The ten-band basis includes remote bands tens of meV from the flat pair.
The off-diagonal position matrix elements between the flat and remote bands contribute more to the velocity as the band separation grows.
Bare Peierls substitution omits these matrix elements.
As a result, the Peierls spectrum underestimates the remote--flat gap and spreads the central subbands over too wide an energy range (Appendix~\ref{app:pointwisepeierls}).

In AA-tMoTe$_2$, most of the discrepancy arises in the third valence band, which lies close to a lower band excluded from the Wannier model.
The upper pair agrees more closely with the continuum spectrum.
In twisted SnSe$_2$, the dominant difference at high flux is instead an upward shift of the whole conduction pair from continuum Landau diamagnetism (Appendix~\ref{app:pointwisepeierls}).
At $\phi=1$ its mean energy lies about $2.3$~meV above the Peierls result in both stackings.
This shift is a larger fraction of the bandwidth in AA stacking, which accounts for its larger relative error in Fig.~\ref{fig:peierlsrms}.

\section{Weak-field density matrix and orbital susceptibility of gapped insulators}
\label{sec:weak}

At weak fields, a fixed wave-number cutoff requires $N^{\rm LL}\propto |B_z|^{-1}$ oscillator states per component for both parabolic and Dirac bands.
At flux $\phi=p/q$, each oscillator state has $|p|$ guiding-center labels, so the Hamiltonian dimension at each magnetic momentum scales as $D_{\rm LL}=|p|\sum_\alpha N_\alpha^{\rm LL}\propto q$.
Dense diagonalization of each block therefore costs $O(q^3)$, which scales as $|B_z|^{-3}$ along the commonly used weak-field sequence $|\phi|=1/q$.
For an insulator whose gap stays open from zero field, the periodic density-operator expansion of Gonze and Zwanziger~\cite{Gonze2011} gives the local density and ground-state energy in the zero-field Bloch basis.
We use finite-field MBLL densities and energies to test how far this expansion captures the density redistribution and magnetic response.

\subsection{Periodic density-operator expansion and ground-state observables}

At zero temperature, the projector $P_B=\Theta(\mu-H_{\bA})$ selects the states below a chemical potential $\mu$ in a bulk gap.
One can likewise project onto an isolated group of bands by following its bounding gaps.
Magnetic translations change the phase of the kernel of $P_B$ when both spatial arguments shift by a lattice vector.
For $P_B$, $H_{\bA}$, or any operator $O_B$ invariant under magnetic translations, removing the straight-line Peierls phase gives the primitive-cell-periodic kernel~\cite{Essin2010,Gonze2011}
\begin{equation}
\begin{aligned}
 \overline{O}_B(\br,\br')&=\ee^{-\ii\theta_{\bA}(\br,\br')}O_B(\br,\br'),\\
 \theta_{\bA}(\br,\br')&=-\frac{e}{\hbar}\int_{\br'}^{\br}\bA\cdot\dd\bm l,
\end{aligned}
\label{eq:strip}
\end{equation}
satisfying $\overline{O}_B(\br+\bm R,\br'+\bm R)= \overline{O}_B(\br,\br')$. The resulting Bloch matrix acts in the same plane-wave basis $\ee^{\ii(\bk+\bG)\cdot\br}$ at every field and has the expansion $\overline{O}_B(\bk)=\sum_{n=0}^{N}B_z^n O_n(\bk)+O(B_z^{N+1})$.
For the Hamiltonians considered here, $\overline{H}_B(\bk)=H_0(\bk)$ (Appendix~\ref{app:projector}).
In this subsection, we consider only the orbital response to the magnetic field and omit the spin Zeeman coupling.

The field enters the product of two kernels through the flux enclosed by their two straight paths and the direct return path [Eq.~\eqref{eq:triangle}].
Expanding this triangle phase gives a magnetic correction $\mathcal B_s$ of order $s$ to the product of the Bloch matrices.
Let $X_i$ and $Y_j$ denote the weak-field expansion coefficients of the periodic parts of $X_B$ and $Y_B$, respectively.
The periodic part of the operator product $X_B Y_B$ then has the expansion
\begin{equation}
\begin{aligned}
 \overline{X_B Y_B}
 &=\sum_{n=0}^N B_z^n\sum_{i+j+s=n}\mathcal B_s(X_i,Y_j)
   +O(B_z^{N+1}),\\
 \mathcal B_1(X,Y)
 &=-\frac{\ii e}{2\hbar}
   \bigl(\partial_x X\,\partial_y Y-\partial_y X\,\partial_x Y\bigr),
\end{aligned}
\label{eq:magprod}
\end{equation}
where $i,j,s$ are nonnegative integers, $\mathcal B_0(X,Y)=XY$, and $\partial_\mu$ denotes differentiation with respect to $k_\mu$.
The derivatives act on Cartesian momentum components in the fixed plane-wave basis [Eqs.~\eqref{eq:omega} and~\eqref{eq:productstep}].

Expanding $P_B^2=P_B$ and $[H_{\bA},P_B]=0$ with the magnetic product~\eqref{eq:magprod} gives $P_0P_n+P_nP_0-P_n=D_n$ and $[H_0,P_n]=A_n$ at order $n\ge1$.
The sources depend on lower-order projectors and known Hamiltonian coefficients [Eq.~\eqref{eq:sources} in Appendix~\ref{app:projector}].
In the eigenbasis of $H_0(\bk)$, let $\varepsilon_{l\bk}$ be the energy of band $l$ and $f_l=1$ or $0$ according to whether $l$ belongs to the target subspace or its complement.
Idempotency fixes the matrix elements of $P_n$ within each subspace through $D_n$, while commutation with the Hamiltonian fixes those across the gap through $A_n$,
\begin{equation}
 (P_n)_{lm}=
 \begin{cases}
  (D_n)_{lm}, & f_l=f_m=1,\\
  -(D_n)_{lm}, & f_l=f_m=0,\\
  (A_n)_{lm}/(\varepsilon_{l\bk}-\varepsilon_{m\bk}), & f_l\ne f_m .
 \end{cases}
 \label{eq:psolve}
\end{equation}
Appendix~\ref{app:projector} also derives the momentum derivatives needed at higher orders.

Tracing the diagonal of the real-space projector over internal components gives the local density.
At coincident points the Peierls phase vanishes, so the Fourier components of the density follow directly from $P_n$ in the plane-wave basis,
\begin{equation}
\begin{aligned}
 \rho_{\le N}(\br)&=\sum_{n=0}^N B_z^n\sum_{\bQ}\ee^{\ii\bQ\cdot\br}\rho_{n,\bQ},\\
 \rho_{n,\bQ}&=\int_{\rm BZ}\frac{\dd^2k}{(2\pi)^2}
  \sum_{\bG}\Tr[P_n(\bk)]_{\bG+\bQ,\bG}.
\end{aligned}
\label{eq:local}
\end{equation}
Integrating the density over one cell selects $\bQ=\bm0$ and recovers the St\v{r}eda filling $\nu_S(\phi)=\nu_S(0)+C_S\phi$ of the isolated band group $S$ [Eq.~\eqref{eq:magneticstreda}].
The nonuniform components describe how charge redistributes within the cell even when its total stays fixed.
Equation~\eqref{eq:kernel} gives the corresponding density matrix at distinct points.

The same projector gives the energy $u_S$ per primitive cell and the grand potential per area $\omega(\mu,B_z)=[u_S-\mu\nu_S]/S_0$.
For an emptied group of valence bands, its contribution to the electron grand potential carries an overall minus sign relative to the filled valence sea.
For purely orbital coupling, integrating the magnetic product over the BZ removes its derivative terms [Eq.~\eqref{eq:bztrace}].
The coefficients of $u_S(\phi)=\sum_n u_n\phi^n$ are then $u_n=(\Phi_0/S_0)^n\av{\Tr(H_0 P_n)}{BZ}$, with $\av{X}{BZ}=S_0\int_{\rm BZ}\dd^2k\,X/(2\pi)^2$.
The linear and quadratic energy coefficients determine the zero-field orbital magnetization and 2D sheet susceptibility~\cite{XiaoShiNiu2005,Gonze2011},
\begin{equation}
\begin{aligned}
 M_{\rm orb}(\mu)&=-\left.\partial_{B_z}\omega\right|_0
  =-\frac{u_1}{\Phi_0}+\frac{e}{h}C_S\mu,\\
 \chi_{\rm orb}^{2{\rm D}}&=-\left.\partial_{B_z}^2\omega\right|_0
  =-\frac{2S_0}{\Phi_0^2}\,u_2 .
\end{aligned}
\label{eq:sheetorbital}
\end{equation}
At finite field the differential susceptibility measures the local curvature at $B_z$, and the symmetric secant susceptibility samples the energy at $0$ and $\pm B_z$.
Along an open gap the filling is linear in field, so both can be obtained from the subspace energy alone,
\begin{equation}
\begin{aligned}
 \chi_{\rm diff}(\phi)&=-\partial_{B_z}^2\omega
  =-\frac{S_0}{\Phi_0^2}\,\partial_\phi^2 u_S(\phi),\\
 \chi_{\rm eff}(\phi)&=-\frac{S_0}{\Phi_0^2}\,
  \frac{u_S(\phi)+u_S(-\phi)-2u_S(0)}{\phi^2}.
\end{aligned}
\label{eq:finitechi}
\end{equation}
Both quantities approach $\chi_{\rm orb}^{2{\rm D}}$ at zero field.
The symmetric difference cancels the odd powers of field in the energy, whereas the differential response of a single valley can distinguish opposite field directions.
The energy curvature enters field-tuned phase competition in moir\'e systems.
Field-dependent compressibility gives access to magnetization via $\partial_\mu M=\partial_{B_z}n$~\cite{Foutty2025}, and nano-SQUID magnetometry probes orbital magnetization~\cite{Tschirhart2021,Grover2022,Redekop2024}.

\subsection{Benchmarks across scalar and moir\'e insulators}
\label{sec:densitybench}

\begin{figure*}[t]
\centering
\includegraphics[width=\textwidth]{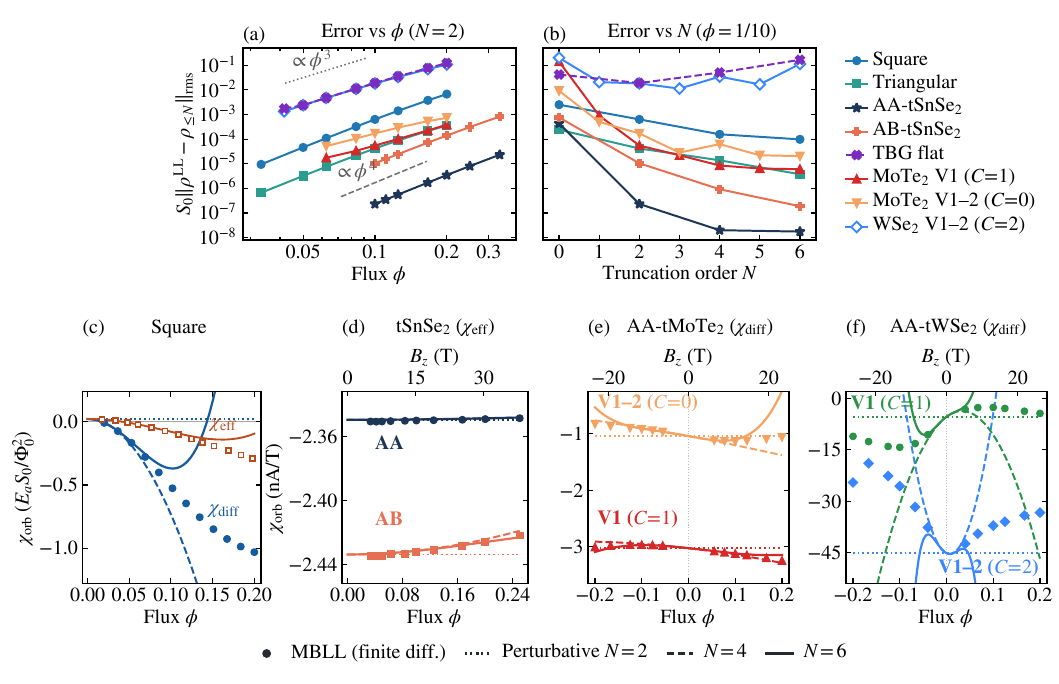}
\caption{MBLL benchmarks for the weak-field expansion in scalar lattices ($V_0=3E_a$), $3.89^\circ$ tSnSe$_2$, $1.05^\circ$ TBG, and $3.15^\circ$ tMoTe$_2$ and tWSe$_2$.
Panel~(a) shows the second-order density error $S_0\|\rho^{\rm LL}-\rho_{\le2}\|_{\rms}$ versus positive flux, with $\phi^3$ (dotted) and $\phi^4$ (dashed) as slope guides.
Panel~(b) plots $S_0\|\rho^{\rm LL}-\rho_{\le N}\|_{\rms}$ at fixed $\phi=+1/10$ for orders up to $N=6$.
In (c--f), symbols are susceptibilities from MBLL energies and dotted, dashed, and solid lines are expansions through $N=2$, $4$, and $6$, respectively.
Panel~(c) shows $\chi_{\rm diff}$ (blue) and $\chi_{\rm eff}$ (orange, $N=6$ and MBLL) for the square lattice in units of $E_a S_0/\Phi_0^2$.
Panel~(d) gives $\chi_{\rm eff}$ for one $M$-valley Kramers pair in each SnSe$_2$ stacking.
Panels~(e,f) give $\chi_{\rm diff}$ in the $+K$ valley of AA-tMoTe$_2$ and AA-tWSe$_2$, respectively.
V1 denotes the highest valence band and V1--2 the two highest bands taken together.
The moir\'e panels give the sheet susceptibility in nA/T and the field in teslas on the upper axes.}
\label{fig:densities}
\end{figure*}

At the fixed flux of Fig.~\ref{fig:densities}(b), increasing the order of the density expansion improves agreement with MBLL in twisted SnSe$_2$ but eventually worsens it in TBG.
In each case we compare the same isolated band group $S$ in the two calculations.
At $\phi=p/q$, its St\v{r}eda filling fixes the number of MBLL subbands to $N_S(\phi)=q\nu_S(0)+pC_S$.
Their wavefunctions and energies give the local density and the energy per primitive cell, respectively,
\begin{equation}
\begin{aligned}
 \rho^{\rm LL}(\br,\phi)&=\sum_{\lambda\in S(\phi)}\av{
  \|\Psi_{\lambda\bk}(\br)\|^2}{mBZ},\\
 u^{\rm LL}(\phi)&=\frac{1}{q}\sum_{\lambda\in S(\phi)}\av{
  E^{\rm LL}_{\lambda\bk}(\phi)}{mBZ},
\end{aligned}
\label{eq:llrho}
\end{equation}
where $\av{X}{mBZ}=|{\rm mBZ}|^{-1}\int_{\rm mBZ}\dd^2k\,X$ includes all $q$ translation partners [Eqs.~\eqref{eq:partnerdensity} and~\eqref{eq:partnerenergy}].
We compare the local densities through their cell-averaged RMS difference and apply Eq.~\eqref{eq:finitechi} to the energies from each method.
Appendix~\ref{app:dirac} gives the quadrature meshes and the procedure for extracting energy curvature.

At $\phi=1/10$, the density error in AA-tSnSe$_2$ falls to about $2\times10^{-8}$ by fourth order and changes little at sixth order [Fig.~\ref{fig:densities}(b)].
For the central TBG pair, by contrast, the error is smallest at second order and increases at fourth and again at sixth order.
In AA-tWSe$_2$, the error for the top two valence bands reaches a minimum at third order and then fluctuates.

Holding the order fixed at $N=2$ and varying the flux gives the complementary test in Fig.~\ref{fig:densities}(a).
After second order, the first allowed correction is quartic when the density is even in field and cubic when odd powers are allowed.
The square and triangular lattices and both SnSe$_2$ stackings follow the quartic guide closely.
In the $K$-valley dichalcogenides the second-order residual generally falls more slowly as the field is reduced.
For TBG and AA-tMoTe$_2$, higher orders are already visible over the plotted range.

To understand why higher orders can increase the error at fixed flux, consider a gapped Dirac crossing described by $H_0(\bk)=\hbar v_x k_x\sigma_x+\hbar v_y k_y\sigma_y+m\sigma_z$, with gap $\Delta=2|m|$ at $\bk=0$.
A perpendicular field introduces the kinetic energy scale $\hbar\sqrt{|v_xv_y|}/\ellB$.
Its squared ratio to the half-gap $|m|$ gives the dimensionless parameter $\lambda_B=4e\hbar|B_z||v_xv_y|/\Delta^2$ [Eq.~\eqref{eq:weakscale}].
At the gap minimum, the first field correction to the lower-band projector is proportional to $\lambda_B$ [Eq.~\eqref{eq:diracprojectors}].
The same parameter appears in the exact Landau levels $E_{n,\pm}=\pm|m|\sqrt{1+2n\lambda_B}$ for $n\ge1$.
Expanding the square root shows why a smaller gap or a larger interband velocity makes higher orders important at a lower field.

In TBG, the flat bands disperse weakly, but the velocity operator coupling them to remote bands carries the much larger monolayer Dirac velocity $v_F$.
At $\phi=1/10$, the corresponding kinetic energy scale is $\hbar v_F/\ellB\simeq38$~meV, comparable to the gaps of tens of meV separating the flat pair from the remote bands [Fig.~\ref{fig:moire}(a)].
This comparison helps explain why, at this flux, the fourth- and sixth-order densities deviate more from the MBLL result than the second-order density does.

Turning from the density to the orbital susceptibility, we find that the energy curvature can change substantially with field even while the gap stays open.
On the square lattice the differential susceptibility changes from weakly paramagnetic to diamagnetic near $\phi=0.02$ [Fig.~\ref{fig:densities}(c)].
The symmetric secant varies more slowly because it samples the energy on both sides of zero field.
At higher flux the sixth-order differential susceptibility turns upward, even as the MBLL values continue downward.
In both SnSe$_2$ stackings, the sixth-order expansion follows the MBLL susceptibility up to about $38$~T [Fig.~\ref{fig:densities}(d)].
The susceptibility remains diamagnetic and varies more strongly with field in AB stacking.

In the $+K$ valley of AA-tMoTe$_2$, odd terms starting at cubic order in the energy give different susceptibilities for opposite fields [Fig.~\ref{fig:densities}(e)].
This asymmetry is particularly pronounced for the top valence band of AA-tWSe$_2$ [Fig.~\ref{fig:densities}(f)].
The top two WSe$_2$ bands taken together give a much larger diamagnetic response, about $-45$~nA/T at zero field.
Although the largest discrepancy in the zero-field susceptibility is only about $0.5\%$ (the top WSe$_2$ valence band), the sixth-order WSe$_2$ curves already depart from MBLL at fields of a few teslas.

For a given band group and observable, comparison with MBLL determines the field range over which a truncated periodic density-operator expansion achieves the desired accuracy.
Even while the gap remains open, adding higher orders can increase the error, as seen for the TBG density in Fig.~\ref{fig:densities}(b).
The results through sixth order leave open whether the full series converges at fixed nonzero field as $N\to\infty$.

\section{Summary and outlook}
\label{sec:discussion}

We have developed a general MBLL solver that uses a single Landau-level construction for local multicomponent continuum Hamiltonians on arbitrary two-dimensional Bravais lattices.
To treat a new model, one specifies the lattice vectors, the kinetic matrix polynomial with its momentum offsets and operator ordering, and the Fourier matrices of the periodic potential.
The cyclotron and guiding-center algebra determines how these inputs enter the magnetic Hamiltonian at rational flux.
The derivation is gauge covariant, and the oblique Landau gauge gives explicit real-space orbitals.
Applying minimal coupling before band projection retains field-induced mixing with remote bands of the continuum model and allows the solver to treat band groups with nonzero total Chern number directly.

By changing only the input Hamiltonian, we use the same MBLL solver to obtain Hofstadter spectra for scalar lattices, TBG, and both $K$-valley and $M$-valley twisted dichalcogenide bilayers.
In twisted 1T-SnSe$_2$, weak interchain hopping in the anisotropic triangular-lattice model accounts for the much narrower secondary gaps in AA stacking than in AB stacking [Figs.~\ref{fig:snse2} and~\ref{fig:snse2aniso}].
The model reproduces this contrast over most of the flux range, with roughly quantitative agreement at low flux and deviations near $\phi=1$.
At weak field, AA stacking has open orbits over much of the band and a prominent Landau fan from closed hole orbits near the band top.
In AB stacking, closed electron and hole orbits produce fans from both band edges.

For most of the models studied here, applying the Peierls substitution to the zero-field Wannier Hamiltonian reproduces the low-field MBLL subband energies well [Fig.~\ref{fig:peierlsrms}].
\looseness=-1\relax The ten-band TBG model begins to deviate at relatively low flux, overestimating the bandwidth of the central subbands and underestimating their gap to the remote bands.
In AA-tMoTe$_2$, the upper two valence bands remain well described, but the third shows larger deviations because it lies close to a band outside the Wannier basis (Sec.~\ref{sec:matched}).
Finally, comparison with MBLL shows how far the weak-field density-operator expansion~\cite{Gonze2011} can capture the nonlinear orbital susceptibility.
The sixth-order expansion tracks the MBLL susceptibility up to about $38$~T in both SnSe$_2$ stackings, whereas deviations are already visible at a few teslas in AA-tWSe$_2$ [Fig.~\ref{fig:densities}(d,f)].

One possible extension is to expand the density operator about a nonzero rational flux $\phi_0$, using the MBLL eigenstates at that field and treating $\phi-\phi_0$ as the perturbation.
The finite-field states also provide a starting point for treating interactions in moir\'e systems with correlated Hofstadter gaps~\cite{Saito2021Hofstadter,Yu2022CorrelatedHofstadter,Foutty2025}.
In a weak-field insulator, the periodic density matrix could be used to update a self-consistent Hartree--Fock or Kohn--Sham potential at each order.
At finite rational flux, projecting the electron--electron interaction onto selected MBLL subbands would carry the field dependence of the continuum wavefunctions directly into the interaction matrix elements.

\begin{acknowledgments}
H. Shi thanks Jonah Herzog-Arbeitman for helpful discussions and Xiaoyu Wang for early guidance on this topic.
X. Dai acknowledges support from the Research Grants Council of the Hong Kong Special Administrative Region, China, through the CRF award (Project No.~C7037-22GF) and a fellowship (Project No.~HKUST SRFS2324-6S01), and from the New Cornerstone Science Foundation.
\end{acknowledgments}

\section*{Data and code availability}

The MBLL solver and example model inputs are hosted in the GitHub repository at \url{https://github.com/qiaokangk/MBLL_solver}~\cite{MBLLsolver}.

\input{appendices}
\bibliography{references}
\end{document}

%% file: appendices.tex
\appendix
\section{Gauge-covariant derivation, magnetic translations, and normalized Bloch orbitals}
\label{app:basis}
\subsection{Gauge-covariant operators and magnetic translations}
\label{app:gauge}

The formulation of Sec.~\ref{sec:finite} holds for any vector potential $\bA$ satisfying $\nabla\times\bA=B_z\bm e_z$.
Under a gauge transformation $\bA'=\bA+\nabla\Lambda$, the unitary factor $U_\Lambda=\ee^{-\ii(e/\hbar)\Lambda}$ conjugates the kinetic and guiding-center momenta of Eq.~\eqref{eq:magtransgenerator}, the Hamiltonian~\eqref{eq:model}, and every magnetic translation~\cite{Shi2026},
\begin{equation}
\begin{gathered}
 \bm\pi_{\bA'}=U_\Lambda\bm\pi_{\bA}U_\Lambda^\dagger,\quad
 \bm\pi'_{\bA'}=U_\Lambda\bm\pi'_{\bA}U_\Lambda^\dagger,\\
 H_{\bA'}=U_\Lambda H_{\bA}U_\Lambda^\dagger,\quad
 \hat{t}_{\bA'}(\bm R)=U_\Lambda\hat{t}_{\bA}(\bm R)U_\Lambda^\dagger .
\end{gathered}
 \label{eq:gaugeconj}
\end{equation}

Any uniform-field vector potential may be written relative to the symmetric gauge as $\bA=\tfrac12\bB\times\br+\nabla\Lambda_0$.
Conjugating the symmetric-gauge magnetic translation by $U_{\Lambda_0}=\ee^{-\ii(e/\hbar)\Lambda_0}$ determines the coordinate action
\begin{equation}
\begin{aligned}
 [\hat{t}_{\bA}(\bm R)\psi](\br)&=\ee^{-\ii\gamma_{\bA}(\bm R,\br-\bm R)}\psi(\br-\bm R),\\
 \gamma_{\bA}(\bm R,\br)&=\frac{e}{\hbar}\bigg[\frac{1}{2}\bB\cdot(\bm R\times\br)\\
 &\qquad\quad+\Lambda_0(\br+\bm R)-\Lambda_0(\br)\bigg],
\end{aligned}
\label{eq:translationphase}
\end{equation}
where $\gamma_{\bA}(\bm R,\br)$ is the translation phase from $\br$ to $\br+\bm R$.
For a Bravais lattice vector $\bm R$, $\hat{t}_{\bA}(\bm R)$ commutes with $H_{\bA}$~\cite{Brown1964,Zak1964}.
Under the gauge transformation in Eq.~\eqref{eq:gaugeconj}, each magnetic Bloch state retains its magnetic momentum $\bk$.

\subsection{Guiding-center algebra, general-gauge MBLL basis, and gauge covariance}
\label{app:llorbitals}

The cyclotron displacement $\widehat{\bm\eta}$ and guiding center $\widehat{\bm R}$ of Eq.~\eqref{eq:cyclotroncoordinates} are gauge-covariant operators.
In terms of the guiding-center momentum $\bm\pi'$,
\begin{equation}
 \widehat{\bm R}=\br-\widehat{\bm\eta}
 =\frac{s_B\ellB^2}{\hbar}\,\bm e_z\times\bm\pi',
 \label{eq:Rprime}
\end{equation}
so magnetic translations act only on the guiding center.
For the two primitive lattice vectors, Eq.~\eqref{eq:magtransgenerator} gives
\begin{equation}
 \hat{t}_{\bA}(\ba_1)=\ee^{-\ii\phi\,\bb_2\cdot\widehat{\bm R}},\quad
 \hat{t}_{\bA}(\ba_2)=\ee^{\ii\phi\,\bb_1\cdot\widehat{\bm R}} .
 \label{eq:tasharmonic}
\end{equation}

The primitive guiding-center harmonics $X=\ee^{\ii\bb_1\cdot\widehat{\bm R}}$ and $Z=\ee^{\ii\bb_2\cdot\widehat{\bm R}}$ commute with all Bravais magnetic translations and satisfy $ZX=\ee^{2\pi\ii/\phi}XZ$.
At $\phi=p/q$, Eq.~\eqref{eq:tasharmonic} relates them to the supercell translations via $\hat{t}_{\bA}(\LL_1)=Z^{-p}$ and $\hat{t}^q_{\bA}(\LL_2)=X^{p}$.
Within the eigenspace of magnetic momentum $\bk$, they therefore obey
\begin{equation}
 Z^{p}=\ee^{2\pi\ii k_1},\quad X^{p}=\ee^{-2\pi\ii qk_2}.
 \label{eq:weylconstraints}
\end{equation}
The same translation generator along $\bm\ell_1=\LL_1/|p|$ identifies the eigenstates of $Z$ with the folded sectors in Eq.~\eqref{eq:foldedmomenta},
\begin{equation}
\begin{aligned}
 \hat{t}_{\bA}(\bm\ell_1)&=Z^{-s_B},\\
 Z\ket{\bk,n,r}_{\bA}&=\ee^{2\pi\ii(k_1+r)/p}\ket{\bk,n,r}_{\bA}.
\end{aligned}
 \label{eq:basisconditions}
\end{equation}
The relation between $X$ and $Z$ makes $X$ shift $r$ by $q$ modulo $|p|$.
Since $p$ and $q$ are coprime, this shift visits all $|p|$ sectors.
Fixing the phase of $X$ as in Eq.~\eqref{eq:clockshift} sets their relative phases, and the raising operator fixes the phase at each successive $n$.

At fixed magnetic supercell, $U_\Lambda$ carries the oscillator and guiding-center operators to the new gauge by conjugation.
With the same phase convention for $X$ and the raising operator, only a common phase $\chi_\Lambda(\bk)$ remains free,
\begin{equation}
\begin{aligned}
 \ket{\bk,n,r}_{\bA'}&=\ee^{\ii\chi_\Lambda(\bk)}U_\Lambda\ket{\bk,n,r}_{\bA},\\
 H^{\bA'}(\bk)&=H^{\bA}(\bk).
\end{aligned}
 \label{eq:basisgauge}
\end{equation}
Thus the matrix assembled in Eq.~\eqref{eq:full} can be obtained in any gauge.
Choosing a different basis for the sectors, for example one that diagonalizes $X$, introduces a unitary rotation $W(\bk)$,
\begin{equation}
 H^{\bA'}(\bk)=W^\dagger(\bk)\,H^{\bA}(\bk)\,W(\bk).
 \label{eq:gaugecovariance}
\end{equation}
The Hamiltonian matrix is thus gauge covariant and its spectrum is gauge invariant, providing the continuum counterpart of the tight-binding gauge relation in Ref.~\cite{Shi2026}.

\subsection{Oblique Landau gauge and cylinder orbitals}
\label{app:cylinderorbitals}

To write the orbitals in real space, we now choose the oblique Landau gauge~\eqref{eq:gauge}, for which $\Lambda_0(\br)=\Phi\xi_1\xi_2/2$.
For any displacement $\bm R=u_1\ba_1+u_2\ba_2$, Eq.~\eqref{eq:translationphase} takes the lattice-coordinate form
\begin{equation}
\begin{aligned}
 [\hat{t}_{\bA}(\bm R)\psi](\bm\xi)={}&
 \ee^{-2\pi\ii\phi u_1(\xi_2-u_2/2)}\\
 &\times\psi(\xi_1-u_1,\xi_2-u_2),
\end{aligned}
 \label{eq:translate}
\end{equation}
where the half-step shift $-u_2/2$ comes from exponentiating the linear coordinate and derivative terms.
Taking $\bm R=\LL_1$ or $\LL_2$ gives the magnetic boundary conditions~\eqref{eq:bc}.
For comparison with Cartesian Landau orbitals, write $x_\perp=\br\cdot\bm e_\perp=d\xi_1$ and $x_\parallel=\br\cdot\bm e_\parallel=h\xi_1+|\ba_2|\xi_2$, with $d=S_0/|\ba_2|$ and $h=\ba_1\cdot\bm e_\parallel$.
The two vector potentials differ by the gradient of a quadratic function,
\begin{equation}
 \bA=B_z x_\perp\bm e_\parallel+\nabla\Lambda,\quad
 \Lambda=-\frac{B_z h}{2d}x_\perp^2 .
 \label{eq:gaugechange}
\end{equation}

Expanding $\bK=\bb_1\widehat K_1+\bb_2\widehat K_2$ in the reciprocal basis gives the fractional momentum operators and their projections onto $(\bm e_\perp,\bm e_\parallel)$,
\begin{equation}
\begin{gathered}
 \widehat K_1=-\frac{\ii}{2\pi}\partial_{\xi_1},\quad
 \widehat K_2=-\frac{\ii}{2\pi}\partial_{\xi_2}+\phi\xi_1,\\
 \ellB\widehat K_\perp=2\pi w(\widehat K_1-\gamma\widehat K_2),\quad
 \ellB\widehat K_\parallel=\frac{\widehat K_2}{|\phi|w},
\end{gathered}
 \label{eq:fractionalmomenta}
\end{equation}
with $[\widehat K_1,\widehat K_2]=-\ii\phi/(2\pi)$, $w=\ellB/d$, and $\gamma=h/|\ba_2|=(\ba_1\cdot\ba_2)/|\ba_2|^2$.
On the cylinder, plane waves $\ee^{2\pi\ii\kappa\xi_2}$ with $\kappa-k_2\in\mathbb Z$ satisfy the $\LL_2$ boundary condition of Eq.~\eqref{eq:bc}.
In terms of $t=\xi_1+\kappa/\phi$, inserting Eq.~\eqref{eq:fractionalmomenta} into Eq.~\eqref{eq:cyclotronladder} yields the transverse ladder operators at fixed $\kappa$,
\begin{equation}
\begin{aligned}
 a_\kappa&=\frac{1}{\sqrt{2}}\left[
 \frac{t}{w}+w\left(\partial_t-2\pi\ii\phi\gamma t\right)\right],\\
 a_\kappa^\dagger&=\frac{1}{\sqrt{2}}\left[
 \frac{t}{w}-w\left(\partial_t-2\pi\ii\phi\gamma t\right)\right].
\end{aligned}
 \label{eq:cylinderladder}
\end{equation}
For the transverse envelope of the lowest cylinder orbital, $a_\kappa f_{0,\kappa}=0$ fixes both the Gaussian and its phase,
\begin{equation}
\begin{aligned}
 \partial_t f_{0,\kappa}&=(-t/w^2+2\pi\ii\phi\gamma t)f_{0,\kappa},\\
 f_{0,\kappa}&\propto\ee^{-t^2/(2w^2)+\ii\pi\phi\gamma t^2}.
\end{aligned}
 \label{eq:oscillatorvacuum}
\end{equation}
Applying $a_\kappa^\dagger$ and normalizing on the cylinder gives Eq.~\eqref{eq:cylinder}, with $h_n(u)=H_n(u)\ee^{-u^2/2}/(\pi^{1/4}\sqrt{2^n n!})$ and $H_n$ the Hermite polynomial of degree $n$.

The origin of the shear phase is particularly simple in Cartesian coordinates.
A Landau orbital with longitudinal wave number $k_\parallel=2\pi\kappa/|\ba_2|$ has guiding center $X_{\rm c}=-d\kappa/\phi$.
On transforming to the oblique gauge of Eq.~\eqref{eq:gaugechange}, its phase becomes
\begin{equation}
 k_\parallel x_\parallel-\frac{e}{\hbar}\Lambda
 =2\pi\kappa\xi_2+\pi\phi\gamma
       \left(t^2-\frac{\kappa^2}{\phi^2}\right).
 \label{eq:cylindershearphase}
\end{equation}
Absorbing the position-independent term into the phase of $\ket{n,\kappa}$ leaves the shear phase $\pi\phi\gamma t^2$ used in Eq.~\eqref{eq:cylinder}.

To see why the cylinder LLs form a complete basis, take any square-integrable wavefunction $\psi$ satisfying the $\LL_2$ boundary condition of Eq.~\eqref{eq:bc} at fixed $k_2$.
Its Fourier series along $\xi_2$ contains the plane waves $\ee^{2\pi\ii\kappa\xi_2}$ with $\kappa\in k_2+\mathbb Z$, each with its own envelope along $\xi_1$.
At fixed $\kappa$, removing the shear phase and using $t/w$ as the transverse coordinate reduces the expansion of that envelope to the ordinary Hermite expansion on the real line.
The plane waves are orthogonal for different $\kappa$, and the Hermite functions are orthogonal for different $n$ at the same $\kappa$.
With the normalization of Eq.~\eqref{eq:cylinder}, the two expansions together give
\begin{equation}
 \ket{\psi}=\sum_{\kappa\in k_2+\mathbb Z}\sum_{n=0}^{\infty}
 \ket{n,\kappa}\braket{n,\kappa|\psi}_{\rm cyl}.
 \label{eq:cylinderexpansion}
\end{equation}

Under any displacement $\bm R=v_1\ba_1+v_2\ba_2$, Eq.~\eqref{eq:translate} acts on the cylinder orbitals as
\begin{equation}
 \hat{t}_{\bA}(\bm R)\ket{n,\kappa}
 =\ee^{-2\pi\ii v_2(\kappa-\phi v_1/2)}\ket{n,\kappa-\phi v_1}.
 \label{eq:cylindertranslation}
\end{equation}
The guiding-center projections take the differential form
\begin{equation}
 \bb_1\cdot\widehat{\bm R}=(\ii/\phi)\partial_{\xi_2},\qquad
 \bb_2\cdot\widehat{\bm R}=2\pi\xi_2-(\ii/\phi)\partial_{\xi_1}.
 \label{eq:cylguidingcenter}
\end{equation}
Exponentiating the first operator shows that $X$ multiplies the cylinder orbital by $\ee^{-2\pi\ii\kappa/\phi}$.
The second gives $Z\ket{n,\kappa}=\ket{n,\kappa+1}$.
Their action on the Bloch sum~\eqref{eq:folded} gives the shift and clock matrices of Eq.~\eqref{eq:clockshift}.

\subsection{One-flux Bloch sums and folding}

The momenta $\widetilde{\bk}_r=\bk+r\PP_1$ in Eq.~\eqref{eq:foldedmomenta} are distinct in the one-flux Brillouin zone and fold to the same magnetic momentum $\bk$.
Denote their fractional coordinates in the reciprocal basis $(|p|\PP_1,\PP_2)$ by $\bm\eta^{(r)}$.
Writing $\chi_{n\bm\eta}$ for a Bloch sum normalized over the one-flux cell, we can express the magnetic-supercell orbital~\eqref{eq:folded} as
\begin{equation}
\begin{gathered}
 \varphi_{n\bk r}(\br(\bm\xi))
 =\frac{\chi_{n\bm\eta^{(r)}}(\bm\xi)}{\sqrt{|p|}},\qquad
 \bm\eta^{(r)}=\left(\frac{k_1+r}{|p|},\,k_2\right).
\end{gathered}
 \label{eq:coordinatefold}
\end{equation}
At any one-flux momentum $\bm\eta$, the $j$th translate has cylinder momentum $\kappa_j=\eta_2-js_B$ and transverse coordinate $d_j=\xi_1+\kappa_j/\phi$.
Inserting the cylinder orbitals~\eqref{eq:cylinder} into the sum gives
\begin{align}
 \chi_{n\bm\eta}(\bm\xi)
 =\frac{1}{\sqrt{S_0 w}}\sum_{j\in\mathbb Z}
\ee^{2\pi\ii(j\eta_1+\kappa_j\xi_2)+\ii\pi\phi\gamma d_j^2} h_n(d_j/w).\label{eq:onefluxorbital}
\end{align}

To evaluate the overlap at fixed $\bm\eta$, integrate first over $0\le\xi_2<1$.
Only terms with equal $j$ survive, and the shifted intervals of length $q/|p|$ along $\xi_1$ then cover the real line exactly once.
The remaining Hermite integral gives $\braket{\chi_{n'\bm\eta}|\chi_{n\bm\eta}}_{\rm cell}=\delta_{n'n}$.
The magnetic supercell contains $|p|$ cells, accounting for the factor $1/\sqrt{|p|}$ in Eq.~\eqref{eq:coordinatefold}.
For $r\neq r'$, the relative Bloch phases sum to zero over these cells, so the magnetic-supercell overlap is $\delta_{n'n}\delta_{r'r}$.

To prove that the one-flux Bloch basis is complete at fixed $\bm\eta$, expand any wavefunction satisfying the one-flux boundary conditions in plane waves along $\xi_2$.
Let $f(\xi_1)$ be the envelope of the $\kappa_0=\eta_2$ component.
Translation by $\bm\ell_1$ relates every other envelope to this one and fixes its phase,
\begin{equation}
 \psi(\bm\xi)=\sum_{j\in\mathbb Z}
 \ee^{2\pi\ii(j\eta_1+\kappa_j\xi_2)}
 f\!\left(\xi_1-\frac{j}{|\phi|}\right).
 \label{eq:onefluxenvelope}
\end{equation}
The squared norm on one cell is $S_0\int_{\mathbb R}|f(\xi_1)|^2\,\dd\xi_1$.
By Eq.~\eqref{eq:cylinderexpansion}, the transverse orbitals at $\kappa_0$ span all such square-integrable envelopes.
Substituting this expansion into Eq.~\eqref{eq:onefluxenvelope} gives one Bloch sum $\chi_{n\bm\eta}$ for each $n$.

For a wavefunction at fixed magnetic momentum $\bk$, $|p|$ steps by $\bm\ell_1$ return it with phase $\ee^{-2\pi\ii k_1}$.
A discrete Fourier transform of its $|p|$ translates resolves it into the one-flux sectors $\bm\eta^{(r)}$ of Eq.~\eqref{eq:coordinatefold}.
Expanding each sector in its one-flux orbitals and including the internal components $\alpha$ gives the complete orthonormal MBLL basis at $\bk$.
Equivalently, grouping the cylinder orbitals by $j\bmod |p|$ gives one Bloch sum of $\LL_1$ translates per group, related to the folded basis by a $|p|$-dimensional discrete Fourier transform up to the orbital phases.

The same wavefunctions give the boundary phases as well.
Reindexing $j$ in Eq.~\eqref{eq:onefluxorbital} yields
\begin{equation}
\begin{aligned}
 \chi_{n,(\eta_1+1,\eta_2)}&=\chi_{n\bm\eta},\\
 \chi_{n,(\eta_1,\eta_2+1)}&=\ee^{2\pi\ii s_B\eta_1}\chi_{n\bm\eta}.
\end{aligned}
\label{eq:sewing}
\end{equation}
As $\eta_2$ advances by one, the guiding center moves by $-s_B$ one-flux periods along $\ba_1$.
The transition phase across that boundary winds $s_B$ times along increasing $\eta_1$, giving $C_{\rm LL}=s_B$ in the convention of Eq.~\eqref{eq:gapwinding}.

\subsection{Translation partners and magnetic-cell averages}

Let $\mathcal K$ contain $N_{\mathcal K}$ uniformly spaced momenta in the strip spanned by $\PP_1$ and $\PP_2/q$.
We sum over subbands $\lambda$ in independent channels $a$, counting each equivalent copy separately.
Each state $\Psi_{a\lambda\bk}$ in this strip has $q$ translation partners with the same energy and occupation [Eq.~\eqref{eq:primitivepartners}].
The partner generated by $\hat{t}_{\bA}(-j\ba_1)$ has local density $\|\Psi_{a\lambda\bk}(\br+j\ba_1)\|^2$, since the translation phase cancels.
Averaging over the full mBZ thus gives the primitive-cell-periodic density
\begin{equation}
\begin{gathered}
 \rho^{\mathcal K}(\br)
 =\frac{1}{qN_{\mathcal K}}\sum_{\bk\in\mathcal K,a,\lambda}f_{a\lambda\bk}
    \sum_{j=0}^{q-1}\|\Psi_{a\lambda\bk}(\br+j\ba_1)\|^2,\\
 \int_{\rm cell}\dd^2r\,\rho^{\mathcal K}(\br)
 =\frac{1}{qN_{\mathcal K}}\sum_{\bk\in\mathcal K,a,\lambda}f_{a\lambda\bk}=\nu_{\rm occ} ,
\end{gathered}
\label{eq:partnerdensity}
\end{equation}
where the integral runs over one primitive cell and the factor $1/q$ accounts for the $q$ translated primitive cells tiling one magnetic supercell.
The corresponding subspace energy per primitive cell is
\begin{equation}
 u^{\mathcal K}(\phi)
 =\frac{1}{qN_{\mathcal K}}\sum_{\bk\in\mathcal K,a,\lambda}
   f_{a\lambda\bk}\,E^{\rm LL}_{a\lambda\bk}(\phi).
 \label{eq:partnerenergy}
\end{equation}

\subsection{Magnetic translation winding and gap labels}
\label{app:gapsewing}

Let $\bm\Psi_{\rm occ}(k_1,k_2)$ be the matrix whose columns are the $N_{\rm occ}$ orthonormal occupied magnetic Bloch states below a global gap.
After identifying physical fibers at opposite mBZ edges, we choose this frame periodic in $k_1$ on $0\le k_2\le 1$ and extend it quasiperiodically to all $k_2\in\mathbb R$ through its unitary transition matrix $G_2(k_1)$,
\begin{equation}
\begin{gathered}
 \bm\Psi_{\rm occ}(k_1,k_2+1)=\bm\Psi_{\rm occ}(k_1,k_2)G_2(k_1),\\
 \operatorname{wind}_{k_1}\det G_2=C_{\rm occ}.
\end{gathered}
 \label{eq:gapwinding}
\end{equation}
The winding equality follows from Stokes' theorem for the Berry connection $\ii\langle u_a|\dd u_b\rangle$ of the cell functions in Appendix~\ref{app:magneticbzchern}, where the reciprocal-edge identification carries the phase $\ee^{-\ii\PP_\mu\cdot\br}$.

By Eq.~\eqref{eq:primitivealgebra}, $\hat{t}_{\bA}(\ba_1)$ shifts $k_2$ to $k_2-p/q$ and acts on the occupied frame via a smooth unitary matrix $M_1(k_1,k_2)$,
\begin{equation}
\begin{aligned}
 \hat{t}_{\bA}(\ba_1)\bm\Psi_{\rm occ}(k_1,k_2)
 &=\bm\Psi_{\rm occ}(k_1,k_2-p/q)\\
 &\quad\times M_1(k_1,k_2),\\
 \operatorname{wind}_{k_1}\det M_1&=-S ,
\end{aligned}
 \label{eq:gaptranslationframe}
\end{equation}
whose integer winding $-S$ is independent of $k_2$ by continuity.
After $q$ applications of $\hat{t}_{\bA}(\ba_1)$, the relation $\bm\Psi_{\rm occ}(k_1,k_2-p)=\bm\Psi_{\rm occ}(k_1,k_2)[G_2(k_1)]^{-p}$ contributes winding $-pC_{\rm occ}$, while the $q$ factors of $M_1$ contribute $-qS$.
Equivalently, $\hat{t}_{\bA}(\LL_1)=\hat{t}_{\bA}(\ba_1)^q$ multiplies every column by $\ee^{-2\pi\ii k_1}$, so the winding number of its determinant is $-N_{\rm occ}$.
Equating the two windings yields the Diophantine relation~\eqref{eq:gapdiophantine}~\cite{Dana1985,Shi2026}.
For two distinct fluxes $\phi_i=p_i/q_i$ on the same connected gap, let $N_i$ count the occupied subbands.
The slope and intercept of the filling line follow from Eq.~\eqref{eq:magneticstreda},
\begin{equation}
 C_{\rm occ}=\frac{N_2q_1-N_1q_2}{p_2q_1-p_1q_2},\qquad
 S=\frac{N_1-p_1C_{\rm occ}}{q_1}.
 \label{eq:sampledstreda}
\end{equation}
For a filling measured from a reference, replacing $N_i$ by $N_i-N_{{\rm ref},i}$ gives the relative gap label.

In each independent channel, we track compatible gap labels across neighboring fluxes using the overlap of the gap intervals in energy.
A common gap continues across neighboring fluxes only when every channel $a$ retains its pair $(S_a,C_a)$.

\subsection{Chern number over the magnetic Brillouin zone}
\label{app:magneticbzchern}

For an isolated group $\mathcal G$ of magnetic subbands, the cell functions $u_{\lambda\bk}(\br)=\ee^{-\ii\bk\cdot\br}\Psi_{\lambda\bk}(\br)$ define the projector $P_{\mathcal G}(\bk)=\sum_{\lambda\in\mathcal G}\ket{u_{\lambda\bk}}\bra{u_{\lambda\bk}}$.
In fractional mBZ coordinates, the Chern number of $\mathcal G$ is~\cite{TKNN1982,Shi2026}
\begin{equation}
 C_{\mathcal G}=\frac{\ii}{2\pi}\int_0^1\!\dd k_1\int_0^1\!\dd k_2\,
 \Tr\!\left(P_{\mathcal G}
 [\partial_{k_1}P_{\mathcal G},\partial_{k_2}P_{\mathcal G}]\right),
 \label{eq:magneticgapchern}
\end{equation}
with the trace taken over the magnetic-cell Hilbert space, and we write $P_{\rm occ}$ and $C_{\rm occ}$ for all subbands below a global gap.

The MBLL basis orbitals themselves vary across the mBZ and carry a Chern number~\cite{Herzog2022}.
To compare two eigenstates at neighboring momenta $\bk$ and $\bk'=\bk+\Delta\bk$, we therefore need the overlap of the basis cell functions $u^{\rm LL}_{n\bk r}=\ee^{-\ii\bk\cdot\br}\varphi_{n\bk r}$,
\begin{align}
 S_{nr,n'r'}(\bk,\bk')&=\braket{u^{\rm LL}_{n\bk r}|u^{\rm LL}_{n'\bk'r'}}\label{eq:mblloverlapintegral}\\
 &=\int_{\rm mag\,cell}\dd^2r\,\ee^{-\ii\Delta\bk\cdot\br}
       \varphi^*_{n\bk r}(\br)\varphi_{n'\bk'r'}(\br).\nonumber
\end{align}
Write $\Delta\bk=\Delta k_1\PP_1+\Delta k_2\PP_2$.
Splitting $\br$ into its cyclotron and guiding-center parts gives the basis overlap analytically and hence the eigenstate overlap $M_{ab}=\braket{u_{a\bk}|u_{b\bk'}}$,
\begin{align}
 M_{ab}(\bk,\bk')&=\sum_{n,r,n',r',\alpha}v^{a*}_{nr\alpha}(\bk)\nonumber\\
 &\qquad\quad\times S_{nr,n'r'}(\bk,\bk')\,v^b_{n'r'\alpha}(\bk'), \label{eq:mblloverlap}\\
 S_{nr,n'r'}(\bk,\bk')&=\delta_{r'r}\,F_{nn'}(-\Delta\bk)\ee^{\ii\pi\Delta k_1(2k_2+\Delta k_2)/p},\nonumber
\end{align}
where $F_{nn'}(-\Delta\bk)$ is the cyclotron form factor~\eqref{eq:form} evaluated at $\bG=-\Delta\bk$.
For a mesh step along $\PP_1$, the guiding-center phase is $\ee^{2\pi\ii\Delta k_1 k_2/p}$.
For a step along $\PP_2$, it is unity.

Increasing $k_1$ by one cycles $r$ to $r+1$, and increasing $k_2$ by one multiplies the orbital by $\ee^{2\pi\ii(k_1+r)/p}$ [Eqs.~\eqref{eq:coordinatefold} and~\eqref{eq:sewing}].
Identifying the physical state $\Psi_{b\bk}$ across opposite mBZ edges therefore gives the following boundary values for its coefficients,
\begin{equation}
\begin{aligned}
 v^b_{n'r'\alpha}(1,k_2)&=v^b_{n',\,r'+1\bmod|p|,\,\alpha}(0,k_2),\\
 v^b_{n'r'\alpha}(k_1,1)&=\ee^{-2\pi\ii(k_1+r')/p}\,v^b_{n'r'\alpha}(k_1,0).
\end{aligned}
 \label{eq:mbllsewing}
\end{equation}
To first order in $\Delta\bk$, the overlap~\eqref{eq:mblloverlap} gives the Berry connection of the basis,
\begin{align}
 [\mathcal A^{\rm LL}_\mu]_{nr,n'r'}&=\ii\braket{u^{\rm LL}_{n\bk r}|\partial_{k_\mu}u^{\rm LL}_{n'\bk r'}} \label{eq:mbllconnection}\\
 &=\delta_{r'r}\left(\PP_\mu\cdot\bra n\widehat{\bm\eta}\ket{n'}
            -\delta_{\mu1}\frac{2\pi k_2}{p}\delta_{nn'}\right).\nonumber
\end{align}
A free LL illustrates why both the basis overlap and the boundary phases matter.
At fixed $n$ the coefficient vectors can be chosen constant, so their overlaps alone give zero curvature.
For a sufficiently fine mesh, $F_{nn}(-\Delta\bk)$ is real and positive on each link.
The guiding-center phase in Eq.~\eqref{eq:mblloverlap}, with the edge identifications~\eqref{eq:mbllsewing}, gives an oriented plaquette phase $-2\pi\Delta k_1\Delta k_2/p$ per sector.
Summing over the mBZ and all $|p|$ sectors recovers $C_{\rm LL}=s_B$.

On a uniform mBZ mesh, we form the overlap determinant $d_\mu(\bk)=\det[M_{ab}(\bk,\bk+\Delta k_\mu\PP_\mu)]_{a,b\in\mathcal G}$ on each link~\cite{Fukui2005,Shi2026}.
With $\Delta\bk_\mu=\Delta k_\mu\PP_\mu$ and $U_{\mathcal G,\mu}=d_\mu/|d_\mu|$, the oriented plaquette sum reads
\begin{equation}
 C_{\mathcal G}=-\frac{1}{2\pi}\sum_{\bk}\operatorname{Arg}
 \frac{U_{\mathcal G,1}(\bk)\,U_{\mathcal G,2}(\bk+\Delta\bk_1)}
 {U_{\mathcal G,1}(\bk+\Delta\bk_2)\,U_{\mathcal G,2}(\bk)} .
 \label{eq:gapplaquette}
\end{equation}
For the occupied subspace, the plaquette sum in Eq.~\eqref{eq:gapplaquette} gives the integer $C_{\rm occ}$ directly at fixed flux.
For the triangular potential we use a fixed cutoff of $N^{\rm LL}=36$ oscillator states at all three test fluxes.
Equation~\eqref{eq:gapplaquette} gives $C_{\rm occ}=1,2$ for the first two gaps at $\phi=1/3$ and $C_{\rm occ}=\mp 2,\pm 1,\pm 4,\pm 2$ for the first four gaps at $\phi=\pm 2/5$.
The latter two fluxes test both the cyclic sector shift and the boundary phase in Eq.~\eqref{eq:mbllsewing}.
Gap tracking (Appendix~\ref{app:gapsewing}) gives the same integers at the fluxes tested for the triangular and honeycomb lattices [Fig.~\ref{fig:scalar}(b,c)].

\section{Matrix elements and oscillator cutoffs}
\label{app:matrix}
\subsection{Normal ordering of a general kinetic symbol}
\label{app:weylordering}

For a kinetic polynomial supplied with Weyl ordering, each monomial $k_x^m k_y^n$ denotes the equal-weight average over the $\binom{m+n}{m}$ distinct orderings.
For example,
\begin{equation}
 \mathcal W[k_x^2 k_y]=\tfrac13\bigl(
 \widehat K_x^2\widehat K_y+\widehat K_x\widehat K_y\widehat K_x
 +\widehat K_y\widehat K_x^2\bigr).
 \label{eq:basisweyl}
\end{equation}
Weyl ordering is preserved under the linear change from kinetic momentum to the ladder operators in Eq.~\eqref{eq:ladder}.
Expanding the Baker--Campbell--Hausdorff identity $\ee^{u a^\dagger+v a}=\ee^{u a^\dagger}\ee^{v a}\ee^{uv/2}$ in powers of the commuting parameters $u$ and $v$ yields the normal-ordering rule~\cite{FujiiSuzuki2004}
\begin{equation}
 \mathcal W[(a^\dagger)^j a^k]=
 \sum_{s=0}^{\min(j,k)}
 \frac{s!}{2^s}\binom{j}{s}\binom{k}{s}
 (a^\dagger)^{j-s}a^{k-s}.
 \label{eq:weyl}
\end{equation}

In the $(\bm e_\perp,\bm e_\parallel)$ frame, substituting commuting variables $z_+$ and $z_-$ for $a^\dagger$ and $a$ in $T(k_\perp,k_\parallel)$ defines the expansion coefficients $t_{jk}$.
Contracting $s$ creation and annihilation pairs via Eq.~\eqref{eq:weyl} then determines the normal-ordered matrix blocks of Eq.~\eqref{eq:kinmatrix},
\begin{equation}
\begin{aligned}
 t_{jk}&=[z_+^j z_-^k]\,
 T\!\left(\frac{\ii(z_+-z_-)}{\sqrt{2}\ellB},
          \frac{s_B(z_++z_-)}{\sqrt{2}\ellB}\right),\\
 L_{uv}&=\sum_{s\ge0}
 \frac{(u+s)!(v+s)!}{2^s s!\,u!\,v!}\,t_{u+s,v+s},
\end{aligned}
 \label{eq:symbolnormal}
\end{equation}
where $[z_+^j z_-^k]$ extracts the coefficient of the indicated monomial and the sum over $s$ terminates at the degree of $T$.
If the symbol is Hermitian, the normal-ordered blocks obey $L_{uv}^\dagger=L_{vu}$.
For a polynomial $T(k_\perp,k_\parallel)=\sum_{m,l}T_{ml}k_\perp^m k_\parallel^l$ of degree at most two, Eq.~\eqref{eq:symbolnormal} reduces to four independent blocks,
\begin{equation}
\begin{aligned}
 L_{00}&=T_{00}+(T_{20}+T_{02})/(2\ellB^2),\\
 L_{11}&=(T_{20}+T_{02})/\ellB^2,\\
 L_{10}&=(\ii T_{10}+s_B T_{01})/(\sqrt{2}\ellB),\\
 L_{20}&=(-T_{20}+T_{02}+\ii s_B T_{11})/(2\ellB^2),
\end{aligned}
 \label{eq:quadraticblocks}
\end{equation}
which recover the isotropic parabolic and Dirac examples of Eq.~\eqref{eq:kineticexamples}.
The remaining step is to evaluate a normal-ordered monomial between oscillator states,
\begin{equation}
 \bra{n'}(a^\dagger)^u a^v\ket n =
 \begin{cases}
 \displaystyle\delta_{n',n-v+u}\frac{\sqrt{n'!\,n!}}{(n-v)!}, & n\ge v,\\[3pt]
 0, & n<v .
 \end{cases}
 \label{eq:fockmonomial}
\end{equation}
Weighting these elements by $L_{uv}$ and setting $s=n-v=n'-u$ gives the kinetic block~\eqref{eq:kinmatrix}.

For an element centered at $\bk_{0,\alpha\beta}$, we apply the shift~\eqref{eq:kineticshift} to $T_{\alpha\beta}$ before extracting the coefficients $t_{jk}$.
Real centers with $\bk_{0,\alpha\beta}=\bk_{0,\beta\alpha}$ preserve the Hermiticity of the symbol and hence $L_{uv}^\dagger=L_{vu}$.

\subsection{Fourier harmonics}

A lattice harmonic $\ee^{\ii\bG\cdot\br}$ with $\bG=m_1\bb_1+m_2\bb_2$ transfers $m_2$ units of cylinder momentum along $\xi_2$.
For the transverse integral, take the midpoint coordinate $t=\xi_1+(\kappa+m_2/2)/\phi$ and write $y=t/w$.
The two Hermite functions are shifted by $\pm\delta$, with $\delta=m_2/(2\phi w)$.
Their shear phases combine with the plane wave to give a factor $\ee^{\ii b y}$, where $b=2\pi w(m_1-\gamma m_2)$.
The cylinder matrix element $M_{n'\kappa',n\kappa}(\bG)=\bra{n',\kappa'}\ee^{\ii\bG\cdot\br}\ket{n,\kappa}$ then factors as
\begin{align}
 M_{n'\kappa',n\kappa}(\bG)&=\delta_{\kappa',\kappa+m_2}\,
 \ee^{-2\pi\ii(m_1/\phi)(\kappa+m_2/2)} F_{n'n}(\bG),\nonumber\\
 F_{n'n}(\bG)&=\int_{\mathbb R}\dd y\,h_{n'}(y+\delta)\,\ee^{\ii b y}h_n(y-\delta)\nonumber\\
 &=\bra{n'}\ee^{\ii(\zeta^*a^\dagger+\zeta a)}\ket{n},\nonumber\\
 \zeta&=\frac{2\pi w(m_1-\gamma m_2)+\ii m_2/(\phi w)}{\sqrt{2}}, \label{eq:cylelement}
\end{align}
where $\zeta=(b+2\ii\delta)/\sqrt{2}$ combines the momentum kick $b$ and coordinate shift $2\delta$ of the displaced Hermite functions.
Using $\bm e_\perp\cdot\bb_1=2\pi/d$, $\bm e_\perp\cdot\bb_2=-2\pi\gamma/d$, and $|\phi|w=|\ba_2|/(2\pi\ellB)$ recovers the orthonormal-frame expression for $\zeta$ in Eq.~\eqref{eq:cyclotrondisplacement}.
Normal ordering the displacement operator and expanding the two exponentials between Fock states leaves a finite sum over intermediate oscillator indices,
\begin{equation}
\begin{aligned}
 \ee^{\ii(\zeta^*a^\dagger+\zeta a)}
 &=\ee^{-|\zeta|^2/2}\ee^{\ii\zeta^*a^\dagger}\ee^{\ii\zeta a},\\
 F_{n'n}(\bG)&=\ee^{-|\zeta|^2/2}\sqrt{n'!\,n!}\\
 &\quad\times\sum_{h=0}^{\min(n,n')}
   \frac{(\ii\zeta^*)^{n'-h}(\ii\zeta)^{n-h}}
        {h!\,(n'-h)!\,(n-h)!}.
\end{aligned}
 \label{eq:normaldisplacement}
\end{equation}
Factoring out the unpaired powers of $\zeta^*$ or $\zeta$ and identifying the generalized Laguerre series $L_m^{(d)}(x)$ yields the two branches of Eq.~\eqref{eq:form}, with Gaussian envelope $\exp(-|\zeta|^2/2)=\exp(-\ellB^2|\bG|^2/4)$.

In the folded sum~\eqref{eq:folded}, the incoming and outgoing cylinder orbitals have momenta $\kappa=k_2-js_B$ and $\kappa'=k_2-j's_B$.
The cylinder selection rule in Eq.~\eqref{eq:cylelement} thus fixes the outgoing translate,
\begin{equation}
 \kappa'=\kappa+m_2,\qquad j'=j-s_Bm_2 .
 \label{eq:imageselection}
\end{equation}
The $j$-dependent phases of the two Bloch sums and the cylinder matrix element give a finite Fourier sum over one magnetic supercell,
\begin{equation}
 \frac{1}{|p|}\sum_{j=0}^{|p|-1}\ee^{2\pi\ii j(r-r'+qm_1)/|p|}
 =\delta^{(|p|)}_{r',r+qm_1}.
 \label{eq:foldselection}
\end{equation}
The sector shift also follows directly from folding.
The harmonic carries $\bG=qm_1\PP_1+m_2\PP_2$, so it advances the folded label by $qm_1$ and leaves $k_2$ unchanged modulo one.
For an allowed pair $r'\equiv r+qm_1\pmod{|p|}$, the remaining phase can be written using either sector label,
\begin{align}
 \frac{\Theta_{\bG}(\bk,r)}{2\pi}
 &\equiv \frac{m_2(k_1+r')}{p}
          -\frac{m_1}{\phi}\left(k_2+\frac{m_2}{2}\right) \label{eq:sectorphase}\\
 &\equiv \frac{m_2(k_1+r)}{p}
          -\frac{m_1}{\phi}\left(k_2-\frac{m_2}{2}\right)
          \pmod{1}.\nonumber
\end{align}
The first line retains the outgoing label from the Bloch sum, and the second uses the convention of Eq.~\eqref{eq:guiding}.
Reversing the momentum transfer on the same pair gives
\begin{equation}
 \frac{\Theta_{-\bG}(\bk,r')+\Theta_{\bG}(\bk,r)}{2\pi}
   =\frac{m_2(r-r'+qm_1)}{p}\in\mathbb Z .
 \label{eq:phasehermitian}
\end{equation}
Together with $F_{n'n}(-\bG)=F_{nn'}(\bG)^*$, this identity ensures Hermiticity when the harmonics are retained in pairs with $V_{-\bG}=V_{\bG}^\dagger$.

For two reciprocal vectors $\bG=m_1\bb_1+m_2\bb_2$ and $\bG'=m'_1\bb_1+m'_2\bb_2$, set $\chi=\pi(m_1m'_2-m_2m'_1)/\phi$ and suppress the common $\bk$ in $D$.
Because $\widehat{\bm\eta}$ and $\widehat{\bm R}$ carry opposite commutators in Eq.~\eqref{eq:coordinatecommutators}, the two factors compose with opposite phases,
\begin{equation}
\begin{aligned}
 F(\bG)F(\bG')&=\ee^{\ii\chi}F(\bG+\bG'),\\
 D(\bG)D(\bG')&=\ee^{-\ii\chi}D(\bG+\bG').
\end{aligned}
 \label{eq:harmonicproducts}
\end{equation}
These phases cancel in the tensor product, reproducing the plane-wave composition law $\ee^{\ii\bG\cdot\br}\ee^{\ii\bG'\cdot\br}=\ee^{\ii(\bG+\bG')\cdot\br}$.
The oscillator product relies on completeness over intermediate levels and therefore holds on any fixed low-index block in the large-cutoff limit.

\subsection{Evaluation at large oscillator index}

Because the Laguerre polynomial and its Gaussian prefactor can differ greatly in scale at large oscillator index, we evaluate their product by recurrence at fixed $d\ge 0$ and $x=|\zeta|^2>0$ for levels $m$ and $m+d$.
Writing $R_m$ for the real radial amplitude gives
\begin{equation}
\begin{gathered}
 R_m=\ee^{-x/2}x^{d/2}\sqrt{\frac{m!}{(m+d)!}}\,L_m^{(d)}(x),\\
 F_{m,m+d}=\left(\frac{\ii\zeta}{|\zeta|}\right)^d R_m,\quad
 F_{m+d,m}=\left(\frac{\ii\zeta^*}{|\zeta|}\right)^d R_m .
\end{gathered}
 \label{eq:radial}
\end{equation}
Introduce the difference of successive Laguerre polynomials with the same prefactor,
\begin{equation}
\begin{aligned}
 S_m&=\ee^{-x/2}x^{d/2}\sqrt{\frac{m!}{(m+d)!}}\,
       \bigl[L_m^{(d)}(x)-L_{m-1}^{(d)}(x)\bigr],\\
 S_0&=R_0=\ee^{-x/2}x^{d/2}/\sqrt{d!},
\end{aligned}
 \label{eq:lagseed}
\end{equation}
where $L_{-1}^{(d)}(x)=0$.
The three-term Laguerre recurrence then takes the form
\begin{equation}
\begin{aligned}
 S_{m+1}&=\frac{(m+d)S_m-xR_m}{\sqrt{(m+1)(m+d+1)}},\\
 R_{m+1}&=\sqrt{\frac{m+1}{m+d+1}}\,R_m+S_{m+1}.
\end{aligned}
 \label{eq:lagrec}
\end{equation}
Increasing $d$ by one multiplies the initial value by $\sqrt{x/(d+1)}$.
When that value falls below floating-point range, the homogeneity of Eq.~\eqref{eq:lagrec} allows the pair $(R_m,S_m)$ to be rescaled during the recurrence.
Its logarithmic scale factor starts at $-x/2$ for $d=m=0$.
Filling the oscillator table up to cutoff $N^{\rm LL}$ costs $O[(N^{\rm LL})^2]$ operations per harmonic and is independent of $\bk$.

On the truncated space of the first $N^{\rm LL}$ oscillators, the projected displacement matrix $F_{N^{\rm LL}}$ obeys the spectral-norm bound
\begin{equation}
 \|F_{N^{\rm LL}}\|_2\le\min\!\bigl\{1,
 \exp\bigl[-x/2+2\sqrt{x(N^{\rm LL}-1)}\bigr]\bigr\}.
 \label{eq:formbound}
\end{equation}
The unit bound follows by projecting the unitary displacement $F(\bG)$.
For the exponential bound, write $N=N^{\rm LL}$, let $P_N$ project onto the retained oscillator states, and set $a_N=P_N aP_N$.
The lowering exponential in Eq.~\eqref{eq:normaldisplacement} stays within this space, and the final projection removes any state raised above it.
On the retained space the displacement therefore factors as
\begin{equation}
 F_N=\ee^{-x/2}\ee^{\ii\zeta^*a_N^\dagger}\ee^{\ii\zeta a_N}.
 \label{eq:projecteddisplacement}
\end{equation}
Using $\|a_N\|_2=\sqrt{N-1}$ in the two exponentials gives the second bound in Eq.~\eqref{eq:formbound}.
Harmonics with $|\bG|\ellB\gg\sqrt{N}$ thus couple exponentially weakly within the retained space.

\subsection{Flavor-dependent oscillator cutoffs}
\label{app:flavorcutoffs}

For a chiral two-component pair whose upper off-diagonal kinetic entry is proportional to $a^J$, the kinetic operator couples $\ket{n+J,B}$ to $\ket{n,A}$.
Let $N_\alpha\equiv N_\alpha^{\rm LL}$ denote the number of oscillator states retained on internal component $\alpha$, with indices $0\le n<N_\alpha$.
Choosing $N_B=N_A+J$ retains both members of every kinetic pair and the $J$ physical low-index zero modes on $B$.
With equal cutoffs $N_A=N_B=N\ge J$, the highest $J$ states on $A$ have no partners and appear as spurious zero modes.
More generally, when all leading-degree terms connecting component $\beta$ to $\alpha$ share the same ladder shift $u-v$, matching their highest retained indices requires
\begin{equation}
 N_\alpha-N_\beta=u-v .
 \label{eq:matching}
\end{equation}
These offsets are consistent if the shifts sum to zero around every closed cycle of coupled components.
One common cutoff $N^{\rm LL}$ then sets the overall basis size for each connected group.
For each layer of positive-valley TBG, the Dirac kinetic term at $B_z>0$ has $u-v=-1$, so $(N_A,N_B)=(N^{\rm LL},N^{\rm LL}+1)$ [Eq.~\eqref{eq:kineticexamples} and Appendix~\ref{app:tbg}].
Reversing the field exchanges the two counts.

When the leading terms have different ladder shifts, the weight near the cutoff helps identify spurious states in the target energy window.
Let the columns of $U_{\mathcal D}$ form an orthonormal basis for a kinetic eigenspace $\mathcal D$.
The projector onto the top $b$ oscillator states of each component and the largest weight in that layer are
\begin{equation}
\begin{aligned}
 \Pi_{\rm edge}&=\sum_\alpha\sum_{n=\max(0,N_\alpha-b)}^{N_\alpha-1}
               \ket{n,\alpha}\bra{n,\alpha},\\
 w_{\mathcal D}&=\lambda_{\max}\!\left(U_{\mathcal D}^\dagger\Pi_{\rm edge}U_{\mathcal D}\right),
\end{aligned}
 \label{eq:boundaryweight}
\end{equation}
where $\lambda_{\max}$ denotes the largest eigenvalue.
Depending only on the subspace $\mathcal D$, $w_{\mathcal D}$ is invariant under unitary rotations within a degenerate eigenspace.
Physical low-energy Landau levels decay toward the cutoff and exhibit $w_{\mathcal D}\ll1$, whereas truncation artifacts concentrate in the boundary layer with order-unity weight.

At $\phi=2/5$, doubling $N^{\rm LL}$ from 120 to 240 changes the scalar subband energies in Fig.~\ref{fig:scalar} by less than $5\times10^{-4}E_a$ on the momentum meshes of Table~\ref{tab:pwcut}.
For the moir\'e subbands in Figs.~\ref{fig:moire} and~\ref{fig:snse2}, the same test gives a maximum shift of $0.27$~meV in AA-tMoTe$_2$, with $N^{\rm LL}$ doubled from 125 in TBG and 90 in the dichalcogenides.

\section{Expansion of the periodic density operator}
\label{app:projector}
\subsection{Magnetic product and stripped Hamiltonian}

Let $o$ denote the target band group $S$ and $e$ its complement at zero field.
The recursion starts from $P_0(\bk)=\sum_{a\in o}\ket{u_{a\bk}}\bra{u_{a\bk}}$ in the fixed plane-wave basis.
For a chemical potential in a global gap, $o$ contains every band below $\mu$ in all channels.
The same construction applies to an isolated group, such as the central bands of TBG, with a finite gap to its complement at every $\bk$.

When a Bravais translation shifts both arguments of $O_B(\br,\br')$, the kernel acquires the same phase as its straight-line Peierls factor [Eqs.~\eqref{eq:strip} and~\eqref{eq:translationphase}].
Dividing out this factor therefore leaves a kernel periodic under simultaneous translations of its two arguments.
In the oblique Landau gauge~\eqref{eq:gauge}, the straight-line phase is $\theta_{\bA}(\br,\br')=-\pi\phi(\xi_1^{\br}+\xi_1^{\br'})(\xi_2^{\br}-\xi_2^{\br'})$.
Composing two kernels introduces an intermediate point $\br''$ and leaves the flux phase around a triangle,
\begin{equation}
\begin{aligned}
 &\exp\!\left[\ii\theta_{\bA}(\br,\br'')+\ii\theta_{\bA}(\br'',\br')
                         -\ii\theta_{\bA}(\br,\br')\right]\\
 &\hspace{1.0cm}=\exp\!\left\{\frac{\ii e B_z}{2\hbar}\bigl[(\br-\br'')\times(\br''-\br')\bigr]_z\right\}.
\end{aligned}
\label{eq:triangle}
\end{equation}
In the Bloch transform with phase $\ee^{-\ii\bk\cdot(\br-\br')}$, each coordinate displacement becomes $\ii\partial_{\bk}$ acting on its own matrix factor in the fixed plane-wave basis.
Expanding the exponential in Eq.~\eqref{eq:triangle} in powers of $B_z$ produces Eq.~\eqref{eq:magprod}, with the $s$th-order bidifferential operator
\begin{equation}
\begin{aligned}
 \mathcal B_s(X,Y)&=\frac{\bigl(-\ii e/(2\hbar)\bigr)^s}{s!}
 \sum_{r=0}^s(-1)^r\binom{s}{r}\\[-2pt]
 &\quad\times(\partial_x^{s-r}\partial_y^r X)\,(\partial_x^r\partial_y^{s-r} Y),
\end{aligned}
\label{eq:omega}
\end{equation}
where $\partial_x\equiv\partial_{k_x}$ and $\partial_y\equiv\partial_{k_y}$ denote Cartesian wave-vector derivatives in the fixed plane-wave basis.
Higher orders follow recursively from Pascal's identity,
\begin{equation}
\begin{aligned}
 \mathcal B_{s+1}(X,Y)={}&-\frac{\ii e}{2\hbar(s+1)}\\
 &\hspace{-2.2em}\times\bigl[\mathcal B_s(\partial_x X,\partial_y Y)
 -\mathcal B_s(\partial_y X,\partial_x Y)\bigr].
\end{aligned}
 \label{eq:productstep}
\end{equation}
At first order, $\mathcal B_1(k_x,k_y)-\mathcal B_1(k_y,k_x)=-\ii e/\hbar$ reproduces the kinetic-momentum commutator~\eqref{eq:basismomenta}.
The second-order term that enters the projector recursion is
\begin{equation}
\begin{aligned}
 \mathcal B_2(X,Y)=-\frac{e^2}{8\hbar^2}\bigl[
 &(\partial_x^2 X)(\partial_y^2 Y)+(\partial_y^2 X)(\partial_x^2 Y)\\
 &-2(\partial_x\partial_y X)(\partial_x\partial_y Y)\bigr].
\end{aligned}
 \label{eq:secondproduct}
\end{equation}
In reduced coordinates $\bk=k_1\bb_1+k_2\bb_2$, the Jacobian $(\bb_1\times\bb_2)_z=(2\pi)^2/S_0$ converts $B_z^s\mathcal B_s$ to the same derivative sum in $k_1,k_2$ with prefactor $(-\ii\phi/4\pi)^s/s!$.

The effect of phase stripping on the kinetic energy follows from the kernel of a displacement generated by the kinetic momentum,
\begin{equation}
 \bra{\br}\ee^{\ii\bm\alpha\cdot\bK}\ket{\br'}
 =\ee^{\ii\theta_{\bA}(\br,\br')}\delta^{(2)}(\br'-\br-\bm\alpha).
 \label{eq:kinetickernel}
\end{equation}
After removing the phase, the same displacement is generated by $\hatk$.
Expanding in $\bm\alpha$ symmetrizes the momentum factors at every order, so a Weyl-ordered $T_o(\bK)$ has stripped symbol $T(\hatk)$.
For purely orbital coupling this gives $\overline H_B(\bk)=H_0(\bk)$.
For other prescribed orderings we compose the factors $k_i+G_i$ in their given order using Eq.~\eqref{eq:magprod} and collect the field coefficients $H_n$.
A local spin Zeeman term with $g_s=2$ gives $H_1=W=\mu_B s_z$, where $\mu_B=e\hbar/(2m_e)$ and $s_z$ is a spin Pauli matrix.

\subsection{Arbitrary-order projector recursion}

At order $n\ge1$, the magnetic product~\eqref{eq:magprod} separates the unknown projector coefficient $P_n$ from terms already determined at lower orders.
Idempotency and commutation with $H_{\bA}$ give, respectively,
\begin{equation}
\begin{aligned}
 P_0 P_n+P_n P_0-P_n&=D_n,\\
 [H_0,P_n]&=A_n.
\end{aligned}
 \label{eq:blockeq}
\end{equation}
With $\mathcal C_s(X,Y)=\mathcal B_s(X,Y)-\mathcal B_s(Y,X)$, the sources are
\begin{equation}
\begin{aligned}
 D_n&=-\sum_{\substack{i+j+s=n\\i,j<n}}\mathcal B_s(P_i,P_j),\\
 A_n&=-\sum_{\substack{i+j+s=n\\j<n}}\mathcal C_s(H_i,P_j),
\end{aligned}
\label{eq:sources}
\end{equation}
where $i,j,s$ are nonnegative.
Either factor in the projector product can supply $P_n$, so moving the terms linear in $P_n$ to the left restricts both $i$ and $j$ to lower orders in $D_n$.
In the commutator only $j$ labels a projector, so the restriction $j<n$ leaves the term $-[H_n,P_0]$ in $A_n$ whenever the Hamiltonian has an explicit term of order $n$.
In the zero-field band basis the two left-hand sides multiply $(P_n)_{lm}$ by $f_l+f_m-1$ and $\varepsilon_{l\bk}-\varepsilon_{m\bk}$, respectively.
This gives the intrablock and across-gap entries of Eq.~\eqref{eq:psolve}~\cite{Lazzeri2003,Gonze2011}.

For example, when $\overline H_B=H_0+B_zW$ with momentum-independent $W$, the Zeeman term contributes $-[W,P_0]$ to $A_1$.
The first two orders then read~\cite{Gonze2011}
\begin{equation}
\begin{aligned}
 D_1&=\frac{\ii e}{2\hbar}[\partial_x P_0,\partial_y P_0],\\
 A_1&=-[W,P_0]-\mathcal C_1(H_0,P_0),\\
 D_2&=-P_1^2-\mathcal B_1(P_0,P_1)-\mathcal B_1(P_1,P_0)\\
    &\quad-\mathcal B_2(P_0,P_0),\\
 A_2&=-[W,P_1]-\mathcal C_1(H_0,P_1)-\mathcal C_2(H_0,P_0).
\end{aligned}
\label{eq:second}
\end{equation}
For the purely orbital calculations, set $W=0$.
More generally, a constant $W$ commuting with $P_0$ leaves $P_1$ unchanged because $-[W,P_0]_{lm}=(f_l-f_m)W_{lm}$.
Even when time reversal makes the local charge density even in field, odd-order projector matrices can enter the even-order sources, as $P_1$ does in $D_2$.

The commutator source simplifies for a purely orbital, Weyl-ordered quadratic kinetic energy with the same inverse mass tensor on every component.
Each second momentum derivative of $H_0$ is then proportional to the identity even if the momentum centers differ.
The two terms in $\mathcal C_2(H_0,P_j)$ cancel, and higher derivatives of $H_0$ vanish.
At every order $n\ge1$ this leaves
\begin{equation}
\begin{aligned}
 A_n&=-\mathcal C_1(H_0,P_{n-1})\\
    &=\frac{\ii e}{2\hbar}
      \bigl(\{\partial_x H_0,\partial_y P_{n-1}\}
           -\{\partial_y H_0,\partial_x P_{n-1}\}\bigr),
\end{aligned}
\label{eq:orbitalcommutator}
\end{equation}
where braces denote an anticommutator.
We retain the general sum in Eq.~\eqref{eq:sources} for models with higher-degree kinetic polynomials, explicit field terms, or component-dependent mass tensors such as those in twisted 1T-SnSe$_2$.

Once $P_n(\bk)$ is rotated back to the fixed plane-wave basis, reinstating the straight-line phase reconstructs the nonlocal one-particle density matrix to order $N$,
\begin{equation}
\begin{aligned}
 \rho_{\le N}(\br,\br')={}&\ee^{\ii\theta_{\bA}(\br,\br')}
  \int_{\rm BZ}\frac{\dd^2k}{(2\pi)^2}\,\ee^{\ii\bk\cdot(\br-\br')}\\
 &{}\times\sum_{\bG,\bG'}\ee^{\ii(\bG\cdot\br-\bG'\cdot\br')}
  [P_{\le N}(\bk)]_{\bG,\bG'},
\end{aligned}
\label{eq:kernel}
\end{equation}
where $P_{\le N}(\bk)=\sum_{n=0}^N B_z^n P_n(\bk)$ and each $[P_{\le N}(\bk)]_{\bG,\bG'}$ is an $M\times M$ internal-space matrix.
Under $\bA\to\bA+\nabla\chi$, the prefactor in Eq.~\eqref{eq:kernel} supplies the gauge phase $\ee^{-\ii e[\chi(\br)-\chi(\br')]/\hbar}$ at every truncation order.
Setting $\br=\br'$ removes this phase, and tracing over the internal components recovers the density~\eqref{eq:local}.

\subsection{Mixed momentum derivatives in a fixed basis}

We take momentum derivatives in the fixed plane-wave basis and then rotate all matrices at $\bk_0$ with the same unitary $U(\bk_0)$ that diagonalizes $H_0(\bk_0)$.
For the first derivative of $P_0$, differentiating $P_0^2=P_0$ sets both intrablock parts to zero.
Differentiating $[H_0,P_0]=0$ fixes the remaining entries,
\begin{equation}
 (\partial_i P_0)_{lm}=
 \begin{cases}
 \displaystyle\frac{(f_l-f_m)(\partial_i H_0)_{lm}}
 {\varepsilon_{l\bk_0}-\varepsilon_{m\bk_0}}, & f_l\ne f_m,\\[4pt]
 0, & f_l=f_m.
 \end{cases}
 \label{eq:dkp}
\end{equation}
giving the derivatives needed in Eq.~\eqref{eq:second}.

For higher derivatives let $\partial^{\bm\gamma}=\partial_x^{\gamma_x}\partial_y^{\gamma_y}$, with $|\bm\gamma|=\gamma_x+\gamma_y$.
The product rule gives the weight $\binom{\bm\gamma}{\bm\delta}=\binom{\gamma_x}{\delta_x}\binom{\gamma_y}{\delta_y}$ for $\bm\delta\le\bm\gamma$ componentwise.
For $|\bm\gamma|>0$, the same two identities give
\begin{equation}
\begin{aligned}
 &P_0(\partial^{\bm\gamma}P_0)+(\partial^{\bm\gamma}P_0)P_0-\partial^{\bm\gamma}P_0\\
 &\qquad=-\sum_{\bm0<\bm\delta<\bm\gamma}\binom{\bm\gamma}{\bm\delta}
     (\partial^{\bm\delta}P_0)(\partial^{\bm\gamma-\bm\delta}P_0),\\
 &[H_0,\partial^{\bm\gamma}P_0]
   =-\sum_{\bm0<\bm\delta\le\bm\gamma}\binom{\bm\gamma}{\bm\delta}
     [\partial^{\bm\delta}H_0,\partial^{\bm\gamma-\bm\delta}P_0].
\end{aligned}
\label{eq:zeromixed}
\end{equation}
The first sum omits the two endpoints $\bm\delta=\bm0,\bm\gamma$, and the second omits only $\bm\delta=\bm0$.
At field order $n\ge1$, differentiating Eq.~\eqref{eq:blockeq} instead gives
\begin{align}
 &P_0(\partial^{\bm\gamma}P_n)+(\partial^{\bm\gamma}P_n)P_0-\partial^{\bm\gamma}P_n\nonumber\\
 &\qquad=\partial^{\bm\gamma}D_n
    -\sum_{\bm0<\bm\delta\le\bm\gamma}\binom{\bm\gamma}{\bm\delta}
     \{\partial^{\bm\delta}P_0,\partial^{\bm\gamma-\bm\delta}P_n\},\label{eq:dkpn}\\
 &[H_0,\partial^{\bm\gamma}P_n]
   =\partial^{\bm\gamma}A_n-\sum_{\bm0<\bm\delta\le\bm\gamma}\binom{\bm\gamma}{\bm\delta}
     [\partial^{\bm\delta}H_0,\partial^{\bm\gamma-\bm\delta}P_n],\nonumber
\end{align}
where the derivatives of $D_n$ and $A_n$ follow by applying the product rule to Eq.~\eqref{eq:sources}.
The unknown derivative in each equation has the same block solution as $P_n$ in Eq.~\eqref{eq:psolve}.
At field order $n$, keeping all derivatives with $|\bm\gamma|\le N-n$ suffices to reach order $N$.

\subsection{Local-coordinate recursion for few occupied bands}

For a target group of $N_o$ bands in a plane-wave basis of dimension $N_{\rm PW}$, one can propagate a rectangular matrix $Z$ with one column per target band.
When $N_o\ll N_{\rm PW}$, the leading matrix products per step then cost $O(N_{\rm PW}^2 N_o)$ instead of $O(N_{\rm PW}^3)$.
At $\bk_0$ use the occupied and empty blocks of the rotated basis from the preceding subsection.
Write $X_{n,\bm\gamma}=\partial^{\bm\gamma}([B_z^n]\overline X)|_{\bk_0}$ for a field coefficient and its momentum derivatives at this point.
The zero-field value of $(P_B)_{oo}$ there is $I_o$, so its inverse exists order by order.
A set of columns spanning the target subspace is
\begin{equation}
 P_B\binom{I_o}{0}(P_B)_{oo}^{-1}
 =\binom{I_o}{Z},\qquad Z_{0,\bm0}=0 .
 \label{eq:graphcolumns}
\end{equation}
Acting with $H_{\bA}$ on these columns maps them into the same subspace.
The upper and lower blocks of this invariance condition give
\begin{equation}
H_{\rm eff}=H_{oo}+H_{oe}Z,\qquad
H_{eo}+H_{ee}Z=ZH_{\rm eff}.
 \label{eq:graphinvariance}
\end{equation}
Here products denote operator composition before the straight-line phase is stripped.
Their coefficients combine the magnetic product~\eqref{eq:magprod} with ordinary momentum differentiation.
Hermitian conjugation commutes with phase stripping because $\theta_{\bA}(\br',\br)=-\theta_{\bA}(\br,\br')$.

For $(n,\bm\gamma)\ne(0,\bm0)$, remove the two endpoint terms of a product by writing
\begin{align}
 [XY]'_{n,\bm\gamma}=(XY)_{n,\bm\gamma}-X_{0,\bm0}Y_{n,\bm\gamma}-X_{n,\bm\gamma}Y_{0,\bm0}. \label{eq:graphprime}
\end{align}
The primed product uses coefficients at lower field order or, within the same order, lower derivative order.
At $\bk_0$ the zero-field Hamiltonian is diagonal and $Z_{0,\bm0}=0$.
Separating the endpoint terms in Eq.~\eqref{eq:graphinvariance} then yields
\begin{equation}
\begin{aligned}
 &(H_{\rm eff})_{n,\bm\gamma}=(H_{oo})_{n,\bm\gamma}+[H_{oe}Z]'_{n,\bm\gamma},\\
 &(Z_{n,\bm\gamma})_{ba}=(\varepsilon_{a\bk_0}-\varepsilon_{b\bk_0})^{-1}\\
 &\quad\times\bigl[(H_{eo})_{n,\bm\gamma}+[H_{ee}Z]'_{n,\bm\gamma}-[Z H_{\rm eff}]'_{n,\bm\gamma}\bigr]_{ba},
\end{aligned}
\label{eq:graphsolve}
\end{equation}
where $a\in o$ and $b\in e$, so every denominator spans the insulating gap.
To recover the orthogonal projector from these columns, let $M=(I_o+Z^\dagger Z)^{-1}$ be the inverse Gram matrix, with $M_{0,\bm0}=I_o$.
The projector has the block form
\begin{equation}
 P_B=\begin{pmatrix}M & M Z^\dagger\\ Z M & Z M Z^\dagger\end{pmatrix}.
 \label{eq:graphreconstruct}
\end{equation}
Its Taylor--derivative coefficients follow sequentially from
\begin{equation}
\begin{aligned}
 &M_{n,\bm\gamma}=-[Z^\dagger Z]'_{n,\bm\gamma}-\bigl[(Z^\dagger Z)M\bigr]'_{n,\bm\gamma},\\
 &(ZM)_{n,\bm\gamma}=Z_{n,\bm\gamma}+[ZM]'_{n,\bm\gamma},
\end{aligned}
\label{eq:graphgram}
\end{equation}
with the empty--empty block at $\bm\gamma=\bm0$ evaluated as $(ZMZ^\dagger)_{n,\bm0}=[(ZM)Z^\dagger]'_{n,\bm0}$.

\subsection{St\v{r}eda constraint, analytic two-band model, and numerical checks}
\label{app:dirac}

The uniform density harmonic in Eq.~\eqref{eq:local} satisfies $S_0\rho_{n,\bm0}=\av{\Tr P_n}{BZ}$.
Under the reciprocal-lattice identification of the plane-wave labels, boundary terms cancel in the BZ trace.
For $s\ge1$, repeated integration by parts in Eq.~\eqref{eq:omega} gives
\begin{equation}
\begin{aligned}
 \av{\Tr\mathcal B_s(X,Y)}{BZ}
 ={}&\frac{\bigl(\ii e/(2\hbar)\bigr)^s}{s!}\av{\Tr(X\,\partial_x^s\partial_y^s Y)}{BZ}\\
 &\times\sum_{r=0}^s(-1)^r\binom{s}{r}=0.
\end{aligned}
 \label{eq:bztrace}
\end{equation}
At first order, the block solution~\eqref{eq:psolve} and the idempotency source $D_1$ give
\begin{equation}
\begin{aligned}
 \Tr P_1(\bk)&=\Tr[(2P_0-I)D_1]\\
 &=\frac{\ii e}{\hbar}\Tr\!\left(P_0[\partial_xP_0,\partial_yP_0]\right).
\end{aligned}
 \label{eq:trpfirst}
\end{equation}
Integrating this expression relates the linear density response to the zero-field Chern number of $S$,
\begin{equation}
 C_S=\frac{\ii}{2\pi}\int_{\rm BZ}\dd^2k\,\Tr\!\bigl(P_0[\partial_x P_0,\partial_y P_0]\bigr),
 \label{eq:zerochern}
\end{equation}
which coincides with $C_{\rm occ}$ when $S$ comprises all occupied bands below $\mu$ and fixes the linear filling slope $\partial_{B_z}\nu_S|_0=S_0 C_S/\Phi_0$.
Along a connected open gap, $C_S$ remains constant [Eq.~\eqref{eq:magneticstreda}], so the uniform density harmonics satisfy
\begin{equation}
\begin{gathered}
 S_0\rho_{0,\bm0}=\nu_S(0),\qquad
 \Phi_0\rho_{1,\bm0}=C_S,\\
 \rho_{n,\bm0}=0\quad (n\ge2).
\end{gathered}
 \label{eq:meandensity}
\end{equation}
The subspace energy per primitive cell is $u_S=\av{\Tr\overline{H_{\bA}P_B}}{BZ}$~\cite{Gonze2011}.
For Weyl-ordered orbital coupling, Eq.~\eqref{eq:bztrace} removes all derivative terms from this trace.
Only $\av{\Tr(H_0P_n)}{BZ}$ contributes at order $B_z^n$, giving the energy coefficients used in Eqs.~\eqref{eq:sheetorbital} and~\eqref{eq:finitechi}.

A massive Dirac crossing gives an analytic example of the two sources.
For a single spinless cone with velocities $v_x,v_y$ and gap $\Delta=2|m|$, the Hamiltonian and lower-band projector are
\begin{equation}
\begin{aligned}
 H_0(\bk)&=\bm d\cdot\bm\sigma,\qquad
 \bm d=(\hbar v_x k_x,\hbar v_y k_y,m),\\
 P_0(\bk)&=\tfrac12(I-\hat{\bm d}\cdot\bm\sigma),\qquad
 \hat{\bm d}=\bm d/d ,
\end{aligned}
 \label{eq:massivedirac}
\end{equation}
where $d=|\bm d|$, $\bm d_\perp=(\hbar v_x k_x,\hbar v_y k_y,0)$, and $d_\perp=|\bm d_\perp|$.
Linearity in $\bk$ eliminates all second and higher momentum derivatives of $H_0$.
For the first-order orbital source $A_1=-\mathcal C_1(H_0,P_0)$, the Pauli anticommutator gives $\{\partial_i H_0,\partial_j P_0\}=-(\partial_i\bm d\cdot\partial_j\hat{\bm d})I$.
Its scalar factor is symmetric in $i,j$ because
\begin{equation}
 \partial_i\bm d\cdot\partial_j\hat{\bm d}
 =\frac{\partial_i\bm d\cdot\partial_j\bm d
        -(\partial_i d)(\partial_j d)}{d}.
 \label{eq:diracsource}
\end{equation}
The $xy$ and $yx$ terms in $A_1$ therefore cancel.
The idempotency source remains finite, $D_1=-[e\hbar m v_xv_y/(4d^3)]\hat{\bm d}\cdot\bm\sigma$.
Using these sources in Eqs.~\eqref{eq:second} and~\eqref{eq:psolve} gives
\begin{align}
 P_1(\bk)&=\frac{e\hbar m v_x v_y}{4d^3}\,I,\label{eq:diracprojectors}\\
 P_2(\bk)&=\frac{e^2\hbar^2 v_x^2 v_y^2}{16d^7}
 \bigl[(6m^2+d_\perp^2)\bm d_\perp\cdot\bm\sigma-5m d_\perp^2\sigma_z\bigr].\nonumber
\end{align}
The linear density response $\Tr P_1(\bk)=(e/\hbar)\Omega_z(\bk)$ follows the Berry curvature $\Omega_z(\bk)=\hbar^2 m v_x v_y/(2d^3)$ of the lower band~\cite{XiaoYaoNiu2007}.
It is concentrated near the gap minimum, where $d_\perp\lesssim|m|$.
The second-order projector has zero trace at each $\bk$ and contributes $\Tr[H_0(\bk)P_2(\bk)]=e^2\hbar^2 v_x^2 v_y^2 d_\perp^2/(8d^5)$ to the energy integrand.
Integration over the momentum plane gives the diamagnetic sheet susceptibility of the spinless cone,
\begin{equation}
 \chi_{\rm orb}^{\rm Dirac}
 =-2\int\frac{\dd^2k}{(2\pi)^2}\Tr\bigl[H_0(\bk)P_2(\bk)\bigr]=-\frac{e^2|v_x v_y|}{12\pi|m|}.
 \label{eq:diracsusc}
\end{equation}
The coefficients in Eq.~\eqref{eq:diracprojectors} identify the dimensionless field scale at the gap minimum,
\begin{equation}
 \lambda_B=\frac{e\hbar|B_z||v_x v_y|}{m^2}
          =\frac{\hbar^2|v_x v_y|}{m^2\ellB^2}
          =\frac{4\hbar^2|v_x v_y|}{\Delta^2\ellB^2},
 \label{eq:weakscale}
\end{equation}
which also governs the exact Landau levels $E_{n,\pm}=\pm|m|\sqrt{1+2n\lambda_B}$ for $n\ge1$.

For Fig.~\ref{fig:densities}(a,b) we evaluate the density on a $32\times32$ real-space grid and measure the cell-averaged error $\|\delta\rho\|_{\rms}^2=S_0^{-1}\int_{\rm cell}\dd^2r\,|\delta\rho(\br)|^2$.
The primitive-BZ meshes for the perturbative recursion [Eqs.~\eqref{eq:graphsolve}--\eqref{eq:graphgram}] are $32\times32$ for the scalar lattices, $17\times17$ for both SnSe$_2$ stackings, and $66\times66$ for the TBG density through sixth order.
The MoTe$_2$ and WSe$_2$ valence subspaces use $24\times24$ and $48\times48$ meshes, respectively.
In the same order (scalar, SnSe$_2$, TBG, MoTe$_2$, WSe$_2$), the plane-wave cutoffs $G_{\rm cut}/G_{\min}$ are $6$, $6.5$, $6$, $8$, and $6$.
The finite-field MBLL reference uses refined momentum meshes and oscillator cutoffs $N^{\rm LL}=\lceil c_{\rm LL}/|\phi|\rceil$, with the TBG flavor offsets of Appendix~\ref{app:flavorcutoffs}.
Across all tested gaps, the integrated St\v{r}eda slope $\Phi_0\rho_{1,\bm0}$ reproduces the integer Chern number $C_S$ to better than $10^{-10}$, while $|(\Phi_0^2/S_0)\rho_{2,\bm0}|<10^{-7}$.

We extract the zero-field magnetization and susceptibility from polynomial fits to $u^{\rm LL}(\phi)$ with a free intercept $c_0$, which absorbs the small energy offset due to the kinetic-energy cutoff.
For the square lattice the fit is cubic in $\phi^2$ over $0<\phi\le1/30$, and for the triangular lattice it is quadratic in $\phi^2$ over $0<\phi\le1/46$.
Both SnSe$_2$ stackings use a linear fit in $\phi^2$ over $0<\phi\le1/30$.
The $+K$-valley fits retain both field signs and allow odd powers of $\phi$.
In MoTe$_2$ the fits over $0<|\phi|\le1/10$ are quartic for V1 and sixth degree for V1--2.
In WSe$_2$ we use a quartic fit over $0<|\phi|\le1/30$ for each band group.
The extrapolations agree with Eq.~\eqref{eq:sheetorbital} within $0.03\%$ for $M_{\rm orb}$ and $0.2\%$ for $\chi_{\rm orb}^{2{\rm D}}$ apart from WSe$_2$ V1, whose susceptibility differs by about $0.5\%$.
For scale, the spinless two-dimensional free-electron Landau susceptibility is $-e^2/(24\pi m_e)=-0.374$~nA/T, with $1~\text{nA}/\text{T}=10^{-9}~\text{J}\,\text{T}^{-2}\,\text{m}^{-2}\simeq1.08\times10^{-4}\,\mu_B\,\text{T}^{-1}\,\text{nm}^{-2}$.
At finite flux, $\chi_{\rm diff}^{\rm LL}(\phi)$ is extracted from local cubic fits of $u^{\rm LL}(\phi)-c_0$ over neighboring rational fluxes, whereas $\chi_{\rm eff}^{\rm LL}(\phi)$ follows from Eq.~\eqref{eq:finitechi} with $u_S(\phi)$ replaced by $u^{\rm LL}(\phi)-c_0+u_S(0)$.

\section{Continuum models and parameters}
\label{app:models}

\subsection{Scalar potentials and isolated band groups}

For the square lattice we take $\ba_1=a(1,0)$ and $\ba_2=a(0,1)$, with reciprocal vectors $\bb_i=(2\pi/a^2)\ba_i$.
The triangular, honeycomb, and kagome potentials share the primitive vectors ($b=4\pi/(\sqrt{3}a)$)
\begin{equation}
\begin{aligned}
 \ba_1&=a(\sqrt{3}/2,1/2), & \ba_2&=a(0,1),\\
 \bb_1&=b(1,0), & \bb_2&=b(-1/2,\sqrt{3}/2).
\end{aligned}
\label{eq:scalartriangularcell}
\end{equation}

Write $c(\bQ)=\cos(\bQ\cdot\br)$ and define the first-shell star $(\bQ_1,\bQ_2,\bQ_3)=(\bb_1,\bb_2,-\bb_1-\bb_2)$ with $\bQ_4=\bQ_1$.
The four periodic scalar potentials are
\begin{equation}
\begin{aligned}
 V_{\rm sq}&=-2V_0[c(\bb_1)+c(\bb_2)],\\
 V_{\rm tri}&=-2V_0\sum_{j=1}^3 c(\bQ_j),\\
 V_{\rm hon}&=2V_1\sum_{j=1}^3 c(\bQ_j),\\
 V_{\rm kag}&=V_{\rm hon}
       +2V_2\sum_{j=1}^3 c(\bQ_j-\bQ_{j+1}).
\end{aligned}
\label{eq:scalarpotentials}
\end{equation}
We take $V_0=3E_a$ for the square and triangular lattices, $V_1=10E_a$ for honeycomb, and $(V_1,V_2)=(10,5)E_a$ for kagome, with $E_a=\hbar^2/(m_ea^2)$.
The square and triangular potentials have their minima at the Bravais lattice sites.
For honeycomb and kagome the inequivalent minima are
\begin{equation}
\begin{aligned}
 \br_{\rm hon}&=\pm(\ba_1+\ba_2)/3,\\
 \br_{\rm kag}&\in\{\ba_1/2,\,\ba_2/2,\,(\ba_1+\ba_2)/2\}.
\end{aligned}
\label{eq:scalarminima}
\end{equation}

To check that the honeycomb and kagome band groups remain isolated over $0\le\phi\le1$, we include the first subband above the $2q$ and $3q$ subbands shown in Fig.~\ref{fig:scalar}(c,d), respectively.
We use $q_{\max}=100$ and $N^{\rm LL}=\lceil48/|\phi|\rceil$ at nonzero flux.
The smallest indirect gaps above the two groups occur at $\phi=1$ and measure $4.39E_a$ for honeycomb and $1.78E_a$ for kagome.
Table~\ref{tab:pwcut} gives the reference meshes for all models.
For honeycomb at $\phi=1/3$, we refine the momentum mesh to locate the band edges.

\begin{table}[t]
\caption{Zero-field plane-wave cutoffs $G_{\rm cut}/G_{\min}$ for band paths and Wannier projections, together with reference meshes $(K_1,K_2)$ for the Hofstadter spectra.
Except in the TBG Wannier projections, we retain plane waves $\ee^{\ii(\bk+\bG)\cdot\br}$ satisfying $|\bG|\le G_{\rm cut}$, where $G_{\min}$ is the shortest nonzero reciprocal-vector length.
At flux $p/q$, the $\Gamma$-centered magnetic mesh contains $\lceil K_1/q\rceil\times\lceil K_2/q\rceil$ points along $\bb_1/q$ and $\bb_2/q$, with at least one point in each direction.
The two TBG projection radii are measured from each layer's Dirac point and correspond to the ten-band and clover models, respectively.}
\label{tab:pwcut}
\centering
\begin{tabular}{@{}lccc@{}}
\toprule
Model & Path & Projection & $(K_1,K_2)$\\
\midrule
Square & 6 & 7 & $(24,24)$\\
Triangular & 6 & 7 & $(36,36)$\\
Honeycomb & 6 & 7 & $(24,24)$\\
Kagome & 6 & 7 & $(36,36)$\\
TBG, $1.05^\circ$ & 6 & 4.5, 5.5 & $(24,24)$\\
AA-tMoTe$_2$, $3.15^\circ$ & 6 & 6 & $(24,24)$\\
AA-tWSe$_2$, $3.15^\circ$ & 6 & \textemdash & $(24,24)$\\
AA-tSnSe$_2$, $3.89^\circ$ & 6 & 5.5 & $(12,96)$\\
AB-tSnSe$_2$, $3.89^\circ$ & 6 & 5.5 & $(24,24)$\\
\bottomrule
\end{tabular}
\end{table}

\subsection{Twisted bilayer graphene}
\label{app:tbg}

In the layer--sublattice basis $(A_1,B_1,A_2,B_2)$, let $\eta=\pm1$ label the two valleys and $\bm\sigma_\eta=(\eta\sigma_x,\sigma_y)$ act on sublattice space.
In the periodic layer basis, the Bistritzer--MacDonald Hamiltonian reads~\cite{BistritzerMacDonald2011}
\begin{equation}
\begin{gathered}
 H_{\bA,\eta}^{\rm BM}
 =\begin{pmatrix}h_1^\eta&U_\eta(\br)\\ U_\eta^\dagger(\br)&h_2^\eta\end{pmatrix},\\
 h_l^\eta=\hbar v_F(\bK-\eta\bm K_l)\cdot\bm\sigma_\eta .
\end{gathered}
\label{eq:bmhamiltonian}
\end{equation}
We use the triangular lattice of Eq.~\eqref{eq:scalartriangularcell} with $a=a_{\rm M}$.
The graphene lattice constant $a_{\rm g}$, the moir\'e period, and the two layer Dirac momenta are
\begin{equation}
\begin{aligned}
 a_{\rm g}&=\frac{4\pi}{3|\bm K_{\rm g}|},&
 a_{\rm M}&=\frac{a_{\rm g}}{2\sin(\theta/2)},\\
 \bm K_1&=(\bb_1-\bb_2)/3,&
 \bm K_2&=(2\bb_1+\bb_2)/3 .
\end{aligned}
\label{eq:bmlayercenters}
\end{equation}
With $\omega=\ee^{2\pi\ii/3}$, the three interlayer tunneling harmonics are
\begin{equation}
\begin{aligned}
 U_\eta(\br)&=W_0+W_\eta\ee^{-\ii\eta\bb_2\cdot\br}
                 +W_{-\eta}\ee^{-\ii\eta(\bb_1+\bb_2)\cdot\br},\\
 W_j&=\begin{pmatrix}w_0&w_1\omega^j\\w_1\omega^{-j}&w_0\end{pmatrix}.
\end{aligned}
\label{eq:bmtunnel}
\end{equation}
We use the parameters of Refs.~\cite{Song2022TopologicalHeavyFermion,Shi2022HeavyFermion} at $\theta=1.05^\circ$:
$|\bm K_{\rm g}|=1.703\,\uA^{-1}$, $\hbar v_F=5.944$~eV\,\AA, and $(w_0,w_1)=(88,110)$~meV.
The moir\'e period is $134.22\,\uA$, and one flux quantum corresponds to $26.5$~T.
For the positive-field spectrum we use $q_{\max}=50$ and retain $(N^{\rm LL},N^{\rm LL}+1)$ oscillators on the two sublattices of each layer, with $N^{\rm LL}=\lceil50/|\phi|\rceil$ (Appendix~\ref{app:flavorcutoffs}).

\subsection{Semiconductor bilayers with valence states at \texorpdfstring{$K$}{K}}
\label{app:tmd}

For the two $K$-valley homobilayers we take $\ba_{1,2}=a_{\rm M}(\sqrt{3}/2,\mp1/2)$, with $a_{\rm M}=a_0/[2\sin(\theta/2)]$ for monolayer lattice constant $a_0$ and twist angle $\theta$.
In the periodic layer basis the Hamiltonian at valley $\eta K$ ($\eta=\pm1$) is
\begin{equation}
\begin{gathered}
 H_{\bA,\eta}
 =\begin{pmatrix}h_b^\eta+V_b(\br)&U_\eta(\br)\\
          U_\eta^*(\br)&h_t^\eta+V_t(\br)\end{pmatrix},\\
 h_l^\eta=-\frac{\hbar^2}{2m^*}\,|\bK-\eta\bm\kappa_l|^2 ,
 \quad l=b,t,
\end{gathered}
\label{eq:tmdhamiltonian}
\end{equation}
where $b$ and $t$ label the bottom and top layers.
We use valence-electron energies, so the positive effective mass $m^*$ enters with a minus sign.
The two source models use opposite conventions for the relative layer rotation~\cite{Jia2024MoTe2,Xia2025WSe2}.
In our reciprocal coordinates their layer centers at $+K$ are
\begin{equation}
\begin{gathered}
 \bm c_1=(\bb_1+2\bb_2)/3,\qquad \bm c_2=(2\bb_1+\bb_2)/3,\\
 (\bm\kappa_b,\bm\kappa_t)=
 \begin{cases}
  (\bm c_1,\bm c_2) & \text{AA-tMoTe$_2$},\\
  (\bm c_2,\bm c_1) & \text{AA-tWSe$_2$}.
 \end{cases}
\end{gathered}
\label{eq:tmdlayercenters}
\end{equation}
At zero layer bias, exchanging the two layer labels together with their matrix elements leaves the spectrum and band Chern numbers unchanged.

For AA-tMoTe$_2$, the first- and second-shell harmonics of the intralayer potential ($S_1,S_2$) and interlayer tunneling ($S_t,S_t'$) are
\begin{equation}
\begin{aligned}
 S_1&=\{\bb_1,\bb_2,-\bb_1-\bb_2\},\\
 S_2&=\{\bb_1+2\bb_2,-2\bb_1-\bb_2,\bb_1-\bb_2\},\\
 S_t&=\{\bm0,\bb_2,-\bb_1\},\\
 S_t'&=\{\bb_2-\bb_1,\bb_1+\bb_2,-\bb_1-\bb_2\}.
\end{aligned}
\label{eq:tmdharmonics}
\end{equation}
In the periodic basis, the model of Ref.~\cite{Jia2024MoTe2} reads
\begin{equation}
\begin{aligned}
 V_{b,t}(\br)&=2V_1\sum_{\bG\in S_1}\cos(\bG\cdot\br\mp\psi)\\
             &\quad+2V_2\sum_{\bG\in S_2}\cos(\bG\cdot\br),\\
 U_\eta(\br)&=w_1\sum_{\bG\in S_t}\ee^{\ii\eta\bG\cdot\br}
              +w_2\sum_{\bG\in S_t'}\ee^{\ii\eta\bG\cdot\br},
\end{aligned}
\label{eq:motepot}
\end{equation}
with the upper sign for $b$.
The periodic tunneling $U_\eta$ follows from the tunneling $t_\eta$ in the original layer basis through the change of envelope
\begin{equation}
\begin{aligned}
 \Psi^{\rm orig}_l(\br)&=\ee^{-\ii\eta\bm\kappa_l\cdot\br}\Psi^{\rm per}_l(\br),\\
 U_\eta(\br)&=\ee^{\ii\eta(\bm\kappa_b-\bm\kappa_t)\cdot\br}t_\eta(\br).
\end{aligned}
\label{eq:motetunnelingphase}
\end{equation}
Here $\bm\kappa_b-\bm\kappa_t=(\bb_2-\bb_1)/3$.

We take the harmonic amplitudes from the fit at $3.89^\circ$ in Table~I of Ref.~\cite{Jia2024MoTe2} and use them to compute the spectrum at $3.15^\circ$.
The parameters are $(V_1,w_1,V_2,w_2)=(7.94,-10.77,20.00,10.21)$~meV, $\psi=-88.43^\circ$, and $m^*=0.62m_e$.
At the calculation angle, $a_0=3.52\,\uA$ gives $a_{\rm M}=64.03\,\uA$ and $116.5$~T per flux quantum.
With these inputs, the zero-field indirect gaps below the three highest valence bands are $5.69$, $11.17$, and $6.36$~meV in descending band order.

For AA-tWSe$_2$ at zero layer bias, we use the $+K$ convention and parameter set of Xia \textit{et al.}~\cite{Xia2025WSe2} [Methods, Eqs.~(1)--(3)].
Only $S_1$ and $S_t$ enter the potential and tunneling,
\begin{equation}
\begin{aligned}
 V_{b,t}(\br)&=2V\sum_{\bG\in S_1}\cos(\bG\cdot\br\mp\psi),\\
 U_+(\br)&=w\sum_{\bG\in S_t}\ee^{-\ii\bG\cdot\br},
\end{aligned}
\label{eq:wsepotential}
\end{equation}
with the upper sign for $b$.
Here $m^*=0.45m_e$, $V=9.0$~meV, $\psi=128^\circ$, and $w=18.0$~meV, with the potential and tunneling parameters from Ref.~\cite{Devakul2021WSe2}.
For $a_0=3.317\,\uA$ and the commensurate angle $\theta=3.15^\circ$, the period is $a_{\rm M}=60.35\,\uA$ and one flux quantum corresponds to $131.1$~T.
These parameters give zero-field indirect gaps of $2.34$ and $8.96$~meV below the highest and second-highest valence bands, respectively.
The third and fourth bands overlap indirectly but remain separated at each $\bk$, so each has a well-defined Chern number.

\begin{table*}[!tp]
\caption{First-harmonic Fourier coefficients (meV) of Eq.~\eqref{eq:snpotential} at $3.89^\circ$ in the common plane-wave basis, obtained from the AA-tSnSe$_2$ and AB-tSnSe$_2$ fits of Ref.~\cite{Calugaru2025}. 
The parameters $(A,B,D,\Delta)$ in meV are $(66.968,0.708,25.061,178.410)$ for AA and $(67.408,-3.307,22.047,155.866)$ for AB.
}
\label{tab:snfourier}
\centering
\begin{tabular}{@{}llrrrrrr@{}}
\toprule
Stacking & $\bm g$ & $d_-$ & $d_+$ & $u_0$ & $u_x$ & $u_y$ & $u_z$\\
\midrule
AA & $\bm0$ & $0$ & $0$ & $98.140-65.292\ii$ & $0$ & $-0.952+0.771\ii$ & $-0.559+0.583\ii$\\
 & $\bb_1$ & $33.322+2.077\ii$ & $33.322+2.077\ii$ & $98.140+65.292\ii$ & $0$ & $0.952+0.771\ii$ & $0.559+0.583\ii$\\
 & $\bb_2$ & $32.911-29.352\ii$ & $-23.525+29.920\ii$ & $-18.700$ & $0.021$ & $0.446\ii$ & $1.010\ii$\\
 & $\bb_1-\bb_2$ & $-23.525+29.920\ii$ & $32.911-29.352\ii$ & $-18.700$ & $-0.021$ & $0.446\ii$ & $1.010\ii$\\
\midrule
AB & $\bm0$ & $0$ & $0$ & $-84.937$ & $3.653\ii$ & $-0.226$ & $0.010\ii$\\
 & $\bb_1$ & $-20.289-19.461\ii$ & $-20.289+19.461\ii$ & $-84.937$ & $3.653\ii$ & $0.226$ & $0.010\ii$\\
 & $\bb_2$ & $-56.732+21.782\ii$ & $24.945-6.242\ii$ & $57.034-12.005\ii$ & $1.267-1.371\ii$ & $0$ & $-1.780+0.874\ii$\\
 & $\bb_1-\bb_2$ & $24.945+6.242\ii$ & $-56.732-21.782\ii$ & $57.034+12.005\ii$ & $-1.267-1.371\ii$ & $0$ & $1.780+0.874\ii$\\
\bottomrule
\end{tabular}
\end{table*}

For both materials, time reversal relates the Fourier matrices and orbital energies of the opposite valleys,
\begin{equation}
\begin{aligned}
 &V_{\bG}^{-K}=(V_{-\bG}^{+K})^*=(V_{\bG}^{+K})^T,\\
& E_{-K}(\bk,B_z)=E_{+K}(-\bk,-B_z).
\end{aligned}
\label{eq:tmdvalleyreversal}
\end{equation}
A gap above $r$ occupied magnetic levels has signed filling $\nu_{\rm rel}=(r-D)/q$, where $D$ is the full single-valley matrix dimension.
For Fig.~\ref{fig:moire}(b,c) we cover $-1\le\phi\le1$ with $q_{\max}=50$, the meshes of Table~\ref{tab:pwcut}, and $N^{\rm LL}=\lceil36/|\phi|\rceil$ oscillators per layer at nonzero flux.

\subsection{Conduction states at \texorpdfstring{$M$}{M} in twisted \texorpdfstring{1T-SnSe$_2$}{1T-SnSe2}}
\label{app:snse2}

We use the finite-angle first-harmonic fits for relaxed bilayers from Ref.~\cite{Calugaru2025}, each with 16 independent potential parameters.
The AA fit is given in Supplementary Fig.~S31(b) and Table~S11 of that work, and the AB fit in Fig.~S37(b) and Table~S15.
For the commensurate $3.89^\circ$ structure, $a_0=3.811\,\uA$ gives $a_{\rm M}=\sqrt{217}\,a_0=56.14\,\uA$.
At this moir\'e period, one flux quantum per cell corresponds to $151.52$~T.
In Ref.~\cite{Calugaru2025}, the primitive vectors are
\begin{equation}
\begin{aligned}
 \ba_1&=a_{\rm M}(\sqrt{3}/2,-1/2), & \ba_2&=a_{\rm M}(0,1),\\
 \bb_1&=q_*(2,0), & \bb_2&=q_*(1,\sqrt{3}).
\end{aligned}
\label{eq:sncell}
\end{equation}
Here $q_*=2\pi/(\sqrt{3}a_{\rm M})$.
We label the three $M$ valleys by $\eta=0,1,2$ and the bottom and top layers by $l=-1,+1$ (written $-,+$ in subscripts).
The monolayer valley centers differ by $\bm q_\eta=\bm M_{\eta,-}-\bm M_{\eta,+}=R^\eta q_*(1,0)$, where $R=C_{3z}$ rotates counterclockwise by $2\pi/3$.
Each valley forms a separate block with basis $(-,\uparrow),(-,\downarrow),(+,\uparrow),(+,\downarrow)$ in a spin frame rotated with the valley.

In Ref.~\cite{Calugaru2025}, a plane wave in layer $l$ carries momentum $\bm M_{\eta l}+\bk-\bQ$.
Its label $\bQ$ runs over a shifted reciprocal lattice $\bm q_{\eta+l}+\mathcal L^*$, where $\mathcal L^*=\mathbb Z\bb_1+\mathbb Z\bb_2$ and $\eta+l$ is taken modulo three.
To express both layers on the same reciprocal lattice, we first choose one representative from each shifted lattice,
\begin{equation}
\begin{gathered}
 \bm\kappa_{0,-}=\frac{\bb_2}{2},\quad \bm\kappa_{0,+}=\frac{\bb_2-\bb_1}{2},\quad
 \bm\kappa_{\eta l}=R^\eta\bm\kappa_{0l}.
\end{gathered}
\label{eq:snlayercenters}
\end{equation}
We then label each plane wave by a reciprocal vector $\bG$,
\begin{equation}
 \bG=\bm\kappa_{\eta l}-\bQ,\qquad
 \bk-\bQ=\bk+\bG-\bm\kappa_{\eta l}.
 \label{eq:snenvelopelabel}
\end{equation}
Multiplying each layer envelope by $\ee^{\ii\bm\kappa_{\eta l}\cdot\br}$ gives the same plane-wave basis $S_0^{-1/2}\ee^{\ii(\bk+\bG)\cdot\br}\ket{l,s}$ for both layers.
The kinetic term retains the layer centers through $\bK-\bm\kappa_{\eta l}$.

For a potential matrix element from $(l',\bQ')$ to $(l,\bQ)$, the same change of labels fixes the Fourier harmonic,
\begin{equation}
 \bm g=\bG-\bG'=\bQ'-\bQ+\bm\kappa_{\eta l}-\bm\kappa_{\eta l'}.
 \label{eq:snfouriertransfer}
\end{equation}
Within a layer the shifts cancel.
For tunneling from the top to the bottom layer at $\eta=0$, the shift adds $\bb_1/2$ to $\bQ'-\bQ$, placing the transfer on $\mathcal L^*$.

The solver Hamiltonian is $H_{\bA,\eta}=T_\eta(\bK)+V_\eta(\br)$.
In dimensionless coordinates along the reference valley axes the kinetic term is
\begin{equation}
\begin{aligned}
 (X_l,Y_l)&=R^{-\eta}(\bK-\bm\kappa_{\eta l})/q_*,\\
 [T_\eta]_{ls,l's'}&=\delta_{ll'}\delta_{ss'}
 \big[A X_l^2+\tfrac{lB}{2}\{X_l,Y_l\}+D Y_l^2\big],
\end{aligned}
\label{eq:snkinetic}
\end{equation}
where $\{X,Y\}=XY+YX$.
The potentials in the three valleys are related by $V_\eta(\br)=V_0(R^{-\eta}\br)$.
With spin matrices $s_{x,y,z}$, spin identity $s_0$, and $\mathcal S=\{\bb_1,\bb_2,\bb_1-\bb_2\}$, the reference potential reads
\begin{equation}
\begin{aligned}
 V_0(\br)&=\Delta I_4+
 \begin{pmatrix}v_-(\br)s_0&U(\br)\\ U^\dagger(\br)&v_+(\br)s_0\end{pmatrix},\\
 v_l(\br)&=2\,\mathrm{Re}\sum_{\bm g\in\mathcal S}d_{l,\bm g}\,\ee^{\ii\bm g\cdot\br},\\
 U(\br)&=\sum_{\bm g\in\{\bm0\}\cup\mathcal S}\ee^{\ii\bm g\cdot\br}
 \sum_{\mu=0,x,y,z}u_{\mu,\bm g}\,s_\mu .
\end{aligned}
\label{eq:snpotential}
\end{equation}
Table~\ref{tab:snfourier} lists the kinetic coefficients, the energy offset $\Delta$, and the Fourier coefficients for both stackings in the common plane-wave basis.

Since $2\bm M_{\eta l}$ is a monolayer reciprocal vector, spinful time reversal acts within each $M$ valley.
On the common-basis spinor envelope $F_l$ its action is
\begin{equation}
 (\mathcal T F)_l(\br)=\ee^{2\ii\bm\kappa_{\eta l}\cdot\br}\ii s_y F_l^*(\br),
 \qquad \mathcal T^2=-1 .
 \label{eq:snvalleytime}
\end{equation}
At $\eta=0$ the layer-exchanging twofold rotation is $C_{2x}$ for AA and $C_{2y}$ for AB.
These symmetries pin the two-band Wannier centers to $y=0$ and $x=0$, respectively (Appendix~\ref{app:orbitalhoppings}).
At finite $B_z$ the corresponding symmetries are $C_{2x}\mathcal T$ and $C_{2y}\mathcal T$.

\begin{figure*}[!t]
\centering
\includegraphics[width=\textwidth]{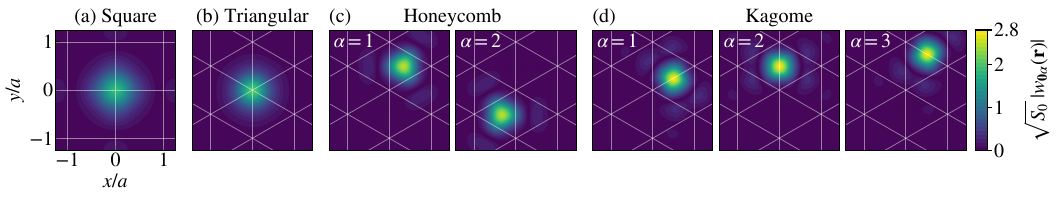}
\caption{Home-cell Wannier orbitals of the (a) square, (b) triangular, (c) honeycomb, and (d) kagome scalar potentials.
Color maps $\sqrt{S_0}\,|w_{\bm0\alpha}(\br)|$ on a shared linear scale.
Each orbital sits at a home-cell potential minimum, with one site at the origin in (a,b), two honeycomb sublattice sites in (c), and three kagome edge midpoints in (d).
White lines connect Bravais sites.}
\label{fig:scalarorbitals}
\end{figure*}

\begin{figure*}[!t]
\centering
\includegraphics[width=.90\textwidth]{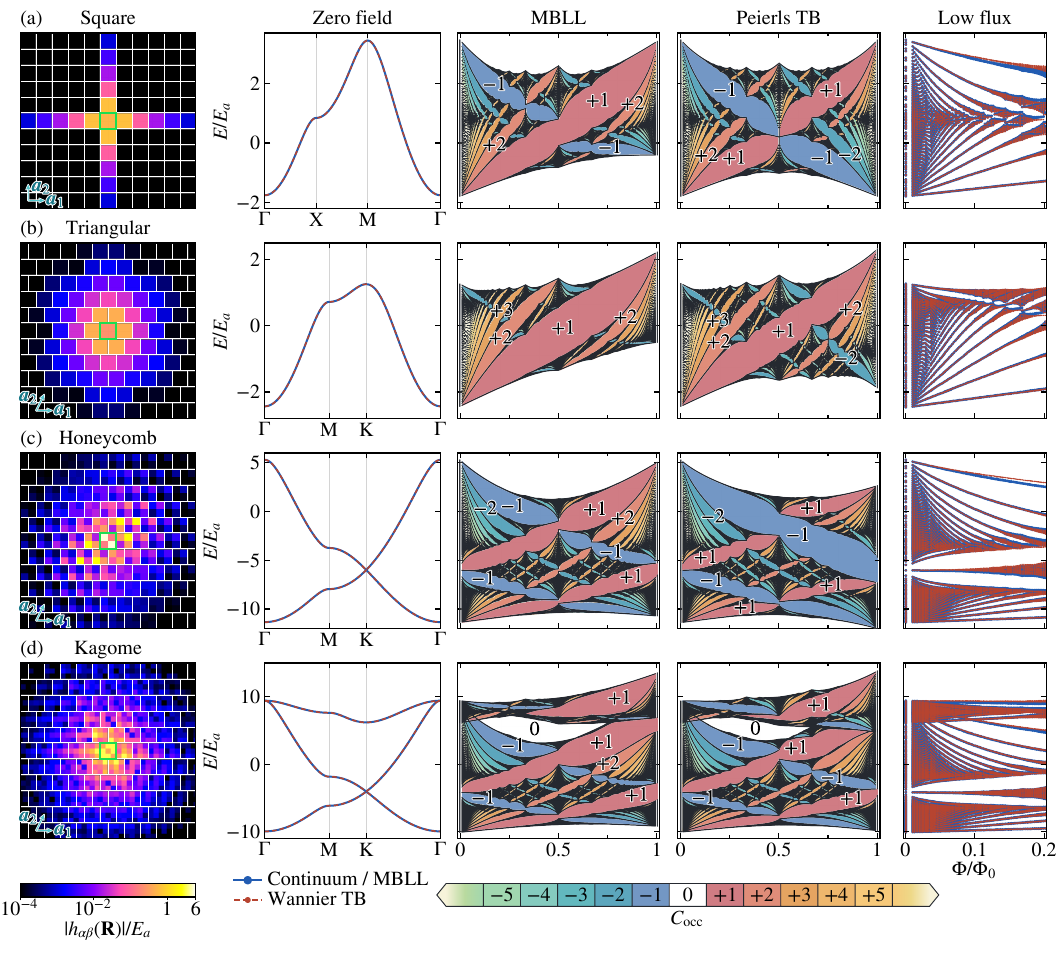}
\caption{Comparison of the MBLL and Peierls TB models for the (a) square, (b) triangular, (c) honeycomb, and (d) kagome potentials.
In the left column, each tile shows $|h_{\alpha\beta}(\bm R)|/E_a$ with row index $\alpha$ and column index $\beta$, where the green outline marks the home cell and the arrows indicate $\ba_1$ and $\ba_2$.
The second column compares the zero-field continuum bands (solid blue) with the TB bands (dashed red).
The next two columns show the MBLL and Peierls Hofstadter spectra for $0\le\phi\le1$.
The rightmost column compares both sets of energies for $0\le\phi\le1/5$.}
\label{fig:scalartb}
\end{figure*}

\begin{figure*}[!t]
\centering
\includegraphics[width=.95\textwidth]{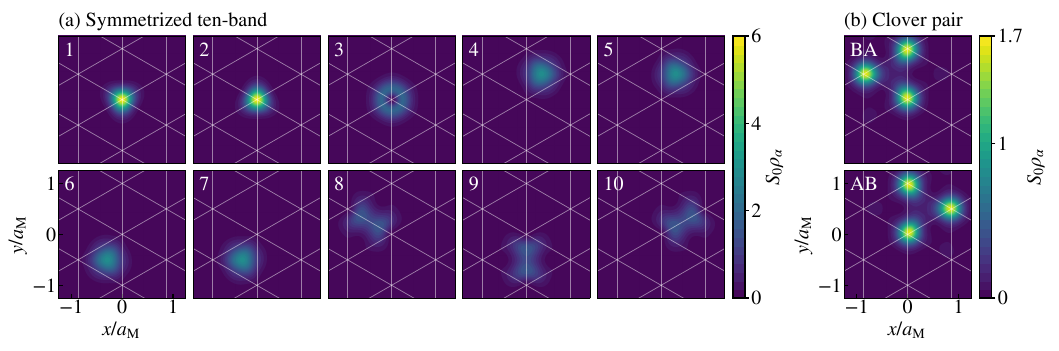}
\caption{Single-valley Wannier orbitals of $1.05^\circ$ TBG for (a) the symmetrized ten-band TB model and (b) the two-orbital clover model.
Color maps the total probability density $S_0\rho_\alpha(\br)=S_0\sum_\lambda|w_{\bm0\alpha,\lambda}(\br)|^2$ (summed over layer and sublattice), with separate scales for (a) and (b).
White lines connect nearest-neighbor moir\'e Bravais sites.}
\label{fig:moireorbitals}
\end{figure*}

Time reversal reverses the field, and $R$ cycles the valleys at fixed field.
With the magnetic cell and gauge transformed accordingly, the spectra obey
\begin{equation}
\begin{aligned}
 {\rm spec}\,H_{\eta,B_z}(\bk)&={\rm spec}\,H_{\eta,-B_z}(-\bk),\\
 {\rm spec}\,H_{\eta,B_z}(\bk)&={\rm spec}\,H_{\eta+1,B_z}(R\bk),
\end{aligned}
\label{eq:snsymmetry}
\end{equation}
with $\eta+1$ taken modulo three.
It therefore suffices to compute Fig.~\ref{fig:snse2} for $\eta=0$ and $0<p/q\le1$.
We use $q_{\max}=50$, $N^{\rm LL}=\lceil36q/p\rceil$ oscillators per layer and spin, and the stacking-dependent meshes in Table~\ref{tab:pwcut}.

For Fig.~\ref{fig:snse2aniso} we quantify the anisotropy of the pair-averaged dispersion $\overline E=(E_1+E_2)/2$ using the eigenvalues of $\langle\nabla_{\bk}\overline E\,(\nabla_{\bk}\overline E)^T\rangle_{\rm BZ}$.
The ratio of the RMS velocities along the principal axes is $\sqrt{\lambda_{\max}/\lambda_{\min}}$, giving $4.34$ for AA and $1.51$ for AB.
In the triangular model of Eq.~\eqref{eq:anisotri}, the site phase $c_{\bm R}\mapsto(-1)^{R_1}c_{\bm R}$ for $\bm R=R_1\ba_1+R_2\ba_2$ reverses $t_\perp$ and preserves $t_\parallel$ and the flux through each triangle.
This exchanges $\Gamma$ and $M$ at zero field and leaves the Hofstadter spectrum unchanged.

\raggedbottom

\section{Wannier tight-binding comparison}
\label{app:peierls}

For the benchmarks in Sec.~\ref{sec:matched}, we construct each Wannier model from the same zero-field continuum Hamiltonian used in the MBLL calculation.

\subsection{Zero-field orbitals and hopping amplitudes}
\label{app:orbitalhoppings}

For an isolated band group, we project the Bloch sums $\ket{g_{\alpha\bk}}$ of all trial orbitals jointly onto the zero-field Bloch states $\ket{\psi_{m\bk}}$.
If the overlap matrix $A$ has full rank throughout the primitive BZ, symmetric orthonormalization gives the Wannier frame and its Hamiltonian~\cite{Souza2001,Carr2019Wannier},
\begin{equation}
\begin{gathered}
 A_{m\alpha}(\bk)=\braket{\psi_{m\bk}|g_{\alpha\bk}},\quad
 U=A(A^\dagger A)^{-1/2},\\
 H^{\rm W}(\bk)=U^\dagger\operatorname{diag}(\varepsilon_{m\bk})U .
\end{gathered}
\label{eq:projectiontb}
\end{equation}
In the periodic Wannier gauge, the hopping amplitude from $\ket{\bm R,\beta}$ to $\ket{\bm0,\alpha}$ is
\begin{equation}
 h_{\alpha\beta}(\bm R)=\frac{1}{N_k}\sum_{\bk}
       \ee^{-\ii\bk\cdot\bm R}H^{\rm W}_{\alpha\beta}(\bk),
 \label{eq:wannierhopping}
\end{equation}
where $N_k$ is the number of points on the projection mesh.
We retain bonds of length $|\bm R+\bm\tau_\beta-\bm\tau_\alpha|\le R_c$, measured between Wannier centers.
For the scalar potentials, TBG, and AA-tMoTe$_2$, these centers coincide with the trial sites.

\begin{figure*}[!t]
\centering
\includegraphics[width=.90\textwidth]{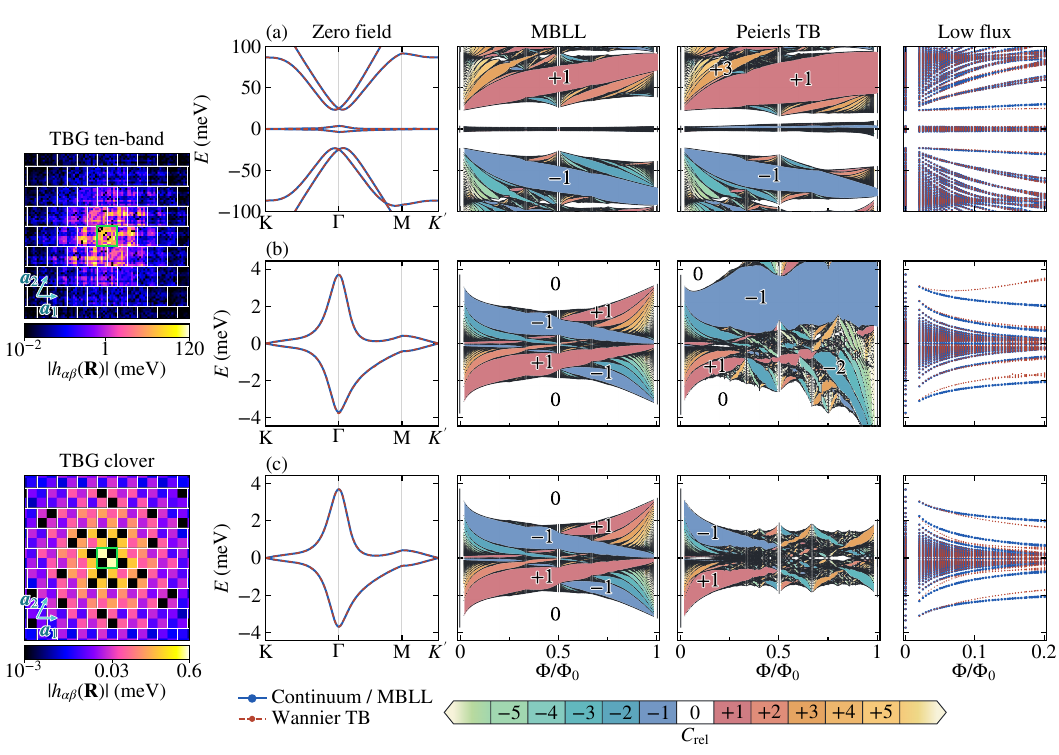}
\caption{MBLL and Peierls TB models for the $+K$ valley of $1.05^\circ$ TBG.
The symmetrized ten-band model ($R_c=14a_{\rm M}$) is shown over $|E|\le100$~meV in (a) and across the flat bands in (b).
Panel (c) displays the same flat-band window for the two-orbital clover model ($R_c=10a_{\rm M}$).
The hopping map on the left of (a,b) applies to both rows, while the remaining columns compare zero-field bands, MBLL and Peierls spectra.}
\label{fig:moiretb}
\end{figure*}

For the scalar potentials, we use the Gaussian ground state of each local harmonic well [Fig.~\ref{fig:scalarorbitals} and Appendix~\ref{app:models}].
This gives one orbital per cell for the square and triangular lattices, two for honeycomb, and three for kagome.
A $39\times39$ mesh and hopping radii $R_c/a=(6,5.25,6,6)$ reproduce their zero-field bands to within $0.012E_a$ [Fig.~\ref{fig:scalartb}].

For the $+K$ valley of $1.05^\circ$ TBG (Appendix~\ref{app:tbg}), the Wannier space can span the flat pair alone~\cite{Koshino2018Wannier} or include remote bands~\cite{Po2019Faithful,Carr2019Wannier,Calderon2020Interactions,Shi2025MoirePhonons}.
The ten-band model in Fig.~\ref{fig:moireorbitals}(a) has three orbitals at AA, two each at AB and BA, and one at each of the three domain-wall sites~\cite{Po2019Faithful}.
On a $33\times33$ mesh we retain the flat pair, disentangle four remote states on either side, and symmetrize under $C_{3z}$, $C_{2x}$, and $C_{2z}\mathcal T$.
For the clover pair in Fig.~\ref{fig:moireorbitals}(b), we start from the AB- and BA-centered frame and minimize the spread on a shifted $81\times81$ mesh~\cite{Koshino2018Wannier,Marzari1997}.
The projection cutoffs in Table~\ref{tab:pwcut} apply to $|\bk+\bG-\bm K_l|$ in each layer, with radii $4.5G_{\min}$ for the ten-band model and $5.5G_{\min}$ for clover.
With $R_c=14a_{\rm M}$ and $10a_{\rm M}$, respectively, both reproduce the zero-field flat-band dispersions to within $0.07$~meV along the plotted path [Fig.~\ref{fig:moiretb}].

\begin{figure}[t]
\centering
\includegraphics[width=\columnwidth]{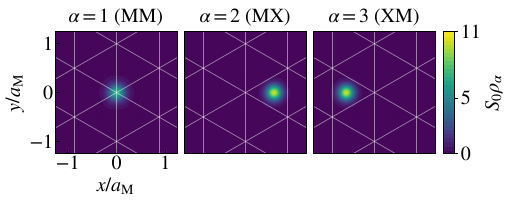}
\caption{Total Wannier densities $S_0\rho_\alpha(\br)$ (summed over layers) for the three highest $+K$ valence bands of $3.15^\circ$ AA-tMoTe$_2$.
Bottom/top layer weights are $50\%/50\%$ for MM ($\alpha=1$), $3.7\%/96.3\%$ for MX ($\alpha=2$), and $96.3\%/3.7\%$ for XM ($\alpha=3$).
White lines connect moir\'e Bravais sites.}
\label{fig:moteorbitals}
\end{figure}

\begin{figure*}[!t]
\centering
\includegraphics[width=\textwidth]{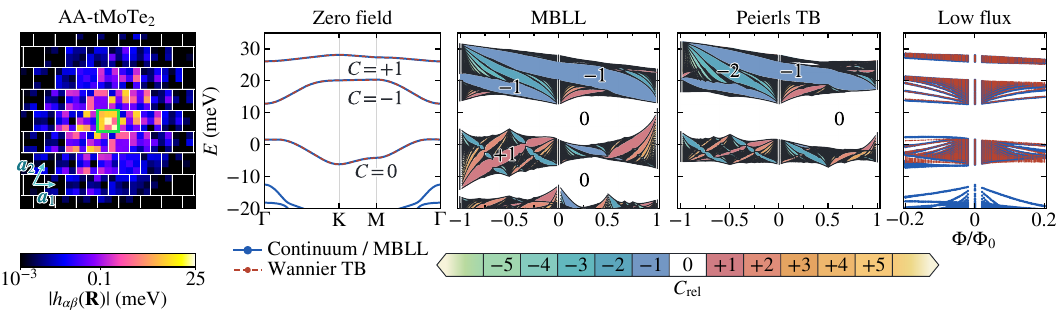}
\caption{MBLL and three-band Peierls TB models for the $+K$ valence bands of $3.15^\circ$ AA-tMoTe$_2$, with hopping cutoff $R_c=4.5a_{\rm M}$.
The first two panels show the hopping amplitudes and the zero-field dispersions of the highest five continuum bands and three TB bands, with labels indicating the Chern numbers of the retained bands.
The MBLL and Peierls Hofstadter spectra cover $-1\le\phi\le1$, and the rightmost panel compares them for $|\phi|\le1/5$.}
\label{fig:motetb}
\end{figure*}

For the three highest $+K$ valence bands of $3.15^\circ$ AA-tMoTe$_2$, we use a layer-odd trial orbital at MM, a top-layer orbital at MX, and a bottom-layer orbital at XM~\cite{Qiu2023Wannier} [Fig.~\ref{fig:moteorbitals}].
These trial orbitals have a Gaussian width of $0.17a_{\rm M}$.
On a $39\times39$ mesh with $R_c=4.5a_{\rm M}$, the projection reproduces the band Chern numbers and matches the zero-field energies along the plotted path to within $0.02$~meV [Fig.~\ref{fig:motetb}].

\begin{figure}[t]
\centering
\includegraphics[width=\columnwidth]{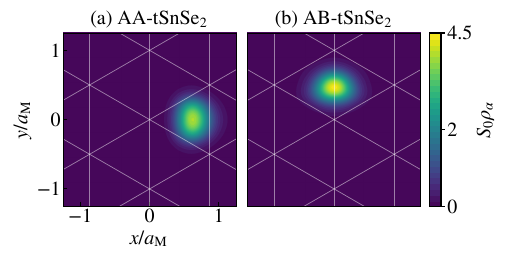}
\caption{Total Wannier density $S_0\rho_\alpha(\br)$ (summed over layers and spins) for the lowest conduction pair in valley $\eta=0$ of $3.89^\circ$ (a) AA-tSnSe$_2$ and (b) AB-tSnSe$_2$.
Intra-valley time reversal enforces $\rho_1=\rho_2$, with equal layer weights ($50\%/50\%$) and opposite dominant spins ($>99.9\%$ polarized).
White lines connect nearest-neighbor moir\'e Bravais sites.}
\label{fig:snorbitals}
\end{figure}

For each stacking of $3.89^\circ$ twisted 1T-SnSe$_2$, we project a Kramers pair onto the two lowest conduction bands at $\eta=0$ on a $39\times39$ mesh [Fig.~\ref{fig:snorbitals}].
The trial site $\br_{\rm t}$ has fractional coordinates $(0.70,0.35)$ for AA and $(0,0.48)$ for AB.
Writing $\bm d=\br-\br_{\rm t}$, we take
\begin{equation}
\begin{aligned}
 [g_1(\br)]_{ls}
 &=\ee^{\ii\bm\kappa_{0l}\cdot\bm d}
   \exp\!\Big[-\frac{d_x^2}{2\sigma_x^2}-\frac{d_y^2}{2\sigma_y^2}\Big]\chi_{1,ls},\\
 g_2&=\mathcal T g_1 ,
\end{aligned}
\label{eq:sntrial}
\end{equation}
with $(\sigma_x,\sigma_y)=(0.20,0.24)a_{\rm M}$ and time reversal as in Eq.~\eqref{eq:snvalleytime}.
The normalized projection of $\ket{-,\uparrow}$ onto the lowest doublet of $V_0(\br_{\rm t})$ gives $\chi_1$.
The Wannier centers obtained from Bloch overlaps are approximately $(0.725,0.3625)$ for AA and $(0,0.4585)$ for AB.
We use these centers as the bond endpoints and retain hoppings up to $R_c=5a_{\rm M}$ in both stackings.

\begin{figure*}[!t]
\centering
\includegraphics[width=\textwidth]{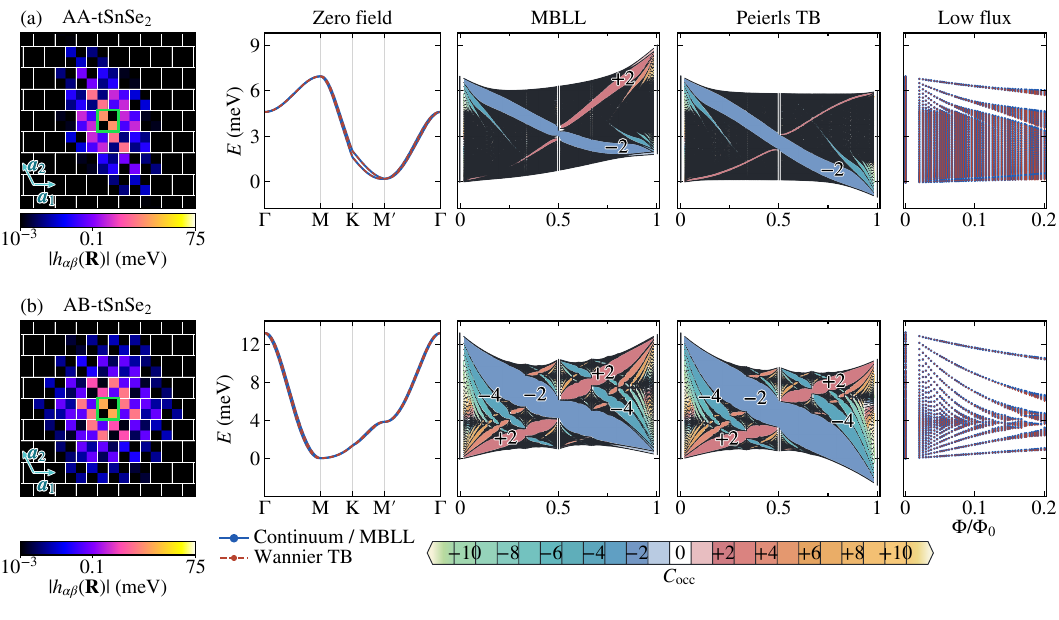}
\caption{MBLL and two-orbital Peierls TB models for valley $\eta=0$ of $3.89^\circ$ (a) AA-tSnSe$_2$ and (b) AB-tSnSe$_2$, with hopping cutoff $R_c=5a_{\rm M}$.
The first two columns show the hopping amplitudes and the zero-field continuum (solid blue) and TB (dashed red) bands along $\Gamma$--$M$--$K$--$M'$--$\Gamma$ (with $M=\bb_1/2$ and $M'=\bb_2/2$, as in Fig.~\ref{fig:snse2aniso}).
The next two columns show the MBLL and Peierls Hofstadter spectra, and the rightmost column compares them for $0\le\phi\le1/5$.}
\label{fig:snse2tb}
\end{figure*}

\subsection{Peierls coupling and pointwise comparison}
\label{app:pointwisepeierls}

Let $i$ and $j$ denote the bra and ket sites of a hopping matrix element $h_{ij}=\bra{i}H_0\ket{j}$, with Wannier centers at $\br_s=\xi_{1s}\ba_1+\xi_{2s}\ba_2$ for $s=i,j$.
In the oblique Landau gauge of Eq.~\eqref{eq:gauge}, the straight bond gives~\cite{Shi2026}
\begin{equation}
\begin{aligned}
 h^{\rm P}_{ij}&=h_{ij}\ee^{\ii\theta_{ij}},\\
 \theta_{ij}&=\frac{e}{\hbar}\int_{\br_i}^{\br_j}\bA\cdot\dd\br
 =\pi\phi(\xi_{1i}+\xi_{1j})(\xi_{2j}-\xi_{2i}).
\end{aligned}
\label{eq:tbphase}
\end{equation}
We assemble the Peierls matrix in the atomic-orbital convention using Eq.~(50) of Ref.~\cite{Shi2026}, derived in Appendix~E of that work.
For $N_{\rm W}$ Wannier orbitals and flux $\phi=p/q$, the Peierls matrix has $qN_{\rm W}$ levels at each magnetic momentum.
Both solvers use the meshes in Table~\ref{tab:pwcut}, with $\bk=(u\bb_1+v\bb_2)/q$ corresponding to magnetic coordinates $(k_1,k_2)=(u,v/q)$.

At each $(\phi,\bk)$ we pair the levels by energy rank within the target group and use the same filling reference for the gap labels.
Counting from the band bottom gives $q,q,2q,3q$ levels for the four scalar lattices and $2q$ for either SnSe$_2$ stacking.
For TBG we compare the central $2q$ levels around charge neutrality in each model, and for MoTe$_2$ we take the highest $3q$ levels.
Figure~\ref{fig:peierlsrms} gives the normalized RMS error at each positive flux,
\begin{equation}
\begin{aligned}
 \delta E_j(\bk,\phi)&=E_j^{\rm P}(\bk,\phi)-E_j^{\rm MBLL}(\bk,\phi),\\
 \epsilon_{\rm rms}(\phi)
 &=\frac{1}{W_0}\Big[\frac{1}{N_{\rm pair}(\phi)}
   \sum_{\bk,j}\big|\delta E_j(\bk,\phi)\big|^2\Big]^{1/2}.
\end{aligned}
\label{eq:peierlsrms}
\end{equation}
Here $N_{\rm pair}(\phi)$ counts the matched levels over all sampled momenta, and $W_0$ is the zero-field continuum bandwidth of the target group in Table~\ref{tab:peierls}.
For an RMS error over a flux interval, we pool the squared differences across the interval with equal weight per matched level and take the square root of their mean.

The axial hoppings of the square lattice explain the Peierls band touching at $\phi=1/2$ in Fig.~\ref{fig:scalartb}(a).
Where $\cos(k_xa)=\cos(k_ya)=0$, opposite odd-length hops cancel and even-length hops shift the two sites of the magnetic cell equally.
The corresponding continuum gap from field-induced couplings~\cite{Gabrovski2026} is $0.882E_a$.
On the triangular lattice both models retain the half-flux gap [Fig.~\ref{fig:scalartb}(b)].

For TBG, the flat-band RMS errors over $0<\phi\le1/5$ are $0.262$~meV for the ten-band model and $0.124$~meV for clover [Fig.~\ref{fig:moiretb}(b,c)].
Extending the clover hopping range to $24a_{\rm M}$ changes the levels by less than $1\,\mu{\rm eV}$ (RMS over $0<\phi\le1$).

At half flux the upper gap between the flat and remote bands is $24.5$~meV in MBLL and $9.4$~meV in the ten-band Peierls model [Fig.~\ref{fig:moiretb}(a)].
Off-diagonal position matrix elements $\bm r_{\rm off}$ contribute $(\ii/\hbar)[H^{\rm W},\bm r_{\rm off}]$ to the velocity, a term the straight-bond phase omits (Ref.~\cite{Shi2026}, Appendix~A).

For AA-tMoTe$_2$, the three-band RMS error over $0<|\phi|\le1/5$ is $0.40$~meV on the positive-field branch and $0.44$~meV on the negative-field branch [Fig.~\ref{fig:motetb}].
On both branches the RMS error in the lowest $q$ levels exceeds that in the upper $2q$ by more than a factor of two.

The nearest-neighbor hoppings underlying the triangular-lattice comparison in Fig.~\ref{fig:snse2aniso} follow from $\tfrac12\operatorname{Tr}h(\bm R)$.
In AA the hopping is $+1.38$~meV along $\ba_2$ and $-0.26$~meV along each oblique bond [Fig.~\ref{fig:snse2tb}(a)].
In AB it is $+0.61$~meV along $\ba_2$ and $+1.57$~meV along $\ba_1$ and $\ba_1+\ba_2$ [Fig.~\ref{fig:snse2tb}(b)].

To compare the shape of the SnSe$_2$ conduction spectrum independently of a common energy shift, we subtract the mean of $\delta E_j$ over all matched levels at each flux [Fig.~\ref{fig:snse2tb}].
Over $0<\phi\le1/5$, this reduces the RMS error from $0.051$ to $0.019$~meV for AA and from $0.057$ to $0.030$~meV for AB.

\section{Zeeman coupling and gaps in the total Landau fan}
\label{app:zeeman}

\subsection{Magnetic moment of the parent basis}

Near a valley, the microscopic wavefunction has the envelope form $\Psi(\br)\simeq\sum_\alpha F_\alpha(\br)\ee^{\ii\bm K_\alpha\cdot\br}u_\alpha(\br)$, where $u_\alpha$ is a cell-periodic parent state at valley momentum $\bm K_\alpha$.
We expand the envelopes $F_\alpha$ in Landau orbitals.
Minimal coupling in Eq.~\eqref{eq:full} then captures the orbital motion and hybridization of the envelopes.
The parent states also carry spin and orbital magnetic moments.
For electron charge $-e$, projecting their dipole energy onto the retained parent subspace $P$ and evaluating the moments at the valley center yields the uniform operator
\begin{equation}
\begin{aligned}
 &H_Z=B_z W,\qquad W=\mu_B(g_s s^z+\ell^z),\\
 &[H_Z]_{n'r'\alpha,nr\beta}=\delta_{n'n}\delta_{r'r}B_z W_{\alpha\beta},
\end{aligned}
 \label{eq:parentzeeman}
\end{equation}
where $\mu_B=e\hbar/(2m_e)$, $s^z=P S_z P/\hbar$, and $\ell^z=-m^z_{\rm orb,parent}/\mu_B$.
Adding $B_z W$ to the zero Fourier harmonic $V_{\bm0}$ gives the MBLL matrix element in the second line at every magnetic momentum.
For a spin-degenerate continuum model that suppresses physical spin, each flavor doubles into two spin components with $s^z=\pm1/2$.

The distinction between the parent moment and the envelope response follows from eliminating remote parent bands in second-order $\bk\cdot\bm p$ theory~\cite{SongZeeman}.
In the parent eigenbasis, let $d_{\alpha j}=(\varepsilon_\alpha-\varepsilon_j)^{-1}$ and let $v^i_{\alpha j}$ denote a microscopic velocity matrix element.
The antisymmetric part of the projected kinetic operator defines
\begin{equation}
\begin{aligned}
 \ell^z_{\alpha\beta}
 &=\frac{m_e}{2\ii}\sum_{j\in Q}(d_{\alpha j}+d_{\beta j})\,
       A^z_{\alpha j\beta},\quad Q=1-P,\\
 A^z_{\alpha j\beta}
 &=v^x_{\alpha j}v^y_{j\beta}-v^y_{\alpha j}v^x_{j\beta}.
\end{aligned}
\label{eq:parentorbital}
\end{equation}
Here $A^z_{\alpha j\beta}$ multiplies $[\widehat K_x,\widehat K_y]=-\ii eB_z/\hbar$, which vanishes at zero field.
The zero-field effective mass samples only symmetric velocity products and thus leaves the parent orbital moment undetermined.

In an isolated MoTe$_2$ or WSe$_2$ monolayer, the parabolic valence dispersion gives the same LL ladder $E_v-(n+1/2)\hbar e|B_z|/m_h$ in both valleys, where $E_v$ is the band maximum and $m_h>0$ is the hole mass.
The parent orbital moment alone splits these ladders by $E_{n,+K}-E_{n,-K}=2\mu_B B_z\ell^z_v(+K)$~\cite{Wozniak2020Zeeman}.
We adopt this monolayer moment for each layer in our single-valence-band models.
When the conduction band is retained explicitly, minimal coupling accounts for its contribution to the valence-band moment~\cite{Ingham2026Microscopic}.
Only the remaining remote bands then enter Eq.~\eqref{eq:parentorbital}.

\subsection{Spin-resolved spectra and common gaps}

\begin{figure*}[t]
\centering
\includegraphics[width=.92\textwidth]{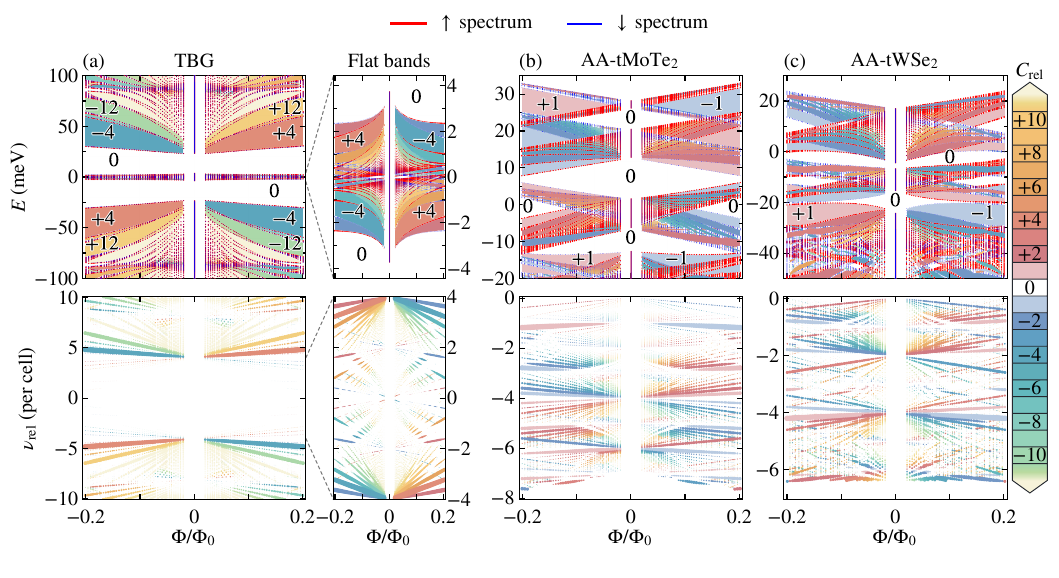}
\caption{Spin-resolved Hofstadter spectra (top) and common-gap Wannier diagrams (bottom) for (a) $1.05^\circ$ TBG, (b) $3.15^\circ$ AA-tMoTe$_2$, and (c) $3.15^\circ$ AA-tWSe$_2$ at the parameters of Fig.~\ref{fig:moire}.
Red and blue lines mark spin up and down for $|\phi|\le1/5$ ($q_{\max}=50$), with $\phi=1$ at $26.5$, $116.5$, and $131.1$~T, respectively.
The narrow panels in (a) show the flat-band window ($|E|\le4.44$~meV, $|\nu_{\rm rel}|<4$).
Gap colors give the total $C_{\rm rel}$ on the scale at right.
Each dot marks the total filling of a common gap with nonzero $C_{\rm rel}$.
Within each panel, dot area is proportional to gap width.}
\label{fig:moirezeeman}
\end{figure*}

\begin{figure*}[!t]
\centering
\includegraphics[width=.92\textwidth]{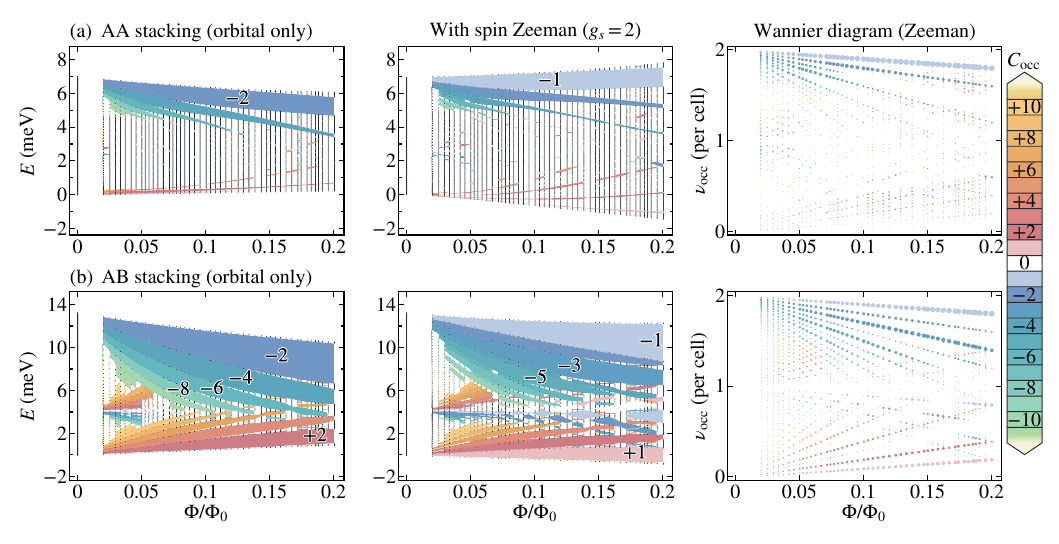}
\caption{Lowest conduction pair in valley $\eta=0$ of $3.89^\circ$ twisted SnSe$_2$ for (a) AA and (b) AB stacking.
Columns show the orbital spectrum, the spectrum with spin Zeeman coupling ($g_s=2$, $\ell^z=0$), and its Wannier diagram, all including both spins.
The scan covers $0\le\phi\le1/5$ ($0\le B_z\le30.3$~T) with $q_{\max}=50$.
At nonzero flux we use $N^{\rm LL}=\lceil36/|\phi|\rceil$ oscillators per layer and spin, with reference meshes $12\times96$ (AA) and $24\times24$ (AB).
Colors give the single-valley $C_{\rm occ}$ on the scale at right.
In each Wannier panel, marker area is proportional to the width of the corresponding nonzero-Chern gap.}
\label{fig:snse2zeeman}
\end{figure*}

In TBG and the two $K$-valley dichalcogenides, spin is conserved and the moment in each independent channel $a$ is a scalar, $W_a=\mu_B w_a I_a$.
All magnetic subbands $j$ in that channel shift by the same energy,
\begin{equation}
\begin{aligned}
 E^Z_{ja}(\bk,B_z)&=E^{\rm orb}_{ja}(\bk,B_z)+\Delta_a,\\
 \Delta_a&=\mu_B w_a B_z .
\end{aligned}
 \label{eq:zeemanshift}
\end{equation}
In ideal TBG, $C_{2z}\mathcal T$ forbids a valley-wide scalar orbital moment and $C_{2z}$ keeps the two valleys degenerate at fixed field.
With $g_s=2$, the spin shifts have $w_{\uparrow,\downarrow}=\pm1$.
In AA-tMoTe$_2$ and AA-tWSe$_2$, spin is locked to the valley.
We obtain the orbital spectrum of $(-K,\downarrow)$ from that of $(+K,\uparrow)$ at reversed momentum and field [Eq.~\eqref{eq:tmdvalleyreversal}], then apply each channel's shift at the field of interest.
The upper-valence orbital moments $\ell_v^z(+K)=3.56$ and $4.81$ from Table~I of Ref.~\cite{Wozniak2020Zeeman} give $w_\uparrow=4.56$ and $5.81$ for MoTe$_2$ and WSe$_2$, respectively, with $w_\downarrow=-w_\uparrow$.
For comparison, the measured monolayer WSe$_2$ splitting is $2g_v\mu_B B_z$ with $g_v=6.1\pm0.1$~\cite{Robert2021Zeeman}.
All three calculations use a $24\times24$ reference mesh and the LL cutoffs of Fig.~\ref{fig:moire}.

At fixed flux, choose a candidate gap in each orbital spectrum.
Its lower and upper edges, $L_a^{\rm orb}$ and $U_a^{\rm orb}$, are the highest occupied and lowest empty energies over the entire magnetic momentum mesh [Eq.~\eqref{eq:meshspectralgap}].
A completely filled valence channel contributes only a lower edge.
After the Zeeman shifts, the largest lower edge is $L=\max_a(L_a^{\rm orb}+\Delta_a)$ and the smallest upper edge is $U=\min_a(U_a^{\rm orb}+\Delta_a)$.
The shifted gaps overlap if $L<U$, leaving a common gap of width $U-L$ [Eq.~\eqref{eq:commongap}].
A single chemical potential in this interval fixes the occupied subbands in every channel, even when their numbers differ.
The total relative filling and Chern number then follow from Eq.~\eqref{eq:sectorsums},
\begin{equation}
 \nu_{\rm rel}=d_v(\nu_\uparrow+\nu_\downarrow),\qquad
 C_{\rm rel}=d_v(C_\uparrow+C_\downarrow).
 \label{eq:zeemancommon}
\end{equation}
Here $\nu_\sigma$ and $C_\sigma=\partial_\phi\nu_\sigma$ are the filling and St\v{r}eda slope of one valley in spin channel $\sigma$.
In TBG, $d_v=2$ and filling is measured from charge neutrality.
The spin-locked dichalcogenides have $d_v=1$ and filling is measured from the filled valence bands.
Time reversal leaves the total filling and common-gap width unchanged at opposite fields and reverses $C_{\rm rel}$.

In the TBG flat bands, spin splitting opens a common gap of about $0.6$~meV at $\phi=1/5$ with $\nu_{\rm rel}=3.6$ and $C_{\rm rel}=-2$ [Fig.~\ref{fig:moirezeeman}(a)].
In AA-tMoTe$_2$, the shifted valley gaps cease to overlap near $14$~T ($|\phi|\simeq0.12$), closing the $C_{\rm rel}=0$ gap that starts at two holes per cell at zero field [Fig.~\ref{fig:moirezeeman}(b)].
In AA-tWSe$_2$, orbital quantization widens the individual valley gaps and shifts their centers in a direction that partly offsets the parent Zeeman splitting.
The common gap at the same filling reaches about $5$~meV near $|\phi|=0.10$ and remains open at $|\phi|=1/5$ [Fig.~\ref{fig:moirezeeman}(c)].

\subsection{Coupled spin Zeeman spectra in twisted \texorpdfstring{1T-SnSe$_2$}{1T-SnSe2}}

The $M$-valley models for twisted SnSe$_2$~\cite{Calugaru2025} retain both spins in each layer.
Time reversal makes the parent orbital moment traceless within each monolayer Kramers doublet, and spin--orbit coupling allows a spin-dependent correction.
For Fig.~\ref{fig:snse2zeeman} we take the bare spin moment ($g_s=2$, $\ell^z=0$).
In the basis of Appendix~\ref{app:snse2}, ordered as \mbox{$(-\uparrow,-\downarrow,+\uparrow,+\downarrow)$}, the Hamiltonian in valley $\eta$ reads
\begin{equation}
 H^Z_\eta(B_z)=H^{\rm orb}_\eta(B_z)
             +\mu_B B_z(I_{\rm layer}\otimes s_z),
 \label{eq:snzeeman}
\end{equation}
where $s_z$ is a spin Pauli matrix and the Zeeman term acts as the identity on the LL and guiding-center indices.
Because the transverse tunneling amplitudes $u_{x,\bm g}$ and $u_{y,\bm g}$ in Eq.~\eqref{eq:snpotential} mix the two spin projections (Table~\ref{tab:snfourier}), the orbital Hamiltonian does not commute with $I_{\rm layer}\otimes s_z$.
We therefore include the Zeeman term in the MBLL matrix before diagonalizing at each magnetic momentum and flux.

At $\phi=p/q$, the lowest $2q$ subbands in valley $\eta=0$ span the conduction pair and already include both spins.
Counting occupied subbands from the bottom of this pair gives the single-valley filling $\nu_{\rm occ}$, whose slope along a gap is $C_{\rm occ}$.
Threefold rotation relates the three $M$ valleys at fixed field, so $\nu_{\rm tot}=3\nu_{\rm occ}$ and $C_{\rm tot}=3C_{\rm occ}$.
Time reversal relates the two field directions within each valley, as in Eq.~\eqref{eq:snsymmetry}.

The bare spin splitting reaches $3.5$~meV at $\phi=1/5$, comparable to the orbital level spacing.
Odd-Chern gaps become prominent near the top of the pair in AA stacking ($C_{\rm occ}=-1$) and at both edges in AB stacking ($C_{\rm occ}=-1$ at the top and $+1$ at the bottom) [Fig.~\ref{fig:snse2zeeman}(a,b)].
To gauge the effect of spin mixing, we average successive pairs of orbital levels at each momentum, shift each pair mean by $\pm\mu_B B_z$, and sort the resulting energies.
At $\phi=1/10$ and $1/5$, the largest difference between this rigid-shift estimate and the coupled eigenvalues is about $0.1$~meV across the two stackings.
\flushbottom

%% file: references.bib
@article{Harper1955,
  author = {Harper, P. G.},
  title = {Single Band Motion of Conduction Electrons in a Uniform Magnetic Field},
  journal = {Proc. Phys. Soc. A},
  volume = {68},
  pages = {874--878},
  year = {1955},
  doi = {10.1088/0370-1298/68/10/304}
}

@article{Langbein1969,
  author = {Langbein, Dieter},
  title = {The Tight-Binding and the Nearly-Free-Electron Approach to Lattice Electrons in External Magnetic Fields},
  journal = {Phys. Rev.},
  volume = {180},
  pages = {633--648},
  year = {1969},
  doi = {10.1103/PhysRev.180.633}
}

@article{Hofstadter1976,
  author = {Hofstadter, D. R.},
  title = {Energy levels and wave functions of {Bloch} electrons in rational and irrational magnetic fields},
  journal = {Phys. Rev. B},
  volume = {14},
  pages = {2239--2249},
  year = {1976},
  doi = {10.1103/PhysRevB.14.2239}
}

@article{Brown1964,
  author = {Brown, E.},
  title = {Bloch Electrons in a Uniform Magnetic Field},
  journal = {Phys. Rev.},
  volume = {133},
  pages = {A1038--A1044},
  year = {1964},
  doi = {10.1103/PhysRev.133.A1038}
}

@article{Zak1964,
  author = {Zak, J.},
  title = {Magnetic Translation Group},
  journal = {Phys. Rev.},
  volume = {134},
  pages = {A1602--A1606},
  year = {1964},
  doi = {10.1103/PhysRev.134.A1602}
}

@article{Zak1964Irreps,
  author = {Zak, J.},
  title = {Magnetic Translation Group. {II}. Irreducible Representations},
  journal = {Phys. Rev.},
  volume = {134},
  pages = {A1607--A1611},
  year = {1964},
  doi = {10.1103/PhysRev.134.A1607}
}

@article{Kohmoto1985,
  author = {Kohmoto, Mahito},
  title = {Topological invariant and the quantization of the {Hall} conductance},
  journal = {Ann. Phys.},
  volume = {160},
  pages = {343--354},
  year = {1985},
  doi = {10.1016/0003-4916(85)90148-4}
}

@article{Dean2013Hofstadter,
  author = {Dean, C. R. and Wang, L. and Maher, P. and Forsythe, C. and Ghahari, F. and Gao, Y. and Katoch, J. and Ishigami, M. and Moon, P. and Koshino, M. and Taniguchi, T. and Watanabe, K. and Shepard, K. L. and Hone, J. and Kim, P.},
  title = {{Hofstadter}'s butterfly and the fractal quantum {Hall} effect in moir{\'e} superlattices},
  journal = {Nature},
  volume = {497},
  pages = {598--602},
  year = {2013},
  doi = {10.1038/nature12186}
}

@article{Wannier1978,
  author = {Wannier, G. H.},
  title = {A result not dependent on rationality for {Bloch} electrons in a magnetic field},
  journal = {Phys. Status Solidi B},
  volume = {88},
  pages = {757--765},
  year = {1978},
  doi = {10.1002/pssb.2220880243}
}

@article{Streda1982,
  author = {St\v{r}eda, P.},
  title = {Theory of quantised {Hall} conductivity in two dimensions},
  journal = {J. Phys. C: Solid State Phys.},
  volume = {15},
  pages = {L717--L721},
  year = {1982},
  doi = {10.1088/0022-3719/15/22/005}
}

@article{TKNN1982,
  author = {Thouless, D. J. and Kohmoto, M. and Nightingale, M. P. and den Nijs, M.},
  title = {Quantized {Hall} conductance in a two-dimensional periodic potential},
  journal = {Phys. Rev. Lett.},
  volume = {49},
  pages = {405--408},
  year = {1982},
  doi = {10.1103/PhysRevLett.49.405}
}

@article{Dana1985,
  author = {Dana, I. and Avron, Y. and Zak, J.},
  title = {Quantised {Hall} conductance in a perfect crystal},
  journal = {J. Phys. C: Solid State Phys.},
  volume = {18},
  pages = {L679--L683},
  year = {1985},
  doi = {10.1088/0022-3719/18/22/004}
}

@article{Avron2014,
  author = {Avron, J. E. and Kenneth, O. and Yehoshua, G.},
  title = {A study of the ambiguity in the solutions to the {Diophantine} equation for {Chern} numbers},
  journal = {J. Phys. A: Math. Theor.},
  volume = {47},
  pages = {185202},
  year = {2014},
  doi = {10.1088/1751-8113/47/18/185202}
}

@article{Agazzi2014,
  author = {Agazzi, A. and Eckmann, J.-P. and Graf, G. M.},
  title = {The colored {Hofstadter} butterfly for the honeycomb lattice},
  journal = {J. Stat. Phys.},
  volume = {156},
  pages = {417--426},
  year = {2014},
  doi = {10.1007/s10955-014-0992-0}
}

@article{Fukui2005,
  author = {Fukui, Takahiro and Hatsugai, Yasuhiro and Suzuki, Hiroshi},
  title = {{Chern} numbers in discretized {Brillouin} zone: Efficient method of computing (spin) {Hall} conductances},
  journal = {J. Phys. Soc. Jpn.},
  volume = {74},
  pages = {1674--1677},
  year = {2005},
  doi = {10.1143/JPSJ.74.1674}
}

@article{WangVafek2022,
  author = {Wang, Xiaoyu and Vafek, Oskar},
  title = {{Narrow bands in magnetic field and strong-coupling Hofstadter spectra}},
  journal = {Phys. Rev. B},
  volume = {106},
  pages = {L121111},
  year = {2022},
  doi = {10.1103/PhysRevB.106.L121111}
}

@article{WangVafek2023,
  author = {Wang, Xiaoyu and Vafek, Oskar},
  title = {{Revisiting Bloch electrons in a magnetic field: Hofstadter physics via hybrid Wannier states}},
  journal = {Phys. Rev. B},
  volume = {108},
  pages = {245109},
  year = {2023},
  doi = {10.1103/PhysRevB.108.245109}
}

@article{Taherinejad2014WannierCenters,
  author = {Taherinejad, Maryam and Garrity, Kevin F. and Vanderbilt, David},
  title = {Wannier center sheets in topological insulators},
  journal = {Phys. Rev. B}, volume = {89}, pages = {115102}, year = {2014},
  doi = {10.1103/PhysRevB.89.115102}
}

@article{BistritzerMacDonald2011,
  author = {Bistritzer, Rafi and MacDonald, Allan H.},
  title = {{Moir{\'e} bands in twisted double-layer graphene}},
  journal = {Proc. Natl. Acad. Sci. U.S.A.},
  volume = {108},
  pages = {12233--12237},
  year = {2011},
  doi = {10.1073/pnas.1108174108}
}

@article{Jia2024MoTe2,
  author = {Jia, Yujin and Yu, Jiabin and Liu, Jiaxuan and Herzog-Arbeitman, Jonah and Qi, Ziyue and Pi, Hanqi and Regnault, Nicolas and Weng, Hongming and Bernevig, B. Andrei and Wu, Quansheng},
  title = {Moir\'e fractional {Chern} insulators. {I}. First-principles calculations and continuum models of twisted bilayer {MoTe$_2$}},
  journal = {Phys. Rev. B},
  volume = {109},
  pages = {205121},
  year = {2024},
  doi = {10.1103/PhysRevB.109.205121}
}

@misc{Ingham2026Microscopic,
  author = {Ingham, Julian and Mahalingam, Harshitra and Queiroz, Raquel},
  title = {A microscopic continuum model for moir{\'e} transition metal dichalcogenides},
  year = {2026},
  eprint = {2611.34937},
  archivePrefix = {arXiv},
  primaryClass = {cond-mat.str-el}
}

@article{Xu2025MoTe2Transport,
  author = {Xu, Fan and Chang, Xumin and Xiao, Jiayong and Zhang, Yixin and Liu, Feng and Sun, Zheng and Mao, Ning and Peshcherenko, Nikolai and Li, Jiayi and Watanabe, Kenji and Taniguchi, Takashi and Tong, Bingbing and Lu, Li and Jia, Jinfeng and Qian, Dong and Shi, Zhiwen and Zhang, Yang and Liu, Xiaoxue and Jiang, Shengwei and Li, Tingxin},
  title = {Interplay between topology and correlations in the second moir\'e band of twisted bilayer {MoTe$_2$}},
  journal = {Nat. Phys.},
  volume = {21},
  pages = {542--548},
  year = {2025},
  doi = {10.1038/s41567-025-02803-1}
}

@article{Wang2025MoTe2Optics,
  author = {Wang, Yiping and Choe, Jeongheon and Anderson, Eric and Li, Weijie and Ingham, Julian and Arsenault, Eric A. and Li, Yiliu and Hu, Xiaodong and Taniguchi, Takashi and Watanabe, Kenji and Roy, Xavier and Basov, Dmitri and Xiao, Di and Queiroz, Raquel and Hone, James C. and Xu, Xiaodong and Zhu, X.-Y.},
  title = {Hidden states and dynamics of fractional fillings in twisted {MoTe$_2$} bilayers},
  journal = {Nature},
  volume = {641},
  pages = {1149--1155},
  year = {2025},
  doi = {10.1038/s41586-025-08954-8}
}

@article{Xia2025WSe2,
  author = {Xia, Yiyu and Han, Zhongdong and Watanabe, Kenji and Taniguchi, Takashi and Shan, Jie and Mak, Kin Fai},
  title = {Superconductivity in twisted bilayer {WSe$_2$}},
  journal = {Nature},
  volume = {637},
  pages = {833--838},
  year = {2025},
  doi = {10.1038/s41586-024-08116-2}
}

@article{Hu2025Cascade,
  author  = {Hu, Qianying and Liang, Shu and Li, Xinheng
             and Shi, Hao and Dai, Xi and Xu, Yang},
  title   = {Link between cascade phenomenon and correlated
             {Chern} insulators in magic-angle twisted bilayer graphene},
  journal = {Nature Communications},
  volume  = {16},
  pages   = {9516},
  year    = {2025},
  doi     = {10.1038/s41467-025-64520-w}
}

@article{Devakul2021WSe2,
  author = {Devakul, Trithep and Cr{\'e}pel, Valentin and Zhang, Yang and Fu, Liang},
  title = {Magic in twisted transition metal dichalcogenide bilayers},
  journal = {Nat. Commun.},
  volume = {12},
  pages = {6730},
  year = {2021},
  doi = {10.1038/s41467-021-27042-9}
}

@article{FujiiSuzuki2004,
  author = {Fujii, K. and Suzuki, T.},
  title = {{A New Symmetric Expression of Weyl Ordering}},
  journal = {Mod. Phys. Lett. A},
  volume = {19},
  pages = {827--840},
  year = {2004},
  doi = {10.1142/S021773230401374X}
}

@article{Foutty2025,
  author = {Foutty, Benjamin A. and Reddy, Aidan P. and Kometter, Carlos R. and Watanabe, Kenji and Taniguchi, Takashi and Devakul, Trithep and Feldman, Benjamin E.},
  title = {Magnetic {Hofstadter} cascade in a twisted semiconductor homobilayer},
  journal = {Nat. Phys.},
  volume = {21},
  pages = {1942--1948},
  year = {2025},
  doi = {10.1038/s41567-025-03083-5}
}

@article{BistritzerButterflies,
  author = {Bistritzer, R. and MacDonald, A. H.},
  title = {Moir{\'e} butterflies in twisted bilayer graphene},
  journal = {Phys. Rev. B},
  volume = {84},
  pages = {035440},
  year = {2011},
  doi = {10.1103/PhysRevB.84.035440}
}

@article{MoonKoshino2012,
  author = {Moon, Pilkyung and Koshino, Mikito},
  title = {Energy spectrum and quantum {Hall} effect in twisted bilayer graphene},
  journal = {Phys. Rev. B},
  volume = {85},
  pages = {195458},
  year = {2012},
  doi = {10.1103/PhysRevB.85.195458}
}

@article{Kolar2024,
  author = {Kol{\'a}{\v r}, Kry{\v s}tof and Yang, Kang and von Oppen, Felix and Mora, Christophe},
  title = {{Hofstadter} spectrum of {Chern} bands in twisted transition metal dichalcogenides},
  journal = {Phys. Rev. B},
  volume = {110},
  pages = {115114},
  year = {2024},
  doi = {10.1103/PhysRevB.110.115114}
}

@article{Lian2021,
  author = {Lian, Biao and Xie, Fang and Bernevig, B. Andrei},
  title = {Open momentum space method for the {Hofstadter} butterfly and the quantized {Lorentz} susceptibility},
  journal = {Phys. Rev. B},
  volume = {103},
  pages = {L161405},
  year = {2021},
  doi = {10.1103/PhysRevB.103.L161405}
}

@article{Herzog2022,
  author = {Herzog-Arbeitman, Jonah and Chew, Aaron and Bernevig, B. Andrei},
  title = {Magnetic {Bloch} theorem and reentrant flat bands in twisted bilayer graphene at $2\pi$ flux},
  journal = {Phys. Rev. B},
  volume = {106},
  pages = {085140},
  year = {2022},
  doi = {10.1103/PhysRevB.106.085140}
}

@misc{Shi2026,
  author = {Shi, Hao and Qiao, Tianyu and Miao, Wangqian and Jin, Jin-Tao and Wu, Quansheng and Dai, Xi},
  title = {Gauge-covariant magnetic {Bloch} sums for general multiorbital {Hofstadter} models},
  year = {2026},
  eprint = {2609.05646},
  archivePrefix = {arXiv},
  primaryClass = {cond-mat.mes-hall}
}

@article{Lazzeri2003,
  author = {Lazzeri, Michele and Mauri, Francesco},
  title = {High-order density-matrix perturbation theory},
  journal = {Phys. Rev. B},
  volume = {68},
  pages = {161101},
  year = {2003},
  doi = {10.1103/PhysRevB.68.161101}
}

@article{Gonze2011,
  author = {Gonze, X. and Zwanziger, J. W.},
  title = {Density-operator theory of orbital magnetic susceptibility in periodic insulators},
  journal = {Phys. Rev. B},
  volume = {84},
  pages = {064445},
  year = {2011},
  doi = {10.1103/PhysRevB.84.064445}
}

@article{Panati2003,
  author = {Panati, Gianluca and Spohn, Herbert and Teufel, Stefan},
  title = {Effective dynamics for {Bloch} electrons: {Peierls} substitution and beyond},
  journal = {Commun. Math. Phys.},
  volume = {242},
  pages = {547--578},
  year = {2003},
  doi = {10.1007/s00220-003-0950-1}
}

@article{Brouder2007,
  author = {Brouder, Christian and Panati, Gianluca and Calandra, Matteo and Mourougane, Christophe and Marzari, Nicola},
  title = {Exponential localization of {Wannier} functions in insulators},
  journal = {Phys. Rev. Lett.},
  volume = {98},
  pages = {046402},
  year = {2007},
  doi = {10.1103/PhysRevLett.98.046402}
}

@article{Po2019Faithful,
  author = {Po, Hoi Chun and Zou, Liujun and Senthil, T. and Vishwanath, Ashvin},
  title = {Faithful tight-binding models and fragile topology of magic-angle bilayer graphene},
  journal = {Phys. Rev. B},
  volume = {99},
  pages = {195455},
  year = {2019},
  doi = {10.1103/PhysRevB.99.195455}
}

@article{Carr2019Wannier,
  author = {Carr, Stephen and Fang, Shiang and Po, Hoi Chun and Vishwanath, Ashvin and Kaxiras, Efthimios},
  title = {Derivation of {Wannier} orbitals and minimal-basis tight-binding {Hamiltonians} for twisted bilayer graphene: First-principles approach},
  journal = {Phys. Rev. Research},
  volume = {1},
  pages = {033072},
  year = {2019},
  doi = {10.1103/PhysRevResearch.1.033072}
}

@article{Souza2001,
  author = {Souza, Ivo and Marzari, Nicola and Vanderbilt, David},
  title = {Maximally localized {Wannier} functions for entangled energy bands},
  journal = {Phys. Rev. B},
  volume = {65},
  pages = {035109},
  year = {2001},
  doi = {10.1103/PhysRevB.65.035109}
}

@article{Qiu2023Wannier,
  author = {Qiu, Wen-Xuan and Li, Bohao and Luo, Xun-Jiang and Wu, Fengcheng},
  title = {Interaction-Driven Topological Phase Diagram of Twisted Bilayer {MoTe}$_2$},
  journal = {Phys. Rev. X},
  volume = {13},
  pages = {041026},
  year = {2023},
  doi = {10.1103/PhysRevX.13.041026}
}

@article{Kuehn1993,
  author = {K{\"u}hn, O. and Fessatidis, V. and Cui, H. L. and Selbmann, P. E. and Horing, N. J. M.},
  title = {Energy spectrum for two-dimensional periodic potentials in a magnetic field},
  journal = {Phys. Rev. B},
  volume = {47},
  pages = {13019},
  year = {1993},
  doi = {10.1103/PhysRevB.47.13019}
}

@article{Ponomarenko2013,
  author = {Ponomarenko, L. A. and Gorbachev, R. V. and Yu, G. L. and Elias, D. C. and Jalil, R. and Patel, A. A. and Mishchenko, A. and Mayorov, A. S. and Woods, C. R. and Wallbank, J. R. and Mucha-Kruczynski, M. and Piot, B. A. and Potemski, M. and Grigorieva, I. V. and Novoselov, K. S. and Guinea, F. and Fal'ko, V. I. and Geim, A. K.},
  title = {Cloning of {Dirac} fermions in graphene superlattices},
  journal = {Nature},
  volume = {497},
  pages = {594--597},
  year = {2013},
  doi = {10.1038/nature12187}
}

@article{Hejazi2019,
  author = {Hejazi, Kasra and Liu, Chunxiao and Balents, Leon},
  title = {{Landau} levels in twisted bilayer graphene and semiclassical orbits},
  journal = {Phys. Rev. B},
  volume = {100},
  pages = {035115},
  year = {2019},
  doi = {10.1103/PhysRevB.100.035115}
}

@article{Peierls1933,
  author = {Peierls, R.},
  title = {Zur {Theorie} des {Diamagnetismus} von {Leitungselektronen}},
  journal = {Z. Phys.},
  volume = {80},
  pages = {763--791},
  year = {1933},
  doi = {10.1007/BF01342591}
}

@article{Andrews2024,
  author = {Andrews, Bartholomew},
  title = {{HofstadterTools}: A {Python} package for analyzing the {Hofstadter} model},
  journal = {J. Open Source Softw.},
  volume = {9},
  pages = {6356},
  year = {2024},
  doi = {10.21105/joss.06356}
}

@article{Essin2010,
  author = {Essin, Andrew M. and Turner, Ari M. and Moore, Joel E. and Vanderbilt, David},
  title = {Orbital magnetoelectric coupling in band insulators},
  journal = {Phys. Rev. B},
  volume = {81},
  pages = {205104},
  year = {2010},
  doi = {10.1103/PhysRevB.81.205104}
}

@article{XiaoShiNiu2005,
  author = {Xiao, Di and Shi, Junren and Niu, Qian},
  title = {{Berry} phase correction to electron density of states in solids},
  journal = {Phys. Rev. Lett.},
  volume = {95},
  pages = {137204},
  year = {2005},
  doi = {10.1103/PhysRevLett.95.137204}
}

@article{Haldane2011,
  author = {Haldane, F. D. M.},
  title = {Geometrical description of the fractional quantum {Hall} effect},
  journal = {Phys. Rev. Lett.},
  volume = {107},
  pages = {116801},
  year = {2011},
  doi = {10.1103/PhysRevLett.107.116801}
}

@article{Song2022TopologicalHeavyFermion,
  author = {Song, Zhi-Da and Bernevig, B. Andrei},
  title = {Magic-Angle Twisted Bilayer Graphene as a Topological Heavy Fermion Problem},
  journal = {Phys. Rev. Lett.},
  volume = {129},
  pages = {047601},
  year = {2022},
  doi = {10.1103/PhysRevLett.129.047601}
}

@article{Koshino2018Wannier,
 author={Koshino, Mikito and Yuan, Noah F. Q. and Koretsune, Takashi and Ochi, Masayuki and Kuroki, Kazuhiko and Fu, Liang},
 title={Maximally localized {Wannier} orbitals and the extended {Hubbard} model for twisted bilayer graphene},
 journal={Phys. Rev. X}, volume={8}, pages={031087}, year={2018}, doi={10.1103/PhysRevX.8.031087}
}

@article{Marzari1997,
 author={Marzari, Nicola and Vanderbilt, David},
 title={Maximally localized generalized {Wannier} functions for composite energy bands},
 journal={Phys. Rev. B}, volume={56}, pages={12847}, year={1997}, doi={10.1103/PhysRevB.56.12847}
}

@article{Calugaru2025,
 author={C\u{a}lug\u{a}ru, Dumitru and Jiang, Yi and Hu, Haoyu and Pi, Hanqi and Yu, Jiabin and Vergniory, Maia G. and Shan, Jie and Felser, Claudia and Schoop, Leslie M. and Efetov, Dmitri K. and Mak, Kin Fai and Bernevig, B. Andrei},
 title={Moir{\'e} materials based on {M}-point twisting},
 journal={Nature}, volume={643}, pages={376--381}, year={2025}, doi={10.1038/s41586-025-09187-5}
}

@article{Wozniak2020Zeeman,
 author={Wo{\'z}niak, Tomasz and Faria Junior, Paulo E. and Seifert, Gotthard and Chaves, Andrey and Kunstmann, Jens},
 title={Exciton $g$ factors of van der Waals heterostructures from first-principles calculations},
 journal={Phys. Rev. B}, volume={101}, pages={235408}, year={2020}, doi={10.1103/PhysRevB.101.235408}
}

@incollection{SongZeeman,
 author={Song, Zhi-Da and Sun, Song and Xu, Yuan-Feng and Nie, Si-Min and Weng, Hong-Ming and Fang, Zhong and Dai, Xi},
 title={First Principle Calculation of the Effective {Zeeman}'s Couplings in Topological Materials},
 booktitle={Memorial Volume for Shoucheng Zhang},
 publisher={World Scientific},
 pages={263--281},
 year={2021},
 doi={10.1142/9789811231711_0013}
}

@article{Robert2021Zeeman,
 author={Robert, C. and Dery, H. and Ren, L. and Van Tuan, D. and Courtade, E. and Yang, M. and Urbaszek, B. and Lagarde, D. and Watanabe, K. and Taniguchi, T. and Amand, T. and Marie, X.},
 title={Measurement of Conduction and Valence Bands $g$ Factors in a Transition Metal Dichalcogenide Monolayer},
 journal={Phys. Rev. Lett.}, volume={126}, pages={067403}, year={2021}, doi={10.1103/PhysRevLett.126.067403}
}

@article{Zhang2021SpinTextured,
 author={Zhang, Yang and Devakul, Trithep and Fu, Liang},
 title={Spin-textured {Chern} bands in {AB}-stacked transition metal dichalcogenide bilayers},
 journal={Proc. Natl. Acad. Sci. U.S.A.}, volume={118}, pages={e2112673118}, year={2021}, doi={10.1073/pnas.2112673118}
}

@article{Janecek2013,
  author = {Jane{\v c}ek, S. and Aichinger, M. and Hern{\'a}ndez, E. R.},
  title = {Two-dimensional {Bloch} electrons in perpendicular magnetic fields: An exact calculation of the {Hofstadter} butterfly spectrum},
  journal = {Phys. Rev. B}, volume = {87}, pages = {235429}, year = {2013},
  doi = {10.1103/PhysRevB.87.235429}
}

@article{Governale1998,
  author = {Governale, M. and Ungarelli, C.},
  title = {Gauge-invariant grid discretization of the {Schr{\"o}dinger} equation},
  journal = {Phys. Rev. B}, volume = {58}, pages = {7816}, year = {1998},
  doi = {10.1103/PhysRevB.58.7816}
}

@article{Zhu2026MeanFieldMagnetization,
  author = {Zhu, Jihang and Huang, Chunli},
  title = {Orbital magnetization and {Streda} formula of interacting electrons in the mean-field approximation},
  journal = {Phys. Rev. B}, volume = {113}, pages = {205114}, year = {2026},
  doi = {10.1103/w49b-25pd}
}

@article{Onsager1952,
  author = {Onsager, L.},
  title = {Interpretation of the {de Haas--van Alphen} effect},
  journal = {Philos. Mag.}, volume = {43}, pages = {1006--1008}, year = {1952},
  doi = {10.1080/14786440908521019}
}

@article{Zakharov2024MagneticBreakdown,
  author = {Zakharov, V. A. and Bozkurt, A. Mert and Akhmerov, A. R. and Oriekhov, D. O.},
  title = {Landau quantization near generalized {Van Hove} singularities: Magnetic breakdown and orbit networks},
  journal = {Phys. Rev. B}, volume = {109}, pages = {L081103}, year = {2024},
  doi = {10.1103/PhysRevB.109.L081103}
}

@article{Wang2024ValleyChern,
  author = {Wang, Yimeng and Burg, G. William and Lian, Biao and Watanabe, Kenji and
            Taniguchi, Takashi and Bernevig, B. Andrei and Tutuc, Emanuel},
  title = {Emergent Symmetry and Valley {Chern} Insulator in Twisted Double-Bilayer Graphene},
  journal = {Phys. Rev. Lett.}, volume = {133}, pages = {246401}, year = {2024},
  doi = {10.1103/PhysRevLett.133.246401}
}

@misc{LiLai2026MagneticBloch,
  author = {Li, Xueyang and Lai, Yuanwei},
  title = {Magnetic {Bloch} eigenvalue problems in nonuniform periodic magnetic fields: a {Fourier}-finite difference approach},
  year = {2026}, eprint = {2611.05950}, archivePrefix = {arXiv}, primaryClass = {math.NA}
}

@article{Matsuura2016,
  author = {Matsuura, Hiroyasu and Ogata, Masao},
  title = {Theory of Orbital Susceptibility in the Tight-Binding Model: Corrections to the {Peierls} Phase},
  journal = {J. Phys. Soc. Jpn.}, volume = {85}, pages = {074709}, year = {2016},
  doi = {10.7566/JPSJ.85.074709}
}

@article{XiaoYaoNiu2007,
  author = {Xiao, Di and Yao, Wang and Niu, Qian},
  title = {Valley-Contrasting Physics in Graphene: Magnetic Moment and Topological Transport},
  journal = {Phys. Rev. Lett.}, volume = {99}, pages = {236809}, year = {2007},
  doi = {10.1103/PhysRevLett.99.236809}
}

@article{Zhang2019LandauDegeneracy,
  author = {Zhang, Ya-Hui and Po, Hoi Chun and Senthil, T.},
  title = {{Landau} level degeneracy in twisted bilayer graphene: Role of symmetry breaking},
  journal = {Phys. Rev. B},
  volume = {100},
  pages = {125104},
  year = {2019},
  doi = {10.1103/PhysRevB.100.125104}
}

@article{Das2021SymmetryBroken,
  author = {Das, Ipsita and Lu, Xiaobo and Herzog-Arbeitman, Jonah and Song, Zhi-Da and Watanabe, Kenji and Taniguchi, Takashi and Bernevig, B. Andrei and Efetov, Dmitri K.},
  title = {Symmetry-broken {Chern} insulators and {Rashba}-like {Landau}-level crossings in magic-angle bilayer graphene},
  journal = {Nat. Phys.},
  volume = {17},
  pages = {710--714},
  year = {2021},
  doi = {10.1038/s41567-021-01186-3}
}

@article{Saito2021Hofstadter,
  author = {Saito, Yu and Ge, Jingyuan and Rademaker, Louk and Watanabe, Kenji and Taniguchi, Takashi and Abanin, Dmitry A. and Young, Andrea F.},
  title = {{Hofstadter} subband ferromagnetism and symmetry-broken {Chern} insulators in twisted bilayer graphene},
  journal = {Nat. Phys.},
  volume = {17},
  pages = {478--481},
  year = {2021},
  doi = {10.1038/s41567-020-01129-4}
}

@misc{Zhang2026IsingDirac,
  author = {Zhang, Aoqian and Ma, Yaqi and Jin, Yifei and Zhang, Nan and Jiang, Wentao and Qiao, Tianyu and Wang, Ivana and Lampe, Ulf and Watanabe, Kenji and Taniguchi, Takashi and Cheung, Tze Kin and Liu, Junwei and Huang, Shilin and Dai, Xi and Po, Hoi Chun and Wang, Ning and Kang, Kaifei},
  title = {{Ising} {Dirac} fermions across a topological phase transition},
  year = {2026},
  eprint = {2606.14829},
  archivePrefix = {arXiv},
  primaryClass = {cond-mat.mes-hall}
}

@article{Nuckolls2025Spectroscopy,
  author = {Nuckolls, Kevin P. and Scheer, Michael G. and Wong, Dillon and Oh, Myungchul and Lee, Ryan L. and Herzog-Arbeitman, Jonah and Watanabe, Kenji and Taniguchi, Takashi and Lian, Biao and Yazdani, Ali},
  title = {Spectroscopy of the fractal {Hofstadter} energy spectrum},
  journal = {Nature},
  volume = {639},
  pages = {60--66},
  year = {2025},
  doi = {10.1038/s41586-024-08550-2}
}

@article{Alexandradinate_17PRL,
  title = {Geometric Phase and Orbital Moment in Quantization Rules for Magnetic Breakdown},
  author = {Alexandradinata, A. and Glazman, Leonid},
  journal = {Phys. Rev. Lett.},
  volume = {119},
  issue = {25},
  pages = {256601},
  numpages = {6},
  year = {2017},
  month = {Dec},
  publisher = {American Physical Society},
  doi = {10.1103/PhysRevLett.119.256601},
  url = {https://link.aps.org/doi/10.1103/PhysRevLett.119.256601}
}

@article{Alexandradinate_18prb,
  title = {Semiclassical theory of Landau levels and magnetic breakdown in topological metals},
  author = {Alexandradinata, A. and Glazman, Leonid},
  journal = {Phys. Rev. B},
  volume = {97},
  issue = {14},
  pages = {144422},
  numpages = {74},
  year = {2018},
  month = {Apr},
  publisher = {American Physical Society},
  doi = {10.1103/PhysRevB.97.144422},
  url = {https://link.aps.org/doi/10.1103/PhysRevB.97.144422}
}

@article{Hasegawa2013PeriodicLandau,
  author  = {Hasegawa, Yasumasa and Kohmoto, Mahito},
  title   = {Periodic {Landau} gauge and quantum Hall effect
             in twisted bilayer graphene},
  journal = {Physical Review B},
  volume  = {88},
  pages   = {125426},
  year    = {2013},
  doi     = {10.1103/PhysRevB.88.125426}
}

@article{Higuchi2015RelativisticTB,
  author  = {Higuchi, Katsuhiko and Hamal, Dipendra Bahadur
             and Higuchi, Masahiko},
  title   = {Relativistic tight-binding approximation method
             for materials immersed in a uniform magnetic field:
             Application to crystalline silicon},
  journal = {Physical Review B},
  volume  = {91},
  number  = {7},
  pages   = {075122},
  year    = {2015},
  doi     = {10.1103/PhysRevB.91.075122}
}

@article{HerzogArbeitman2020HofstadterTopology,
  author = {Herzog-Arbeitman, Jonah and Song, Zhi-Da and
            Regnault, Nicolas and Bernevig, B. Andrei},
  title = {{Hofstadter} Topology: Noncrystalline Topological
           Materials at High Flux},
  journal = {Physical Review Letters},
  volume = {125},
  pages = {236804},
  year = {2020},
  doi = {10.1103/PhysRevLett.125.236804}
}

@article{Wu2021LandauTopology,
  author  = {Wu, QuanSheng and Liu, Jianpeng and Guan, Yifei
             and Yazyev, Oleg V.},
  title   = {Landau Levels as a Probe for Band Topology
             in Graphene Moir{\'e} Superlattices},
  journal = {Physical Review Letters},
  volume  = {126},
  pages   = {056401},
  year    = {2021},
  doi     = {10.1103/PhysRevLett.126.056401}
}

@article{Rodrigues2024Atomistic,
  author = {{Wania Rodrigues}, Alina and Bieniek, Maciej and
            Potasz, Pawe{\l} and Miravet, Daniel and
            Thomale, Ronny and Korkusi{\'n}ski, Marek and
            Hawrylak, Pawe{\l}},
  title = {Atomistic theory of the moir{\'e} {Hofstadter}
           butterfly in magic-angle graphene},
  journal = {Physical Review B},
  volume = {109},
  pages = {075166},
  year = {2024},
  doi = {10.1103/PhysRevB.109.075166}
}

@article{Pfannkuche1992Superlattice,
  author  = {Pfannkuche, Daniela and Gerhardts, Rolf R.},
  title   = {Theory of magnetotransport in two-dimensional electron
             systems subjected to weak two-dimensional superlattice
             potentials},
  journal = {Physical Review B},
  volume  = {46},
  pages   = {12606--12626},
  year    = {1992},
  doi     = {10.1103/PhysRevB.46.12606}
}

@article{Springsguth1997Hall,
  author  = {Springsguth, D. and Ketzmerick, R. and Geisel, T.},
  title   = {Hall conductance of {Bloch} electrons in a magnetic field},
  journal = {Physical Review B},
  volume  = {56},
  pages   = {2036--2043},
  year    = {1997},
  doi     = {10.1103/PhysRevB.56.2036}
}

@article{Koshino2011MultilayerLL,
  author  = {Koshino, Mikito and McCann, Edward},
  title   = {Landau level spectra and the quantum Hall effect
             of multilayer graphene},
  journal = {Physical Review B},
  volume  = {83},
  pages   = {165443},
  year    = {2011},
  doi     = {10.1103/PhysRevB.83.165443}
}

@article{Kindermann2011DiracComb,
  author = {Kindermann, M. and Mele, E. J.},
  title = {Landau quantization in twisted bilayer graphene:
           The {Dirac} comb},
  journal = {Physical Review B},
  volume = {84},
  pages = {161406},
  year = {2011},
  doi = {10.1103/PhysRevB.84.161406}
}

@article{Chen2014DiracEdges,
  author = {Chen, Xi and Wallbank, J. R. and Patel, A. A.
            and Mucha-Kruczy{\'n}ski, M. and McCann, E.
            and Fal'ko, V. I.},
  title = {Dirac edges of fractal magnetic minibands in graphene
           with hexagonal moir{\'e} superlattices},
  journal = {Physical Review B},
  volume = {89},
  pages = {075401},
  year = {2014},
  doi = {10.1103/PhysRevB.89.075401}
}

@article{Chen2016ZeroEnergy,
  author = {Chen, Xi and Wallbank, J. R.
            and Mucha-Kruczy{\'n}ski, M. and McCann, E.
            and Fal'ko, V. I.},
  title = {Zero-energy modes and valley asymmetry in the
           {Hofstadter} spectrum of bilayer graphene van der
           {Waals} heterostructures with {hBN}},
  journal = {Physical Review B},
  volume = {94},
  pages = {045442},
  year = {2016},
  doi = {10.1103/PhysRevB.94.045442}
}

@article{Crosse2020Hofstadter,
  author = {Crosse, J. A. and Nakatsuji, Naoto and
            Koshino, Mikito and Moon, Pilkyung},
  title = {{Hofstadter} butterfly and the quantum {Hall}
           effect in twisted double bilayer graphene},
  journal = {Physical Review B},
  volume = {102},
  pages = {035421},
  year = {2020},
  doi = {10.1103/PhysRevB.102.035421}
}

@article{Benlakhouy2022ChiralHofstadter,
  author  = {Benlakhouy, Nadia and Jellal, Ahmed and
             Bahlouli, Hocine and Vogl, Michael},
  title   = {Chiral limits and effect of light on the Hofstadter
             butterfly in twisted bilayer graphene},
  journal = {Phys. Rev. B},
  volume  = {105},
  pages   = {125423},
  year    = {2022},
  doi     = {10.1103/PhysRevB.105.125423}
}

@article{Imran2023Hofstadter,
  author = {Imran, Muhammad and Haney, Paul M. and Barlas, Yafis},
  title = {{Hofstadter} moir{\'e} butterfly in twisted trilayer graphene},
  journal = {Physical Review B},
  volume = {108},
  pages = {085417},
  year = {2023},
  doi = {10.1103/PhysRevB.108.085417}
}

@article{WangVafek2024CorrelatedChern,
  author = {Wang, Xiaoyu and Vafek, Oskar},
  title = {Theory of Correlated {Chern} Insulators in
           Twisted Bilayer Graphene},
  journal = {Physical Review X},
  volume = {14},
  pages = {021042},
  year = {2024},
  doi = {10.1103/PhysRevX.14.021042}
}

@article{Zhao2025SemiconductorHofstadter,
  author = {Zhao, Chen and Wu, Ming and Ma, Zhen and
            Liang, Miao and Lu, Ming and Gao, Jin-Hua and
            Xie, X. C.},
  title = {{Hofstadter} spectrum in a semiconductor moir{\'e} lattice},
  journal = {Physical Review B},
  volume = {111},
  pages = {L201302},
  year = {2025},
  doi = {10.1103/PhysRevB.111.L201302}
}

@misc{Zhao2026CorrelatedHofstadter,
  author = {Zhao, Chen and Miao, Zhaowen and Ma, Zhen and
            Wu, Ying-Hai and Lu, Ming and Gao, Jin-Hua and
            Xie, X. C.},
  title = {Theory of Correlated {Hofstadter} Spectrum
           in Magic-Angle Graphene},
  year = {2026},
  eprint = {2601.13002},
  archivePrefix = {arXiv},
  primaryClass = {cond-mat.mes-hall},
  doi = {10.48550/arXiv.2601.13002}
}

@article{Cai2004MagneticSupercells,
  author = {Cai, Wei and Galli, Giulia},
  title = {Ab Initio Calculations in a Uniform Magnetic Field
           Using Periodic Supercells},
  journal = {Phys. Rev. Lett.},
  volume = {92},
  pages = {186402},
  year = {2004},
  doi = {10.1103/PhysRevLett.92.186402}
}

@article{Lee2007MagneticSupercells,
  author = {Lee, Eunseok and Cai, Wei and Galli, Giulia A.},
  title = {Electronic structure calculations in a uniform
           magnetic field using periodic supercells},
  journal = {Journal of Computational Physics},
  volume = {226},
  number = {2},
  pages = {1310--1331},
  year = {2007},
  doi = {10.1016/j.jcp.2007.05.022}
}

@article{Lu2025FiniteMagneticFields,
  author = {L{\"u}, Chengye and Chen, Yingwei and Wang, Yuzhi
            and Dai, Zhihao and Fang, Zhong and Gong, Xin-Gao
            and Wu, Quansheng and Xiang, Hongjun},
  title = {General First-Principles Approach to Crystals
           in Finite Magnetic Fields},
  journal = {Phys. Rev. Lett.},
  volume = {135},
  number = {19},
  pages = {196401},
  year = {2025},
  doi = {10.1103/74bb-qmp8}
}

@article{Lian2020FragileLandau,
  author = {Lian, Biao and Xie, Fang and Bernevig, B. Andrei},
  title = {Landau level of fragile topology},
  journal = {Phys. Rev. B},
  volume = {102},
  pages = {041402},
  year = {2020},
  doi = {10.1103/PhysRevB.102.041402}
}

@article{Kang2026OrbitalMagnetization,
  author  = {Kang, Jian and Wang, Minxuan and Vafek, Oskar},
  title   = {Orbital Magnetization and Magnetic Susceptibility
             of Interacting Electrons},
  journal = {Phys. Rev. Lett.},
  volume  = {137},
  number  = {10},
  pages   = {106703},
  year    = {2026},
  doi     = {10.1103/9l9c-mp3t}
}

@misc{Parker2026OrbitalMagnetization,
  author        = {Parker, Daniel E.},
  title         = {Orbital Magnetization within Self-Consistent
                   Hartree-Fock via an Envelope Theorem},
  year          = {2026},
  eprint        = {2610.27624},
  archivePrefix = {arXiv},
  primaryClass  = {cond-mat.str-el}
}

@article{Huang2026Susceptibility,
  author  = {Huang, Ke and Li, Xiao},
  title   = {Interaction-Induced Sign Reversal of the Orbital
             Magnetic Susceptibility in Chern Insulators},
  journal = {Phys. Rev. Lett.},
  volume  = {137},
  pages   = {216704},
  year    = {2026},
  doi     = {10.1103/4v66-y755}
}

@misc{Ye2026OrbitalMagnetism,
  author        = {Ye, Mengxing},
  title         = {A Quantum Many-Body Approach for Orbital Magnetism
                   in Correlated Multiband Electron Systems},
  year          = {2026},
  eprint        = {2601.14372},
  archivePrefix = {arXiv}
}

@article{Shi2022HeavyFermion,
  author  = {Shi, Hao and Dai, Xi},
  title   = {Heavy-fermion representation for twisted bilayer graphene systems},
  journal = {Physical Review B},
  volume  = {106},
  number  = {24},
  pages   = {245129},
  year    = {2022},
  doi     = {10.1103/PhysRevB.106.245129}
}

@article{Calderon2020Interactions,
  author  = {Calder{\'o}n, M. J. and Bascones, E.},
  title   = {Interactions in the 8-orbital model for
             twisted bilayer graphene},
  journal = {Phys. Rev. B},
  volume  = {102},
  pages   = {155149},
  year    = {2020},
  doi     = {10.1103/PhysRevB.102.155149}
}

@article{Shi2025MoirePhonons,
  author  = {Shi, Hao and Miao, Wangqian and Dai, Xi},
  title   = {{Moir\'e} optical phonons coupled to heavy
             electrons in magic-angle twisted bilayer graphene},
  journal = {Phys. Rev. B},
  volume  = {111},
  pages   = {155126},
  year    = {2025},
  doi     = {10.1103/PhysRevB.111.155126}
}

@article{Kang2018Wannier,
  author  = {Kang, Jian and Vafek, Oskar},
  title   = {Symmetry, Maximally Localized Wannier States,
             and a Low-Energy Model for Twisted Bilayer
             Graphene Narrow Bands},
  journal = {Phys. Rev. X},
  volume  = {8},
  pages   = {031088},
  year    = {2018},
  doi     = {10.1103/PhysRevX.8.031088}
}

@article{PhysRevB.84.075119,
  author  = {Yu, Rui and Qi, Xiao Liang and Bernevig, Andrei and Fang, Zhong and Dai, Xi},
  title   = {Equivalent expression of $\mathbb{Z}_2$ topological invariant for band insulators using the non-Abelian {Berry} connection},
  journal = {Phys. Rev. B},
  volume  = {84}, pages = {075119}, year = {2011},
  doi     = {10.1103/PhysRevB.84.075119}
}

@article{Mantoiu2004MagneticWeyl,
  author  = {M{\u{a}}ntoiu, Marius and Purice, Radu},
  title   = {The magnetic {Weyl} calculus},
  journal = {J. Math. Phys.},
  volume  = {45}, pages = {1394--1417}, year = {2004},
  doi     = {10.1063/1.1668334}
}

@article{Moon2024NonlinearFan,
  author = {Moon, Pilkyung and Kim, Youngwook and Koshino, Mikito and Taniguchi, Takashi and Watanabe, Kenji and Smet, Jurgen H.},
  title = {Nonlinear {Landau} Fan Diagram for Graphene Electrons Exposed to a Moir{\'e} Potential},
  journal = {Nano Lett.},
  volume = {24},
  pages = {3339--3346},
  year = {2024},
  doi = {10.1021/acs.nanolett.3c04444}
}

@article{Jiang2025FlatBandGaps,
  author = {Jiang, Jin and Gao, Qixuan and Zhou, Zekang and Shen, Cheng and Di Luca, Mario and Hajigeorgiou, Emily and Watanabe, Kenji and Taniguchi, Takashi and Banerjee, Mitali},
  title = {Direct probing of energy gaps and bandwidth in gate-tunable flat band graphene systems},
  journal = {Nat. Commun.},
  volume = {16},
  pages = {1308},
  year = {2025},
  doi = {10.1038/s41467-025-56141-0}
}

@article{Yu2022CorrelatedHofstadter,
  author = {Yu, Jiachen and Foutty, Benjamin A. and Han, Zhaoyu and Barber, Mark E. and Schattner, Yoni and Watanabe, Kenji and Taniguchi, Takashi and Phillips, Philip and Shen, Zhi-Xun and Kivelson, Steven A. and Feldman, Benjamin E.},
  title = {Correlated {Hofstadter} spectrum and flavour phase diagram in magic-angle twisted bilayer graphene},
  journal = {Nat. Phys.},
  volume = {18},
  pages = {825--831},
  year = {2022},
  doi = {10.1038/s41567-022-01589-w}
}

@article{Kometter2023Hofstadter,
  author = {Kometter, Carlos R. and Yu, Jiachen and Devakul, Trithep and Reddy, Aidan P. and Zhang, Yang and Foutty, Benjamin A. and Watanabe, Kenji and Taniguchi, Takashi and Fu, Liang and Feldman, Benjamin E.},
  title = {{Hofstadter} states and re-entrant charge order in a semiconductor moir{\'e} lattice},
  journal = {Nat. Phys.},
  volume = {19},
  pages = {1861--1867},
  year = {2023},
  doi = {10.1038/s41567-023-02195-0}
}

@article{He2026VisualizingChern,
  author = {He, Minhao and Tsui, Yen-Chen and Peng, Ran and Watanabe, Kenji and Taniguchi, Takashi and Vafek, Oskar and Yazdani, Ali},
  title = {Visualizing symmetry-broken {Chern} insulators and their quantum melting},
  journal = {Science},
  volume = {394},
  pages = {440--444},
  year = {2026},
  doi = {10.1126/science.aef0940}
}

@article{Cornean2019Peierls,
  author = {Cornean, Horia D. and Iftimie, Viorel and Purice, Radu},
  title = {{Peierls}' substitution via minimal coupling and magnetic pseudo-differential calculus},
  journal = {Rev. Math. Phys.},
  volume = {31},
  pages = {1950008},
  year = {2019},
  doi = {10.1142/S0129055X19500089}
}

@article{VanHove1953,
  author = {Van Hove, L{\'e}on},
  title = {The Occurrence of Singularities in the Elastic Frequency Distribution of a Crystal},
  journal = {Phys. Rev.},
  volume = {89},
  pages = {1189--1193},
  year = {1953},
  doi = {10.1103/PhysRev.89.1189}
}

@article{Lifshitz1960,
  author = {Lifshitz, I. M.},
  title = {Anomalies of electron characteristics of a metal in the high pressure region},
  journal = {Sov. Phys. JETP},
  volume = {11},
  pages = {1130--1135},
  year = {1960}
}

@article{Gabrovski2026,
  author = {Gabrovski, Ivo A. and Rademaker, Louk},
  title = {How {Landau} caterpillars turn into {Hofstadter} butterflies by tuning the periodic potential strength},
  journal = {Phys. Rev. B},
  year = {2026},
  doi = {10.1103/gf77-pgvl}
}

@article{Tschirhart2021,
  author = {Tschirhart, C. L. and Serlin, M. and Polshyn, H. and Shragai, A. and Xia, Z. and Zhu, J. and Zhang, Y. and Watanabe, K. and Taniguchi, T. and Huber, M. E. and Young, A. F.},
  title = {Imaging orbital ferromagnetism in a moir{\'e} {Chern} insulator},
  journal = {Science},
  volume = {372},
  pages = {1323--1327},
  year = {2021},
  doi = {10.1126/science.abd3190}
}

@article{Grover2022,
  author = {Grover, Sameer and Bocarsly, Matan and Uri, Aviram and Stepanov, Petr and Di Battista, Giorgio and Roy, Indranil and Xiao, Jiewen and Meltzer, Alexander Y. and Myasoedov, Yuri and Pareek, Keshav and Watanabe, Kenji and Taniguchi, Takashi and Yan, Binghai and Stern, Ady and Berg, Erez and Efetov, Dmitri K. and Zeldov, Eli},
  title = {{Chern} mosaic and {Berry}-curvature magnetism in magic-angle graphene},
  journal = {Nat. Phys.},
  volume = {18},
  pages = {885--892},
  year = {2022},
  doi = {10.1038/s41567-022-01635-7}
}

@article{Redekop2024,
  author = {Redekop, Evgeny and Zhang, Canxun and Park, Heonjoon and Cai, Jiaqi and Anderson, Eric and Sheekey, Owen and Arp, Trevor and Babikyan, Grigory and Salters, Samuel and Watanabe, Kenji and Taniguchi, Takashi and Huber, Martin E. and Xu, Xiaodong and Young, Andrea F.},
  title = {Direct magnetic imaging of fractional {Chern} insulators in twisted {MoTe}$_2$},
  journal = {Nature},
  volume = {635},
  pages = {584--589},
  year = {2024},
  doi = {10.1038/s41586-024-08153-x}
}

@article{Bocarsly2024MagneticBreakdown,
  author = {Bocarsly, Matan and Uzan, Matan and Roy, Indranil and Grover, Sameer and Xiao, Jiewen and Dong, Zhiyu and Labendik, Mikhail and Uri, Aviram and Huber, Martin E. and Myasoedov, Yuri and Watanabe, Kenji and Taniguchi, Takashi and Yan, Binghai and Levitov, Leonid S. and Zeldov, Eli},
  title = {De {Haas}--van {Alphen} spectroscopy and magnetic breakdown in moir{\'e} graphene},
  journal = {Science},
  volume = {383},
  pages = {42--48},
  year = {2024},
  doi = {10.1126/science.adh3499}
}

@misc{MandigoStoba2026Reorganization,
  author = {Mandigo-Stoba, Milan Sharma and Wang, William and Kuklin, Jackson and Lichterman, Jack and Watanabe, Kenji and Taniguchi, Takashi and Shi, Qianhui},
  title = {Magnetic Field Reorganization of Electronic States in Moir{\'e} Bilayer Graphene},
  year = {2026},
  eprint = {2608.04269},
  archivePrefix = {arXiv},
  primaryClass = {cond-mat.mes-hall}
}

@article{Oh2024QuantumDistance,
  author = {Oh, Chang-geun and Rhim, Jun-Won and Yang, Bohm-Jung},
  title = {Revisiting the magnetic responses of bilayer graphene from the perspective of quantum distance},
  journal = {Phys. Rev. B},
  volume = {110},
  pages = {155412},
  year = {2024},
  doi = {10.1103/PhysRevB.110.155412}
}

@article{Luttinger1951,
  author = {Luttinger, J. M.},
  title = {The Effect of a Magnetic Field on Electrons in a Periodic Potential},
  journal = {Phys. Rev.},
  volume = {84},
  pages = {814--817},
  year = {1951},
  doi = {10.1103/PhysRev.84.814}
}

@article{Wu2019Skyrmion,
  author = {Wu, Fengcheng and Lovorn, Timothy and Tutuc, Emanuel and Martin, Ivar and MacDonald, A. H.},
  title = {Topological Insulators in Twisted Transition Metal Dichalcogenide Homobilayers},
  journal = {Phys. Rev. Lett.},
  volume = {122},
  pages = {086402},
  year = {2019},
  doi = {10.1103/PhysRevLett.122.086402}
}

@misc{Venderbos2026,
  author = {Venderbos, J. W. F.},
  title = {Geometric formulation of the orbital magnetic susceptibility of periodic insulators},
  year = {2026},
  eprint = {2611.26356},
  archivePrefix = {arXiv}
}

@misc{MBLLsolver,
  title = {{MBLL} solver},
  howpublished = {Python software, GitHub},
  year = {2026},
  url = {https://github.com/qiaokangk/MBLL_solver}
}
